\RequirePackage{fix-cm} 
\documentclass[aoas]{imsart}

\RequirePackage{amsthm,amsmath,amsfonts,amssymb}
\RequirePackage[authoryear]{natbib}
\RequirePackage[colorlinks,citecolor=blue,urlcolor=blue]{hyperref}
\RequirePackage{graphicx}
\usepackage{booktabs}
\usepackage{float}
\usepackage{algorithm}
\usepackage{algorithmicx}
\usepackage{algpseudocode}
\usepackage{xspace}

\usepackage{tikz}
\usetikzlibrary{arrows.meta,positioning}
\definecolor{nlyellow}{HTML}{FFF2CC}
\definecolor{nlblue}{HTML}{BDD7EE}
\definecolor{nlgreen}{HTML}{C5E0B4}
\definecolor{nledge}{HTML}{1F2A44}

\startlocaldefs
\usepackage{bm}

\newcommand*{\vecb}[1]{\bm{#1}} 
\newcommand*{\grad}[1][]{\nabla_{#1}}
\newcommand*{\parens}[1]{\left( #1 \right)}                        
\newcommand*{\bracs}[1]{\left[ #1 \right]}                       
\newcommand*{\abs}[1]{\left| #1 \right|}                           
\newcommand*{\cbracs}[1]{\left\{ #1 \right\}}                     
\newcommand*{\abracs}[1]{\left\langle #1 \right\rangle} 
\newcommand{\piecewise}[1]{\begin{cases} #1 \end{cases}}
\newcommand*{\T}{^{\top}} 
\newcommand*{\inv}{^{-1}}
\DeclareMathOperator*{\argmax}{arg\,max\,}                    
\DeclareMathOperator*{\argmin}{arg\,min\,} 
\newcommand*{\norm}[2][]{\left\lVert #2 \right\rVert_{#1}}
                                        
\newcommand*{\var}{\mathbb{V}\text{ar}}                       
\newcommand*{\cov}{\mathbb{C}\text{ov}} 
\renewcommand*{\bar}{\overline}                                     
\renewcommand*{\hat}{\widehat}                                      
\renewcommand*{\tilde}{\widetilde} 
\newcommand*{\mat}[1]{\begin{bmatrix} #1 \end{bmatrix}} 
\newcommand*{\del}[3][]{\frac{\partial^{#1} #2}{\partial #3^{#1}}}

\newcommand{\reals}{\mathbb{R}}
\newcommand{\naturals}{\mathbb{N}} 

\newcommand*{\mcC}{\mathcal{C}} 
\newcommand*{\mcX}{\mathcal{X}} 
\newcommand*{\mcI}{\mathcal{I}} 
\newcommand*{\mcL}{\mathcal{L}} 
\newcommand*{\mcH}{\mathcal{H}}

\theoremstyle{plain}

\newtheorem{note}{Note}

\theoremstyle{definition}

\newcommand{\figref}[1]{Figure~\ref{#1}}

\newcommand{\secref}[1]{Section~\ref{#1}}

\newcommand{\iid}{\text{iid}}
\newcommand{\simiid}{\overset{\iid}{\sim}}
\newcommand{\bz}{\vecb{z}}
\newcommand{\bu}{\vecb{u}}
\newcommand{\bnu}{\vecb{\nu}}
\newcommand{\btheta}{\vecb{\theta}}
\newcommand{\bell}{\vecb{\ell}}
\newcommand{\odds}{\text{odds}}
\newcommand{\bx}{\vecb{x}}

\newcommand{\bpsi}{\vecb{\psi}}

\newcommand{\tinvx}{T^{-1}(\bx)}

\newcommand{\jac}{\vecb{J}}
\newcommand{\hess}{\vecb{H}}

\newcommand{\GP}{\mathcal{G}\mathcal{P}}
\newcommand{\CGP}{\mathcal{C}\GP}

\newcommand{\apars}{\bnu}
\newcommand{\asd}{\delta}
\newcommand{\alx}{\ell_x^v}
\newcommand{\aly}{\ell_y^v}
\newcommand{\alv}{\bell^v}

\newcommand{\tpars}{\bpsi}
\newcommand{\tsd}{\sigma}
\newcommand{\tlx}{\ell_x}
\newcommand{\tly}{\ell_y}
\newcommand{\tlv}{\bell}

\newcommand{\tmap}{transport map\xspace}%
\newcommand{\tmaps}{transport maps\xspace}%
\newcommand{\Tmap}{Transport map\xspace}%

\endlocaldefs

\begin{document}

\begin{frontmatter}
\title{Spatial Transport Error Models for Addressing Structural Biases in Aerosol Climate Simulations}
\runtitle{Spatial Transport Error Models}
\runauthor{Bensen, Sanchez, Gordon and Kuusela}

\begin{aug}
\author[A,B]{\fnms{Erik A.}~\snm{Bensen}\ead[label=e1]{ebensen@stat.cmu.edu}\orcid{0000-0002-2294-1421}},
\author[C,D]{\fnms{Victor Alejandro}~\snm{Sanchez}\ead[label=e2]{vsanchez@andrew.cmu.edu}\orcid{0009-0000-3537-7762}},
\author[C,D]{\fnms{Hamish}~\snm{Gordon}\ead[label=e3]{hamishg@andrew.cmu.edu}\orcid{0000-0002-1822-3224}}
\and
\author[A,B]{\fnms{Mikael}~\snm{Kuusela}\ead[label=e4]{mkuusela@stat.cmu.edu}\orcid{0000-0001-6875-945X}}
\address[A]{Department of Statistics \& Data Science, Carnegie Mellon University\printead[presep={,\\ }]{e1,e4}}
\address[B]{Statistical Methods for the Physical Sciences Research Center, Carnegie Mellon University}
\address[C]{Department of Chemical Engineering, Carnegie Mellon University\printead[presep={,\\ }]{e2,e3}}
\address[D]{Center for Atmospheric Particle Studies, Carnegie Mellon University}
\end{aug}

\begin{abstract}
    Atmospheric aerosols are an important driver of global climate through their effects on radiation transfer and cloud formation. One measure of their contribution is Effective Radiative Forcing, a highly uncertain quantity central to climate projections. One approach to reducing this uncertainty is to constrain the physical parameters governing the radiative effect of aerosols by comparing climate simulator outputs to satellite aerosol observations. However, these simulators are systematically misspecified, which must be accounted for when inferring model parameters. Existing approaches do this by incorporating an additive model discrepancy term, but this does not necessarily capture how we expect many simulators to be misspecified. In particular, misspecification in atmospheric dynamics or meteorology could lead to spatial transport errors, where the simulated structure of a feature is correct overall but displaced in space or distorted in shape. We propose a spatiotemporal framework that models these spatial transport errors as random transport maps defined as the gradient of convex Gaussian processes that preserve the total simulated aerosol content. This results in a challenging inference problem with an intractable likelihood. Nevertheless we are able to fit the model by sampling transport maps using Exact Hamiltonian Monte Carlo and using Neural Simulation-based Inference techniques with Telescoping Ratio Estimators. We apply our methodology to the atmosphere-only configuration of the UKESM1 climate model and satellite aerosol observations over Central Africa. Our results show the spatial transport error model (STEM) to be a much better fit than additive-only approaches, and we find that the aerosol parameter constraint regions change significantly depending on the model used. This highlights the importance of more principled approaches for modeling systematic misspecifications for reliable inference of parameter constraints in climate models.
\end{abstract}


\end{frontmatter}


\section{Introduction}\label{section:introduction}
Atmospheric aerosols, such as smoke, sea spray and sulfate particles, are an important factor influencing global climate since they affect cloud formation and the scattering and absorption of radiation in the atmosphere. One measure of the contribution of aerosols to climate is Effective Radiative Forcing (ERF) which is a highly uncertain quantity that measures the change in Earth's radiative energy balance between the year 1750 and the present.  Accurately estimating this change is important for understanding how sensitive the climate is to changes in aerosol concentrations and other forcing agents such as greenhouse gases.

While many studies attempt to constrain ERF directly \citep{johnson_importance_2018,johnson_robust_2020,regayre_aerosol_2018,regayre_value_2020,regayre_identifying_2023,stevens2015rethinking,bellouin_2020_bounding}, some studies focus on constraining the ERF by first reducing the uncertainty of more basic, aerosol-related, physical parameters \citep{carzon_statistical_2023,carzon_statistical_2025,zhong2023threefold,nugent2026overview}. One simpler phenomenon which we are interested in is the radiative effect of smoke, which is the change in the Earth's radiative balance due to smoke. This is done by comparing climate simulator outputs to satellite, aircraft, or ground station measurements of atmospheric conditions. One common method is history matching, which is a technique borrowed from oil reservoir engineering to constrain parameter spaces   \citep{johnson_robust_2020,regayre_value_2020}. However, this technique suffers from a lack of statistical guarantees. \citet{carzon_statistical_2023, carzon_statistical_2025} rectify this problem and provides parameter constraints with statistical guarantees by incorporating strict bounds methods for inverse problems   \citep{patil_objective_2022,stanley_uncertainty_2022,stark_inference_1992,batlle2023optimization}. They are also the first to incorporate model discrepancy, a measure of the systematic disagreement between the simulator and reality, into the inversion process. However, this approach assumes independent additive noise for the model discrepancy, which is not necessarily representative of how we expect climate models to be misspecified, given the complexity of atmospheric processes.

\begin{figure}[h]
    \centering
    \includegraphics[width=0.49\linewidth]{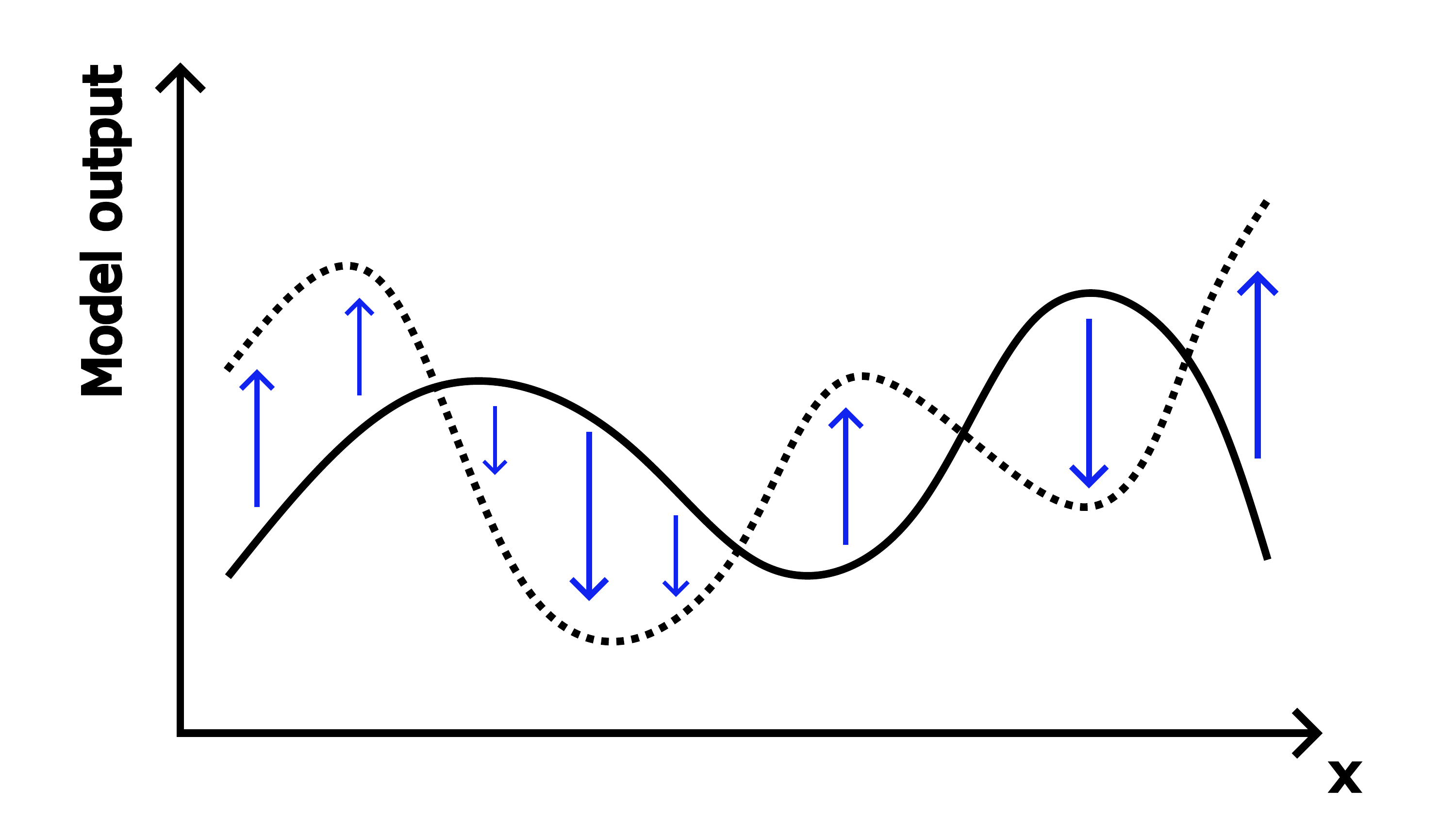}
    \includegraphics[width=0.49\linewidth]{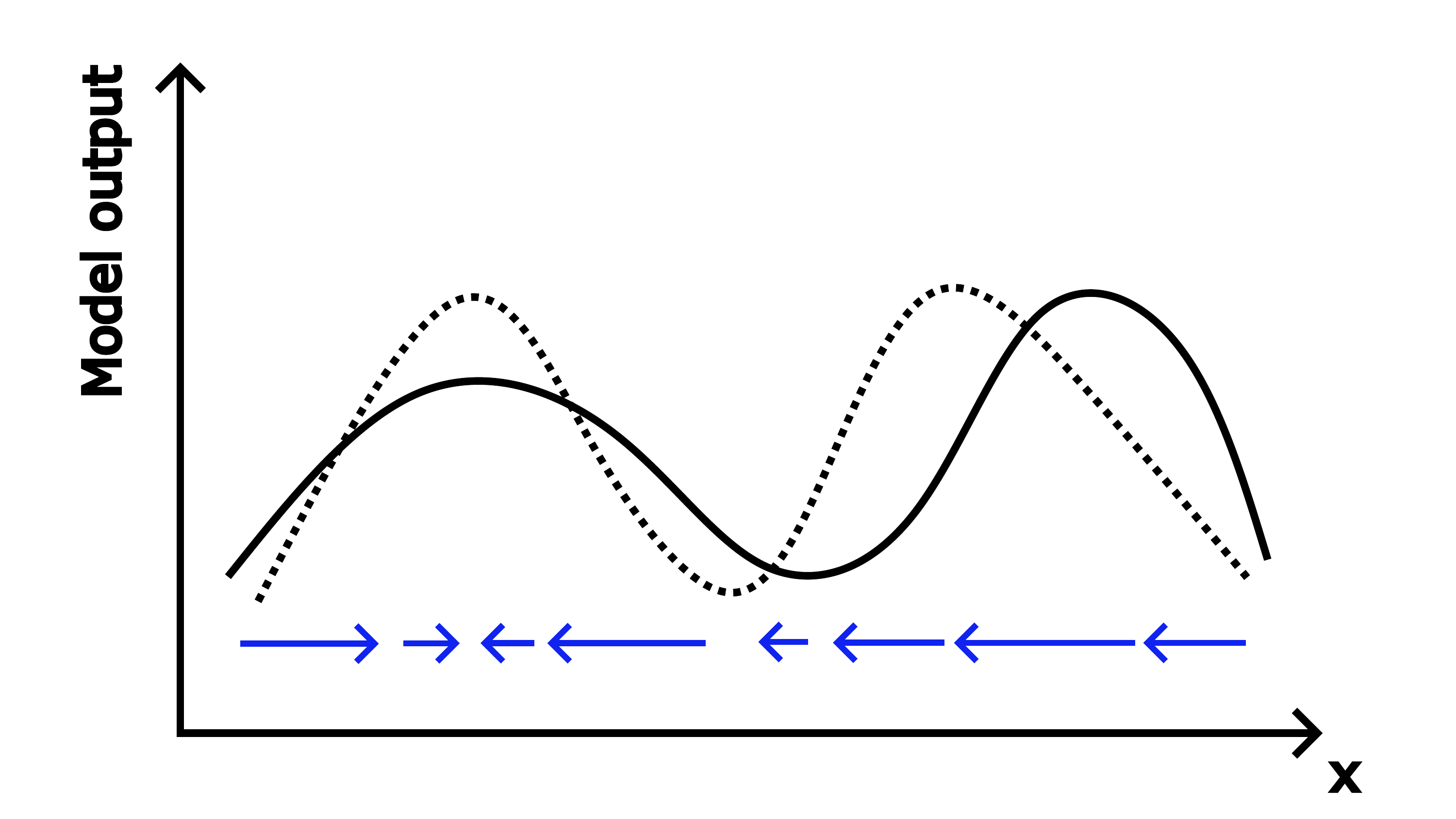}
    \caption{Comparison of two different ways of modeling errors. (Left) ``vertical'' additive error. (Right) ``horizontal'' spatial transport error. The solid black line represents the original model output, the dotted line represents the predicted model output, and the blue arrows represent the error.}
    \label{horerrors}
\end{figure}

Our work builds on the advances of \citet{carzon_statistical_2023, carzon_statistical_2025} by proposing a more realistic treatment of the model discrepancy. 
Specifically, we focus on sources of error that cause simulated smoke plumes to be misplaced. The simulations are nudged toward our best estimates of the observed meteorology, which are fairly accurate but not perfect. Plumes can also be misplaced due to errors in emission locations and in the heights to which plumes rise. Height errors matter in the presence of wind shear (changes in wind speed or direction with height), which is common in the atmosphere.
This leads to spatial misalignment between the simulated and observed plumes which occurs when the overall structure of aerosol plumes is correct but they are displaced in space or distorted in shape. This requires a fundamentally different way to think about errors to model these sorts of discrepancies. \figref{horerrors} shows a 1D toy example of two ways to think about errors. In the left panel, we have the usual additive error shown in blue. With this setup, errors are computed ``vertically'' at the same location $x$. In contrast, in the right panel, we show the true model output being stretched or compressed and shifted in space, which we can think of as the errors being computed ``horizontally'' along the spatial axis $x$. In this work, we define the shifting in space and distortion of simulated features as a spatial transport error, and we argue that we can obtain more plausible inference on the climate model parameter constraints by directly modeling these spatial transport errors using random \tmaps.

This problem is sometimes known in forecasting as the double penalty effect, since a mismatch in locations will penalize a model twice, once for predicting an event where it does not occur and again for not predicting an event where it does occur \citep{gilleland2009intercomparison}. For high-resolution data, some existing methods to address this include neighborhood comparison methods such as High-Resolution Assessment (HiRA) \citep{crocker_approach_2020,barbosa_aguiar_met_2021}, which forecasts points within a neighborhood as an ensemble where each point has an equal probability of occurring, or the Fractions Skill Score (FSS) \citep{english_evaluating_2021}, which assesses accuracy over broader spatial areas. Others instead compare distributional components, such as extreme events, instead of directly comparing predictions on a spatial grid  \citep{campos-caba_assessing_2024}, or use variants of the Wasserstein distance to rank predictions from an optimal transport perspective \citep{farchi_using_2016, garrett_validating_2024, vissio_evaluating_2020, xie_rediscover_2023, robin_detecting_2017, robin_multivariate_2019}. Other fields refer to these spatial discrepancies as image registration problems where the goal is to align features between images that may not have the same reference frame. Some methods include applying optimal transport techniques to solve the registration problem in a medical imaging context \citep{haker_optimal_2004}, and using image registration as a metric to calibrate physical models by applying warpings to align model outputs with observed features \citep{guan_computer_2019}. Our work differs from these existing methods by modeling the spatial transport errors as a random effect, which allows us to infer the parameters of interest and their associated uncertainties with likelihood-based methods. The random effect model also regularizes the model and constrains the degrees of freedom in the discrepancy model.

Our work is most closely related to \citet{francomElastic} who extend the common additive discrepancy model to account for phase variation in computer models with functional responses. Their work builds on methods in functional data analysis that separate variability between functional responses into amplitude ($y$ direction or vertical variation) and phase ($x$ direction or warping) variability \citep{ramsay1997functional,srivastava2016functional,horvath2023functional,panaretos2020invitation,chakraborty2021functional}. However, their work only considers computer models with one-dimensional responses and it treats the phase alignment as a separate pre-analysis step before applying standard additive model discrepancy techniques. Our work instead considers transport maps in a two-dimensional spatial region which requires more complicated treatment. Deformations of two-dimensional space have also appeared in spatial statistics, most notably in \citet{sampson_nonparametric_1992}; we use the term transport to distinguish our approach from theirs, since they use a fixed, time-invariant deformation to estimate the nonstationary covariance of an additive error model. In contrast, our \tmaps model a systematic error that additive models do not capture, and they are random, with a new realization at each time step.

The complexity of the transport maps leads to a challenging inference problem where the likelihood is intractable. However, by using Exact Hamiltonian Monte Carlo \citep{pakman_exact_2014} to sample the random transport maps, we are able to leverage advances in neural simulation-based inference \citep{walchessen_neural,cranmer_frontier_2020, Cranmer2016,schafer_constructing_2009} to construct a surrogate likelihood surface using Telescoping Ratio Estimators \citep{leonte_tre}. This allows us to simultaneously fit the amplitude and phase variation models using likelihood based methods.

The remainder of this article is structured as follows. \secref{sec:background} provides the necessary scientific background and introduces the data used in our analysis, \secref{sec:modeldesign} introduces discrepancy modeling and presents our spatial transport error model (STEM), \secref{sec:constraints} describes the inference procedure to fit these models as well as how we select the best-fitting model,  \secref{sec:results} presents the results of our study in Central Africa, and \secref{sec:discussion} discusses the interpretation of our results in the greater context of discrepancy modeling for climate systems and concludes. For reproducibility and reuse, our code is publicly available online at \url{https://github.com/erik-a-bensen/AeroSTEM}.

\section{Scientific Background and Data}
\label{sec:background}

To ground our statistical approach, we describe the physical quantities of interest, the specific regional focus of our study, and the observed variables used to constrain our simulator. 

\subsection{Effective Radiative Forcing and the Radiative Effect of Smoke}
The primary metric for assessing human influence on global climate is Effective Radiative Forcing (ERF). ERF quantifies the change in Earth's net radiative flux---the difference between incoming solar radiation and outgoing infrared radiation---relative to the pre-industrial baseline of 1750 \citep{forster_2021_ipcc}. Mathematically, radiative flux and forcing are expressed as
\begin{equation}
\begin{split}
    \text{RadiativeFlux} &= \text{IncomingRadiation} - \text{OutgoingRadiation} \\
    \text{ERF} &= \text{RadiativeFlux}_{\text{Present}} - \text{RadiativeFlux}_{1750}.
\end{split}
\end{equation}

Estimating ERF is a central goal of climate science, yet it remains one of the most uncertain quantities in climate projections \citep{bellouin_2020_bounding}. This uncertainty comes from the complex, poorly constrained physical features used to calculate it. Because ERF is not empirically measurable, it must be derived using numerical simulators. The wide range of ERF estimates in current climate models is largely driven by our limited understanding of how aerosols influence cloud formation and radiation transfer.

To reduce the scope of the problem, we focus on a more specific quantity: the Radiative Effect of smoke (RE$_{\rm{smoke}}$). This effect measures the change in radiative balance specifically due to the presence of smoke
\begin{equation}
    \text{RE}_{\text{smoke}} = \text{RadiativeFlux}_{\text{Smoke}} - \text{RadiativeFlux}_{\text{NoSmoke}},
\end{equation}
where $\text{RadiativeFlux}_{\text{Smoke}}$ is the present day radiative flux in the presence of smoke and $\text{RadiativeFlux}_{\text{NoSmoke}}$ is the same flux without the presence of smoke.

While RE$_{\rm{smoke}}$ is also an unobservable quantity derived from simulators, it is more physically focused making it easier to investigate than the global, multi-century scope of ERF. By constraining the parameters that govern RE$_{\rm{smoke}}$, we can improve the fidelity of the underlying processes that contribute to global ERF calculations. Beyond its role in ERF, RE$_{\rm{smoke}}$ is also important in its own right. Fire activity varies considerably from year to year and is expected to change in the future with shifts in climate and land use, so changes in the radiative effect of smoke could themselves influence regional and global temperatures.

\subsection{Open Biomass Burning in Central Africa}
Our analysis focuses on Central Africa, a region characterized by massive seasonal fires, thought to be mainly agricultural in origin, between June and September. These fires are part of a broader continental pattern that makes Africa the single largest source of biomass burning aerosols globally, accounting for approximately 70\% of the world's total burned area and roughly half of global fire-related carbon emissions \citep{ramo_2021_african, van_der_werf_2017_global, ichoku_2016_biomass}. During the burning season, these fires release vast quantities of carbonaceous smoke that is transported westward over the equatorial Atlantic Ocean, where it interacts with a semi-permanent stratocumulus cloud deck \citep{redemann_2021_oracles, zuidema_2016_smoke}.

This specific geographical and meteorological setting highlights why standard statistical discrepancy models may not be sufficient in atmospheric contexts. The primary source of error in this region is frequently meteorological: a slight shift in simulated wind fields or plume injection heights (in the presence of wind shear) can displace an entire smoke plume in the model relative to the location captured by satellites. This leads to a double penalty effect, where a model output is penalized both for predicting a plume where none exists and for missing a plume where one is observed, even if the simulated plume structure and magnitude are physically realistic \citep{gilleland2009intercomparison}. Because these displacements are fundamentally different from random point-wise noise, we posit that they require a structural treatment of the model discrepancy that accounts for spatial misalignment.

\subsection{Aerosol Optical Depth (AOD)}
To bridge the gap between model-derived RE and the physical world, we utilize Aerosol Optical Depth (AOD) as our primary observational metric. AOD is a dimensionless measure of the solar radiation extinguished by aerosols as it travels through a vertical column of air \citep{remer_2005_modis}
\begin{equation}
    \%\text{Unextinguished} = 100 e^{-\text{AOD}}.
\end{equation}
Here, extinguished means either absorbed or scattered, and a substantial fraction of light is scattered forwards. Importantly, it is both observable via satellite and also available from the climate simulator. While AOD is the result of a vertical integration through the atmosphere, it functions as a spatial density across the 2D horizontal domain. It represents the total aerosol loading assigned to a specific coordinate on the Earth's surface. This is important for how we design our spatial transport model in Section \ref{sec:swe}.

\subsection{Data and Simulations}\label{sec:data}
To quantify the presence of aerosols, we use AOD from the MERRA2 reanalysis data product \citep{randles_merra-2_2017,gelaro_modern-era_2017}, which is publicly available from NASA Earthdata \citep{earthdataMERRA2AOD}. For our time period of interest, MERRA2 assimilates AOD measured by the MODerate-resolution Imaging Spectroradiometer (MODIS) instruments on NASA’s Aqua and Terra satellites using the GEOS-5 atmospheric model and assimilation system \citep{rienecker_merra_2011} coupled to the GOCART aerosol module \citep{chin_tropospheric_2002,colarco_online_2010}. These satellites offer twice daily measurements with near global coverage; however, the MODIS measurements have between 30-60\% missing locations for each of the times we considered. This missingness occurs from a combination of gaps in the satellite observation trajectories and poor behavior of the MODIS instrument when measuring AOD over highly reflective surfaces like clouds and deserts. Additionally, we found that MODIS measurements near the boundaries of missing data regions appear to be outliers. The MERRA2 assimilation procedure estimates the missing data values and also mitigates the effect of these problematic outliers, which is why we use the reanalysis product rather than the MODIS measurements directly.

We focus on three days of data over a spatial region in Central Africa from Latitude $15^\circ$S to $5^\circ$N and Longitude $0^\circ$ to $25^\circ$E on August 1, 7, and 14, 2017 at 12:20pm UTC. We chose this time period because of PPE data availability and the alignment with the agricultural burning season in the area, which causes a high aerosol output. This time period also coincides with an aircraft measurement campaign that provides alternative data sources for future independent validation of these results.

We compare these measurements with a perturbed parameter ensemble of predictions from the atmosphere-only configuration of the UKESM1 Earth System model   \citep{sellar_ukesm1_2019}. These simulations use the method presented by \citet{telford_technical_2008} to nudge the outputs to the observed weather conditions during our study time period. Each model output in the ensemble was run with a different value of 12 input parameters related to aerosol emissions, solar radiation interactions, and cloud physics. These parameters were chosen because previous work suggests that the radiative effect of smoke should be more sensitive to these parameters than other choices \citep{regayre_identifying_2023}. 
The 12 parameters and their respective ranges of interest which were determined by expert elicitation are detailed in the supplementary material \citep{supp}. Due to computational restrictions, we focus our analysis on only two of these parameters which have the greatest effect on the simulated smoke outputs: the smoke emissions and the dry deposition of accumulation mode aerosol.   Since the simulator is computationally expensive to run, we use pixel-wise Gaussian process emulators that are trained on 121 simulation evaluations sampled using Latin Hypercube sampling from the 12 dimensional parameter space. For details, see the surrogate model procedure described by \citet{carzon_statistical_2023, carzon_statistical_2025}. We have access to emulator predictions for 10,000 values of the 12 input parameters that are sampled uniformly within their elicited ranges. The emulator prediction data set of twice-daily predictions from August 1-14 2017 for a larger spatial region (which includes the subset used in this work) from Latitude $45^\circ$S to $15^\circ$N and Longitude $60^\circ$W to $45^\circ$E is publicly available on Zenodo \citep{sanchez2026}.

Finally, to align the resolution of the climate model and the observations, we regrid the MERRA2 data from its native resolution $0.5^\circ\times0.625^\circ$  to the $1.25^\circ\times1.875^\circ$ resolution used by the UKESM1 model by taking a weighted average of the MERRA2 grid boxes that lie within the grid box of the simulator output where the weights are the proportion of the MERRA2 grid box that lies within the simulator grid box. We use this method because it is a simple conservative regridding scheme which preserves averages of the AOD over space and, in particular, preserves the total amount of aerosol content in the measurement. This regridding method also allows us to estimate the error due to the regridding procedure which serves as one of the observational sources of error. To do this we use the sample variance of the mean of the weighted MERRA2 gridboxes that are averaged to the scale of the simulator.

\section{Model discrepancy design}\label{sec:modeldesign}
In order to compare the simulation predictions with the assimilated satellite observations, we postulate the following generative model of the satellite observations
\begin{equation}
    \label{setting}
    z(\bx, t) = {f}(\bx,t ;\bu^*) + \varepsilon_{\bx,t},
\end{equation}
where $z(\bx,t)$ is the satellite measurement of AOD at spatial location $\bx$ and time $t$, $\bu^*$ is the vector of true, unknown, input parameters to the simulator $f$ and $\varepsilon_{\bx,t}$ is an error term. The supplementary material \citep{supp} provides a reference for this notation. 

We expect the climate model to have non-negligible systematic misspecifications arising from simplifications and approximations of complex atmospheric processes. So to address this, we follow the discrepancy modeling literature \citep{kennedy_bayesian_2001,brynjarsdottir2014learning} and decompose the error term $\varepsilon_{\bx,t}$ in \eqref{setting} into two parts
\begin{equation}\label{sim_model_add}
  \begin{split} 
    z(\bx, t) &= {f}(\bx,t ;\bu^*) + \varepsilon_{\bx,t,obs} + \varepsilon_{\bx,t,other},
    \end{split}
\end{equation}
where $\varepsilon_{\bx,t,obs}$ represents error in the observations and $\varepsilon_{\bx,t,other}$ represents other unaccounted for errors, including the model discrepancy error. Then, following \citet{carzon_statistical_2023,carzon_statistical_2025}, we replace the simulator prediction with an emulator prediction plus an emulation error
\begin{equation}\label{emu_model_add}
  \begin{split} 
    z(\bx, t) &= \hat{f}(\bx,t ;\bu^*) + \varepsilon_{\bx,t,emu} + \varepsilon_{\bx,t,obs} + \varepsilon_{\bx,t,other}
    \end{split},
\end{equation}
where $\hat{f}$ is the emulator mean response conditional on the training data $D_{train}$ and $\varepsilon_{\bx,t,emu}$ is the emulator uncertainty. This is the model investigated in \citet{carzon_statistical_2023,carzon_statistical_2025} who present a framework to infer constraints on $\bu^*$ while accounting for the systematic model misspecification in a data-dependent way.
With our available data, both $\hat{f}$ and $\var (\varepsilon_{\bx,t,emu})$ are available in closed form from a Gaussian process emulator, and we use the regridding error described in Section~\ref{sec:data} for $\var (\varepsilon_{\bx,t,obs})$.

In this work, we investigate whether this treatment of the model discrepancy actually captures all the ways we expect these climate models to be misspecified. In particular, when nudging the model to match observed weather conditions, one needs to specify the locations of smoke sources, plume injection height, and some information about the atmospheric dynamics such as the winds. This means that a smoke plume due to an agricultural burn can easily be shifted in space with a potentially distorted shape due to the compounding effects of these misspecifications. Due to the double penalty effect, such a misspecification is not easily captured by the additive error term $\varepsilon_{\bx,t,other}$.

\subsection{Spatial Transport Error Model (STEM)}\label{sec:swe}

To write down a model of the climate model discrepancy that better captures spatial transport of the simulator outputs, we propose the following error model that uses random \tmaps acting on the spatial location of the simulator
\begin{equation}
  \label{main_model}
  \begin{split} 
  z(\bx, t) &= \abs{\det \jac[T\inv(\bx)]}f(T\inv(\bx),t ;\bu^*) + \varepsilon_{\bx,t,obs} + \varepsilon_{\bx,t,other},
  \end{split}
\end{equation}
where the \tmap, $T:\reals^2\to\reals^2$, is a random function that represents the spatial transport model discrepancy and $\jac$ represents the Jacobian operator. 

In this model, $f(T\inv(\bx))$ means that when the model is run at location $\bx'$ this output actually corresponds to the observed location $\bx=T(\bx')$. Therefore, to evaluate the output of the simulator at the observed location $\bx$, we need to run the simulator at $T\inv(\bx)$. The Jacobian term, $\abs{\det \jac[T\inv(\bx)]}$, is added to preserve the spatial integral of the AOD outputs of the simulator which quantifies the total aerosol content in the region. This is a desired property of the transformed simulation output, since some of the physical parameters we are trying to infer, like sea spray and smoke emissions, directly affect the total aerosol content output by the simulator.

Since we are not comparing the measured AOD directly with the simulator but rather with an emulator, we model the simulator output as the emulator prediction plus the emulator uncertainty as follows:
\begin{equation}\label{emu_model_sw}
  \begin{split} 
    z(\bx, t) &= \abs{\det \jac[T\inv(\bx)]}\parens{\hat{f}(T\inv(\bx),t ;\bu^*) + \varepsilon_{T\inv(\bx),t,emu}} + \varepsilon_{\bx,t,obs} + \varepsilon_{\bx,t,other}.
    \end{split}
\end{equation}
For this work, we assume the emulator and measurement errors are Gaussian as was done by \citet{carzon_statistical_2023, carzon_statistical_2025}; however, we consider different definitions of the additive model discrepancy term: one with no additive discrepancy error $\varepsilon_{\bx,t,other}=0$, one with independent additive Gaussian error \citep{carzon_statistical_2023,carzon_statistical_2025} such that $\varepsilon_{\bx,t,other} \overset{\scriptscriptstyle{iid}}{\sim} N(0,\asd^2)$ and one with a spatially correlated Gaussian process error \citep{kennedy_bayesian_2001,brynjarsdottir2014learning} such that $\varepsilon_{\bx,t,other} \sim \GP(0,K_{\apars})$ where $K_{\apars}$ is the anisotropic exponential covariance kernel with independent time components
\begin{equation}
    K_{\apars}(\bx_t,\bx_{t'}') = \piecewise{
    \asd^2 \exp(-\norm[\Sigma_{\alv}]{\bx_t - \bx_{t'}'}), & t=t', \\
    0, & t\neq t',
    }
\end{equation}
where $\apars = [\asd,\alx, \aly]^T$, $\Sigma_{\alv} = \text{Diag}([(\tlx^{v})^2, (\tly^{v})^2])$, and $\norm[\Sigma]{\bm{x}}^2 = \bm{x}\T \Sigma\inv \bm{x}$.

\begin{figure}[th]
    \centering
    \includegraphics[width=0.95\linewidth]{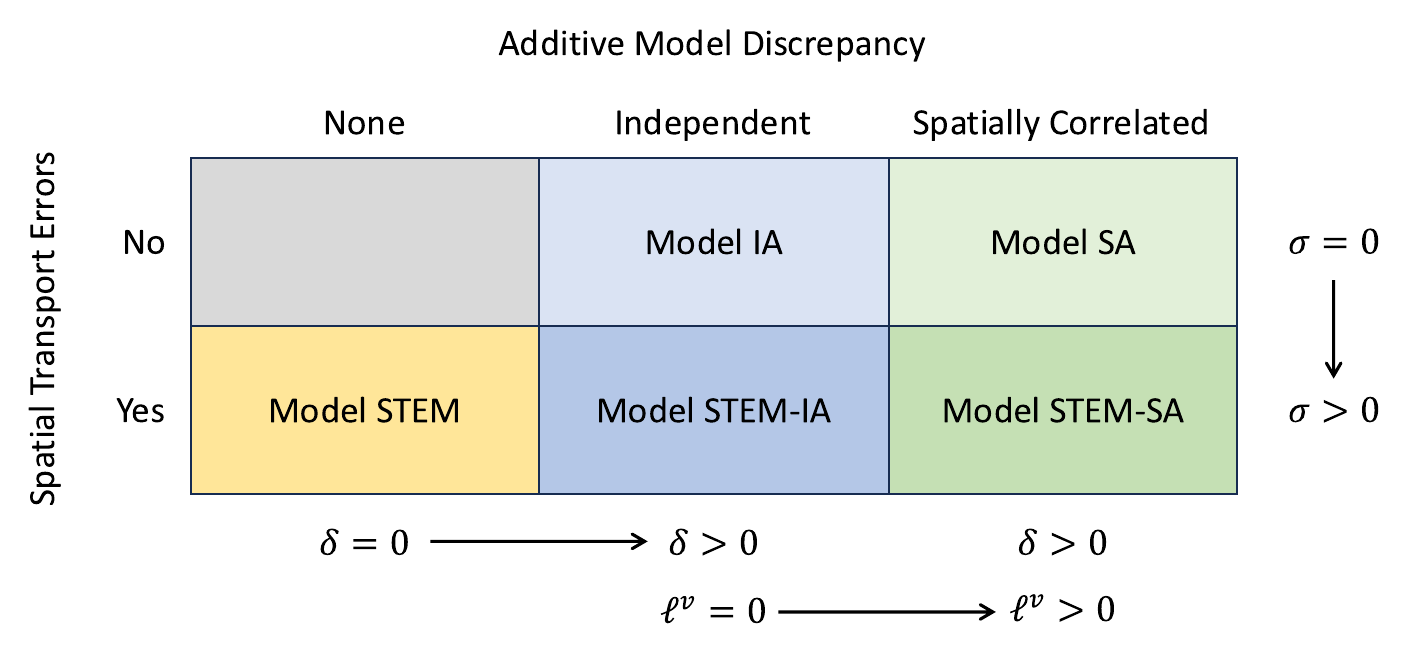}
    \caption{Comparison of the five nested discrepancy models explored in this paper.}
    \label{fig:testingmodels}
\end{figure}

This gives us five separate models that we will compare in this paper. We will refer to \eqref{emu_model_add} with an independent additive error as Model IA and with a spatially correlated additive error as Model SA. Then we will refer to \eqref{emu_model_sw} with no additive error as Model STEM, with an independent additive error as Model STEM-IA, and with a spatially correlated additive error as Model STEM-SA. The relationship between these models is summarized in \figref{fig:testingmodels} and how we select between these models is discussed in \secref{sec:modelselection}. We do not consider the model without either error as that model has no handling of the systematic model discrepancy. Note that all of these models contain the measurement error $\varepsilon_{\bm{x},t,obs}$, only the systematic discrepancy changes between models. For brevity, throughout this manuscript we will derive results in terms of Model STEM-SA since it is the most general of the five models and contains all the other models as special cases.

\subsection{Transport Map Distribution}

\begin{figure}[th]
  \centering
  \includegraphics[width=\textwidth]{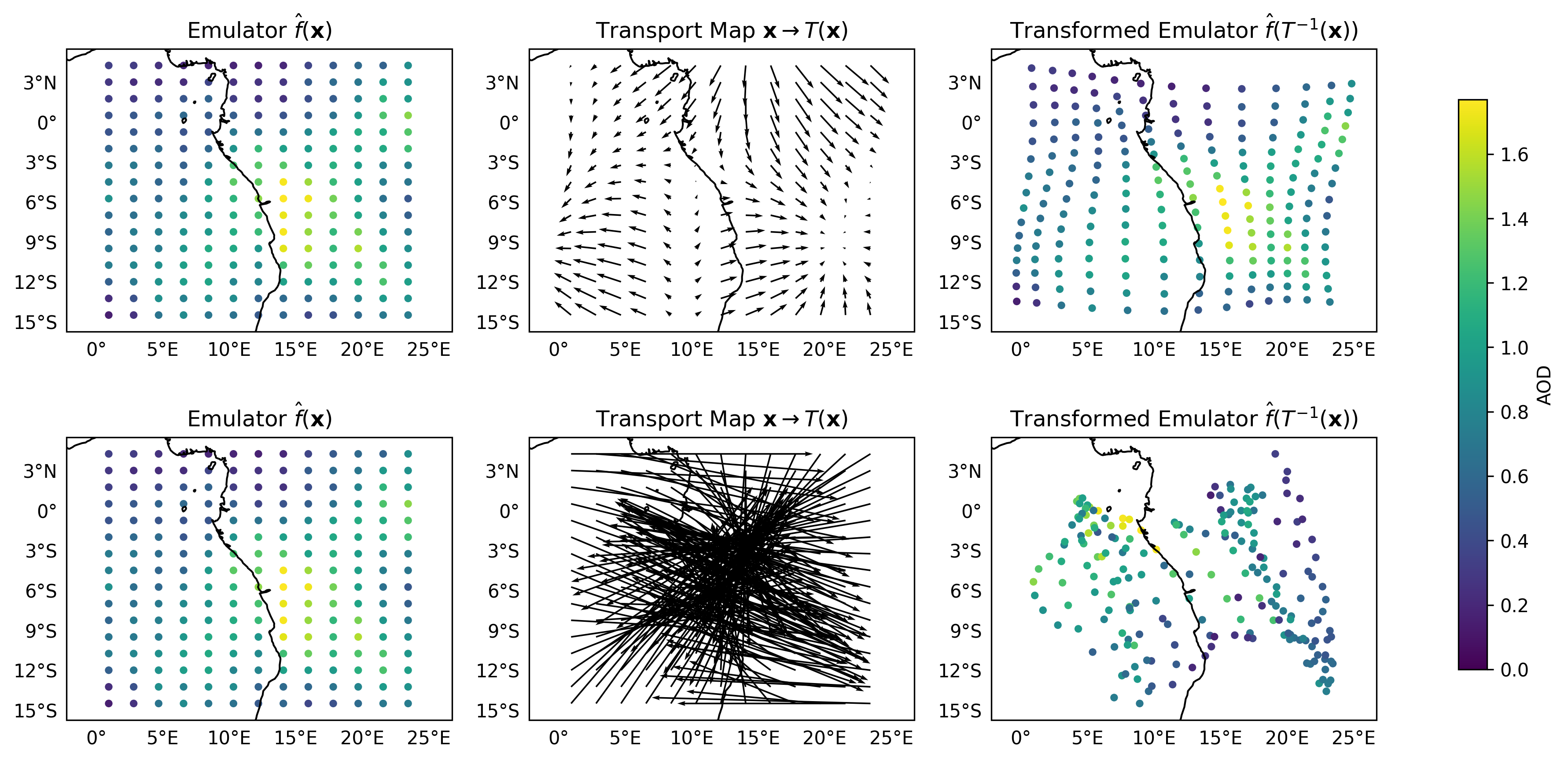}
  \vspace{-0.5cm}
  \caption{Two example transport maps. (Top) A well behaved \tmap defined as the gradient of a convex function that preserves the spatial structure of the simulation output. (Bottom) A poorly behaved \tmap defined as the gradient of an arbitrary function that destroys the spatial structure of the simulation output.}\label{transport_example}
\end{figure}

The next key component of our spatial transport error model is specifying the distribution these random \tmaps follow. We need them to be flexible enough to model the complex spatial transport errors we may see from the simulator; however, at the same time, we need them to preserve the overall spatial structure of the simulation output. To illustrate this, \figref{transport_example} shows two example transport maps. In each row, the left column shows the original simulation output, the middle column shows a vector field of displacements according to the \tmap $T$ and the right column shows the resulting transformed simulation output. In the displacement field, the tail of each arrow represents the original location of the simulator output, and the head of the arrow represents the final location after the point has been moved by the \tmap. The top row shows a \tmap where locations that are next to each other before the \tmap is applied are still next to each other after the \tmap has been applied. This preserves spatial features such as the high AOD plume at the center of the simulation. In contrast, the bottom row shows a \tmap where the spatial structure is destroyed and there is no noticeable remnant of the high AOD plume after the \tmap is applied.

We can preserve the alignment of spatial features using a cyclically monotone transformation \citep{rockafellar_characterization_1966}, which is a generalization to vector valued functions of univariate, monotone functions that preserve the order of inputs. Mathematically, let $U$ be a nonempty subset of $X$. Then a function $f: U\to X$ is cyclically monotone if for every $m\in\naturals$, and for every set of points $\bx_1,\hdots,\bx_m\in U$ with $\bx_{m+1} = \bx_1$ we have
\begin{equation}\label{cyclic}
    \sum_{i=1}^m \abracs{\bx_{i+1}, f(\bx_{i+1}) - f(\bx_i)} \geq 0.
\end{equation}
To build intuition about this property we can consider $X=\reals^2$ as is the case in our problem. If we start with a set of $m$ points, we can order them by connecting them in a cycle. Then a cyclically monotone transformation $f$ can arbitrarily stretch and distort the points as long as after the transformation the cycle still holds in the same direction. $f$ cannot transform the points so that the cycle crosses itself or reverses direction. This formalizes the notion of spatial structure preservation shown in \figref{transport_example}.

Rockafellar's theorem \citep{rockafellar_characterization_1966} states that a transformation is cyclically monotone if and only if it is contained in the sub-differential of a convex function.  Moreover, if the underlying convex potential function is differentiable everywhere, then the sub-gradient reduces to the gradient. This motivates our model of random \tmaps as the gradient of random, twice-differentiable, convex functions
\begin{equation}\label{cgp}
  \begin{split}
    T(\bx) &= \grad \phi(\bx); \quad \jac T(\bx) = \hess \phi(\bx); \quad \phi \sim \CGP(\mu(\bx), K_{\tpars} (\bx,\bx')),
  \end{split}
\end{equation}
where $\hess$ represents the Hessian operator and $\CGP(\mu,K)$ is the distribution of a convex Gaussian process which is defined as the distribution $\GP(\mu,K)$ with support truncated to include only convex functions. We consider Gaussian processes because they are highly flexible and likely to capture a lot of the horizontal error movements that we expect. Standard covariance families, such as the Mat\'ern or squared exponential, also provide an easy way to ensure the process realizations are twice differentiable so that the model is well defined. Additionally, we can use existing methods to sample truncated multivariate Gaussians to sample point-wise convex approximations of the convex Gaussian process as described in Section~\ref{sec:tmaps}.

For this work, we use the mean function $\mu(\bx) = \frac{1}{2}\norm[2]{\bx}^2$ and select the covariance function, $K_{\tpars}$, as the anisotropic squared exponential covariance kernel 
\begin{equation}\label{knu}
    K_{\tpars}(\bx, \bx') = \tsd^2\exp\parens{-\frac{1}{2}\norm[\Sigma_{\tlv}]{\bx-\bx'}^2},
\end{equation}
where ${\tpars} = [\tlx, \tly, \tsd]\T$ and $\Sigma_{\tlv}=\text{Diag}(\mat{\tlx^2&\tly^2})$. With this kernel, the process is infinitely differentiable, which makes the derivatives defining the \tmap and its Jacobian well defined. It also aligns with our expectation that these \tmaps will look smooth since model misspecification caused by atmospheric dynamics is unlikely to change sharply in space. 
With this mean function, the mean gradient of the untruncated process is the identity which is analogous to the vertical error distributions having mean zero. Due to the truncation of the support, this mean function is no longer exactly the mean of the convex process; however, it is still the most likely realization. 

\section{Fitting Spatial Transport Error Models}\label{sec:constraints}
\subsection{Neural Inference Procedure}\label{sec:neural}
In this work, we consider AOD measurements that are 1 week apart. Since AOD can change rapidly over a few days, this time difference is large enough so that we expect the measurements at each time step to be approximately independent. Under this assumption, the likelihood of the STEM is as follows:
\begin{equation}\label{full_likelihood}
    \mcL(\bu, \apars, {\tpars};\bz_1,\hdots,\bz_n) = \prod_{t=1}^n \int  p(\bz_t|T_t,\bu,\apars)p(T_t|{\tpars})dT_t,
\end{equation}
where $p(\bz_t|T_t,\bu,\apars)$ is the conditional density of the measurement of AOD $\bz_t$ at time $t$ given the \tmap $T_t$ and $p(T|{\tpars})$ is the density of the discretized convex Gaussian process distribution with covariance kernel $K_{\tpars}$. This integral is very high dimensional ($d \approx 1000$) and is not analytically computable due to the truncated support of $p(T|{\tpars})$. A common way to handle this type of an intractable integral is to replace it with its Monte Carlo version

\begin{equation}
    \label{mcint}
    \mcL(\bu, \apars, {\tpars};\bz_1,\hdots,\bz_n) \approx \prod_{t=1}^n \frac{1}{m}\sum_{i=1}^m  p(\bz_t|T_{t,i},\bu,\apars);\quad\quad T_{t,i}\sim p(T|{\tpars}).
\end{equation}
However, this leads to a high variance estimate for any reasonable number of sampled \tmaps $m$. This is a common issue in Bayesian modeling, where the likelihood is highly concentrated with respect to the prior, so evaluating a Monte Carlo integral by sampling from the prior leads to high variance estimates. Traditionally, this issue is addressed by using importance sampling or other variants thereof \citep{robert2004monte}; however, this is not possible in our situation because there are no tractable proposal densities that share the same truncations as $p(T|\tpars)$ and if we sample from an untruncated proposal density, the probability mass within the convexity constraints is vanishingly small for large regions of the \tmap parameter space.

Neural simulation-based inference \citep{Cranmer2016, cranmer_frontier_2020} enables us to bypass the evaluation of this kind of an intractable integral based on samples of $(\bz_i,\bu_i,\apars_i,\tpars_i)$. So, as long as it is fast to simulate $\bz_i$ for a given set of parameters $(\bu_i, \apars_i, \tpars_i)$, it is possible to train a neural network to learn a surrogate model for the intractable likelihood \citep{walchessen_neural}. With these techniques, the neural model learns to implicitly marginalize over the \tmaps $T$ and thereby skips evaluating the problematic integral.

\subsubsection{Learning a Neural Likelihood}
To train these neural classifiers, we rely on the classifier trick \citep{Cranmer2016}. Consider the following two classes:
\begin{equation}
    \mcC_1: \quad \bz_1^1, \hdots, \bz_n^1 \simiid p_1,\quad \mcC_2: \quad \bz_1^2, \hdots, \bz_m^2 \simiid p_2.
\end{equation}
We can train a classifier $h(\bz)$ to separate $\mcC_1$ from $\mcC_2$ by minimizing the binary cross entropy loss. This loss is minimized by the following optimal classifier
\begin{equation}\label{classeq}
    h(\bz) := P(\mcC_1|\bz) = \frac{p(\bz|\mcC_1)P(\mcC_1)}{p(\bz|\mcC_1)P(\mcC_1) + p(\bz|\mcC_2)P(\mcC_2)} = \frac{\gamma \frac{p(\bz|\mcC_1)}{p(\bz|\mcC_2)}}{1+ \gamma \frac{p(\bz|\mcC_1)}{p(\bz|\mcC_2)}} = \frac{\gamma \frac{p_1(\bz)}{p_2(\bz)}}{1+ \gamma \frac{p_1(\bz)}{p_2(\bz)}},
\end{equation}
where $\gamma = P(\mcC_1)/P(\mcC_2)$ is the ratio of marginal class probabilities. Solving for the density ratio $p_1(\bz)/p_2(\bz)$ gives
\begin{equation}\label{oddseq}
    \frac{p_1(\bz)}{p_2(\bz)} = \frac{1}{\gamma}\frac{h(\bz)}{1-h(\bz)} = \frac{\odds[h(\bz)]}{\gamma}.
\end{equation}
This means that the trained classifier $h(\bz)$ is implicitly learning the density ratio.

\citet{walchessen_neural} show that one can strategically pick the classes $\mcC_1$ and $\mcC_2$ so that a transformation of the classifier output is proportional to the likelihood. Let $\btheta$ be the parameter vector of interest in the model $\bz \sim p_{\btheta}$. We can then choose the following classes for samples of tuples $(\bz,\btheta)$:
\begin{equation}
    \begin{split}
        &\mcC_1:\quad (\bz_1^1,\btheta_1^1),\hdots,(\bz_n^1,\btheta_n^1)\simiid p(\bz,\btheta) \\
        &\mcC_2:\quad (\bz_1^2,\btheta_1^2),\hdots,(\bz_m^2,\btheta_m^2)\simiid p(\bz)p(\btheta).
    \end{split}
\end{equation}
We can interpret $\mcC_1$ as tuples $(\bz_i,\btheta_i)$, where $\btheta_i$ generated the observation $\bz_i$ and $\mcC_2$ as tuples where $\bz_i$ and $\btheta_i$ are independent of each other (in practice this is obtained by randomly permuting the $\btheta_i$s from $\mcC_1$). If we set $n=m$ then $P(\mcC_1) = P(\mcC_2) = 1/2$ and we can follow the same algebra as shown in Equations \eqref{classeq}-\eqref{oddseq} to get
\begin{equation}\label{eq:nl}
    \odds[h(\bz,\btheta)] = \frac{p(\bz,\btheta)}{p(\bz)p(\btheta)} = \frac{p(\btheta | \bz)}{p(\btheta)} = \frac{p(\bz|\btheta)}{p(\bz)} \propto \mcL(\btheta ; \bz),
\end{equation}
where $\mcL(\btheta ; \bz)$ denotes the likelihood and the classifier $h$ is now a function of both the observation $\bz$ and the parameters $\btheta$.

We found empirically that the neural classifier struggles to accurately learn the dependence on the parameters for medium to high dimensional $\btheta$. In our setting $\btheta \in \reals^6$ for model STEM-IA and $\btheta \in \reals^8$ for model STEM-SA. In both cases, we found that a single neural classifier predominantly learns the ``easy'' $\asd$ dependence and struggles to learn the dependence on the other parameters. To fix this issue, we instead train telescoping ratio estimators, described next.

\begin{note}
    The latter two ratios shown in \eqref{eq:nl} are equivalent by applying Bayes' rule. However, depending on the literature, one is typically preferred over the other. In neural Bayesian methods, it is predominantly denoted as $\frac{p(\btheta | \bz)}{p(\btheta)}$, whereas in neural frequentist methods it is denoted as $\frac{p(\bz|\btheta)}{p(\bz)}$. We present both notations as it is easier to derive telescoping ratio estimators using the Bayesian notation; however, the majority of this paper will use the frequentist notation.
\end{note}

\subsubsection{Telescoping Ratio Estimation}\label{sec:tre} Telescoping ratio estimators (TREs) allow us to decompose the learning problem so that we can separately learn the dependence on each parameter with fewer samples \citep{leonte_tre,rhodes_telescoping_2020}. We derive the TRE estimator for model STEM-SA as follows:
\begin{equation}
    \begin{split}
        \frac{p(\bz,\btheta)}{p(\bz)p(\btheta)} &= \frac{p(\btheta|\bz)}{p(\btheta)}\\
        &\overset{(i)}{=} \frac{p(\tlv, \tsd, \alv, \asd, \bu|\bz)}{p(\tlv)p(\tsd)p(\alv)p(\asd)p(\bu)}\\
        &\overset{(ii)}{=} \frac{p(\tlv | \tsd, \alv, \asd, \bu, \bz)}{p(\tlv)}\frac{p(\tsd | \alv, \asd, \bu, \bz)}{p(\tsd)}\frac{p(\alv| \asd, \bu, \bz)}{p(\alv)}\frac{p(\asd| \bu, \bz)}{p(\asd)}\frac{p(\bu| \bz)}{p(\bu)},
    \end{split}
\end{equation}
where $(i)$ uses the fact that $p(\btheta)$ is known and is a product distribution, and $(ii)$ decomposes the numerator into its conditionals. See \citet{leonte_tre} for the case where $p(\btheta)$ is not a product distribution. Rewriting this product of ratios in the neural frequentist notation, we get

\begin{equation}\label{eq:corrtre}
        \mathcal{L}(\btheta; \bz) \propto 
        \underbrace{\frac{p(\tsd, \alv, \asd, \bu, \bz| \tlv)}{p(\tsd, \alv, \asd, \bu, \bz)}}_{\tlv \text{ Classifier}}
        \underbrace{\frac{p(\alv, \asd, \bu, \bz| \tsd)}{p(\alv, \asd, \bu, \bz)}}_{\tsd \text{ Classifier}}
        \underbrace{\frac{p(\asd, \bu, \bz| \alv)}{p(\asd, \bu, \bz)}}_{\alv \text{ Classifier}}
        \underbrace{\frac{p(\bu, \bz| \asd)}{p(\bu, \bz)}}_{\asd \text{ Classifier}}
        \underbrace{\frac{p(\bz|\bu)}{p(\bz)}}_{\bu \text{ Classifier}}.
    \end{equation}
This means that we can train a separate neural classifier to learn the dependence on each group of 1-2 parameters. See the supplementary material for details on how each classifier is trained \citep{supp}.

\subsubsection{Neural Network Architecture}\label{nn:arch} 
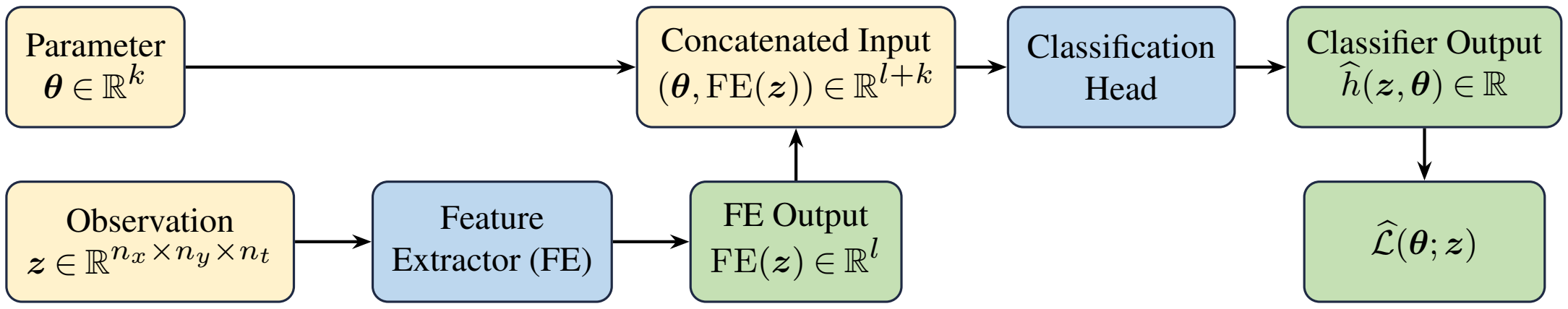
\begin{figure}[ht]
    \centering
    \begin{tikzpicture}[
        font=\footnotesize,
        node distance=0.7cm,
        nlbox/.style={draw=nledge, line width=0.6pt, rounded corners=4pt,
                      align=center, minimum height=1.1cm, inner xsep=5pt},
        nlinp/.style={nlbox, fill=nlyellow},
        nlnet/.style={nlbox, fill=nlblue},
        nlout/.style={nlbox, fill=nlgreen},
        nlarr/.style={-{Stealth[length=5pt]}, line width=0.8pt},
    ]
        \node[nlinp, anchor=west] (z) at (0.3pt,0)
            {Observation\\ $\bz\in\mathbb{R}^{n_x\times n_y\times n_t}$};
        \node[nlnet, right=of z] (fe) {Feature\\ Extractor (FE)};
        \node[nlout, right=of fe] (feout)
            {FE Output\\ $\mathrm{FE}(\bz)\in\mathbb{R}^{l}$};

        \node[nlinp, anchor=west] (theta) at (0.3pt,1.6)
            {Parameter\\ $\btheta\in\mathbb{R}^{k}$};
        \node[nlinp] (cat) at (feout |- theta)
            {Concatenated Input\\ $(\btheta,\mathrm{FE}(\bz))\in\mathbb{R}^{l+k}$};
        \node[nlout, anchor=east] (h) at (\linewidth-0.3pt,1.6)
            {Classifier Output\\ $\hat{h}(\bz,\btheta)\in\mathbb{R}$};
        \path (cat.east) -- (h.west)
            node[nlnet, midway] (head) {Classification\\ Head};

        \node[nlout, minimum width=2.2cm] (lik) at (h |- feout)
            {$\hat{\mathcal{L}}(\btheta;\bz)$};

        \draw[nlarr] (theta) -- (cat);
        \draw[nlarr] (z) -- (fe);
        \draw[nlarr] (fe) -- (feout);
        \draw[nlarr] (feout) -- (cat);
        \draw[nlarr] (cat) -- (head);
        \draw[nlarr] (head) -- (h);
        \draw[nlarr] (h) -- (lik);
    \end{tikzpicture}\vspace{-0.15cm}
    
    \caption{Flowchart of the neural likelihood model framework.}
    \label{fig:nlik}
\end{figure}

The framework for the neural likelihood model is shown in \figref{fig:nlik}. In this framework, the spatial field $\bz$ (a 3d matrix representing the spatial field observed over $n$ time points) is first input into a feature extractor. The output is then flattened and concatenated with the input parameters before being input into a classification head.

In previous work, \citet{walchessen_neural} used a convolutional neural network as a feature extractor. However, we found that traditional CNNs, regardless of size, struggled to learn the likelihood of our STEMs. We hypothesize that this is because traditional pooling layers make the spatial structure too coarse. This is detrimental because after pooling, many of the sub-pixel changes from the \tmaps are drowned out by this coarsening. Additionally, the distribution of the emulator outputs as well as their variances is highly nonstationary, which means that the spatial location of phenomena in the field is very important for the likelihood. This is in contrast to a typical CNN design that pools the spatial dimensions down to one pixel in order to learn the presence of identifying features regardless of where in the input image they occur. Finally, due to the convexity constraints, there are some potential long-distance dependencies that are not captured by the local CNN filter.

To address each of these issues, we remove the pooling layers from the CNN so that the output spatial dimensions are the same as the input dimensions. This allows the classification head to make use of the spatial locations.  Additionally, we add non-local layers that capture long range dependencies between pixels \citep{wang2018non}. One can think of these non-local layers as a precursor to modern attention mechanisms. However, we opt for the non-local layers instead of an attention based model because they are much easier to train and require less fine tuning. This is preferred since the TRE estimator requires training multiple models per likelihood surface. 

For i.i.d. spatial field observations, previous work has trained a neural surrogate model to estimate the likelihood of a single observation, and then the likelihoods were combined by adding log likelihood estimates for each observation \citep{walchessen_neural,shen2026keeping}. However, this is not possible for our setting because although the time steps are modeled as approximately independent, they are not identically distributed due to the differences in mean emulator values, emulator standard deviations and observation measurement error standard deviations that change over time. For this reason, we train a model that treats each time point as a separate input channel into the feature extractor. For more details on the exact architecture used, see the supplementary material \citep{supp}.

\subsection{Sampling Transport Maps}\label{sec:tmaps}

If $\phi$ follows a Gaussian process with covariance kernel $K(\bx,\bx')$ and $\bx=[x,y]\T$, then we can define the extended process $\tilde\phi$ as the following vector of derivatives of $\phi$
\begin{equation}
    \tilde{\phi} = \bracs{\del{\phi}{x}, \del{\phi}{y}, \del[2]{\phi}{x}, \frac{\partial^2 \phi}{\partial x \partial y}, \del[2]{\phi}{y}}\T.
\end{equation}
This extended process also follows a Gaussian process distribution with covariance structure given by
\begin{equation}
\cov\parens{\partial_a \phi(\bx),\partial_b' \phi(\vecb{x'})} = \partial_a \partial_b' K (\bx,\bx'),
\end{equation}
where $\partial_a$ and $\partial_b'$ denote one of the required derivative operations with respect to $\bx$ and $\bx'$ respectively. 

Let $\mcX$ represent the set of simulation output locations. We approximate the convex Gaussian process by enforcing that the sampled process is convex at every simulation output location, which is given by the following constraint set:
\begin{equation}\label{convex}
    \mcC = \cbracs{\tilde\phi \mid \phi_{xx}(\bx) \geq 0, \quad\phi_{xx}(\bx)\phi_{yy}(\bx) - \phi_{xy}(\bx)^2\geq 0 \quad \forall\bx\in\mcX}.
\end{equation}
Sampling a \tmap at the simulated locations therefore reduces to sampling a multivariate Gaussian with linear and quadratic inequality constraints. This allows us to use the exact Hamiltonian Monte Carlo (HMC) method developed by \citet{pakman_exact_2014}, which we implemented in Python with code available at \citet{bensen_tmghmc}. 

Constrained HMC is a Markov chain Monte Carlo method where a sample is generated by treating the previous sample as a physical particle that evolves in time up to some stopping time $t_s$ according to Hamiltonian equations of motion (EOMs). These EOMs are determined by the negative log-density of the desired sampling distribution. Constraints represent regions where the negative log-density is infinite, thus, in practice, constrained HMC solvers typically evolve the particle by numerically integrating the unconstrained Hamiltonian EOMs until the particle reaches a constraint boundary. Then, they elastically reflect the particle's momentum off of the boundary and continue integrating the EOMs with this reflected momentum until the stopping time is reached. Finally, an accept-reject step is performed where the acceptance probability is based on the error from numerically integrating the EOMs. Exact HMC leverages the fact that for a multivariate Gaussian, the Hamiltonian trajectories are known analytically. Additionally, for any starting position and momentum, the time to reach a constraint boundary, or ``hit time'', is known analytically for linear and quadratic constraints. The Exact HMC method starts by sampling a random momentum and then computes the hit times to all constraints. Then, the sampler either evolves the particle to $t_s$ if the smallest hit time is larger than $t_s$, or the sampler evolves the particle to the constraint boundary with the smallest hit time, reflects the momentum and recomputes new hit times to the constraints. Since the Hamiltonian trajectories are analytic, there is no integration error and the final accept-reject step always accepts. For more details see \citet{pakman_exact_2014}.

\begin{algorithm}[t]
    \caption{Convex Gaussian process sampling algorithm}\label{sampling}
    \begin{algorithmic}[1]
    \Require Locations $\mcX$, process parameters ${\tpars}$, samples $n$, burn-in samples $n_B$, initial sample $\tilde\phi_0$
    \State Compute covariance matrix $\Sigma_{\tpars}$
    \State Select constraint set $\tilde\mcC$ according to \eqref{constraint_combined}
    \State Construct HMC sampler $\mcH(\bx,\tilde\mcC)$ 
    \State Run $\mcH$ for $n_B$ iterations using $\tilde\phi_0$ as an initial point 
    \State Set $i=1$
    \While{$i \leq n$}
    \State Sample $\tilde\phi$ from $\mcH$
    \If{$\tilde\phi\in \mcC$}
        \State Set $\tilde\phi_i=\tilde\phi$
        \State Set $i = i+1$
    \EndIf
    \EndWhile
    \State \textbf{return} $\tilde\phi_1,\hdots,\tilde\phi_n$
    \end{algorithmic}
\end{algorithm}

While exact HMC can sample distributions with quadratic constraints, sampling in that case is much more computationally intensive than with linear constraints. We found that it was more efficient to sample from a linearly constrained region and then use rejection sampling to sample the convex process for certain regions of the parameter space. Then we use the exact quadratic constraints for the other, ``hard-to-sample'' regions of the parameter space. This is due to a tradeoff in computation time between the number of linear constraint approximations used to more closely match the true convexity constraint and the rejection probability. To balance this tradeoff, we consider the following less restrictive set of linear constraints
\begin{equation}
    \label{constraints}
    \begin{split}
        \mcC_1 &= \cbracs{\tilde\phi \mid \phi_{xx}(\bx)\geq 0, \quad\phi_{yy}(\bx)\geq 0\quad \forall\bx\in\mcX},
    \end{split}
\end{equation}
which constrains the second derivatives to the positive orthant. To determine which constraint set to use, we define $\tsd_s=\frac{\tsd}{1.71}(\tlx^{-2}+\tly^{-2})^{1/2}$ as the rescaled standard deviation parameter. This parameterization was defined so that $\tsd_s$ is roughly proportional to the average distance a point is moved by the \tmap. 
Then we use the following approximate constraint set $\tilde\mcC$ depending on the \tmap covariance parameters
\begin{equation}
    \label{constraint_combined}
    \tilde\mcC = \piecewise{
        \mcC_1, & \tsd_s < 0.2, \\
        \mcC_1, & \tsd_s < 0.6\text{ and }\min\cbracs{\tlx,\tly} > 3, \\
        \mcC, & \text{otherwise}.
    }
\end{equation}
This constraint set uses the true convex constraints only for the ``hard-to-sample'' regions of the parameter space that have small length scales and/or large variances. Then we use this constraint set as the proposal distribution for a rejection sampling procedure, which is given in Algorithm~\ref{sampling}. We use the distribution mode, $\phi(\bx)=\frac{1}{2}\norm[2]{\bx}^2$, as the initial point for the HMC sampler, $2000$ burn-in iterations, and $4000$ samples per each \tmap parameter used in the neural inference procedure. 

\begin{note}[Constraint Set Parameterization] The specific cutoffs used in \eqref{constraint_combined} are specific to our simulation grid spacing. As a rule of thumb, we recommend using exact quadratic constraints for sampling efficiency when both of the following are true:
\begin{enumerate}
    \item At least one of the length scales is of similar scale to the grid spacing
    \item The average distance moved approaches the scale of the grid spacing
\end{enumerate}
\end{note}

\subsection{Model Selection Testing}\label{sec:modelselection}
The discrepancy models we evaluate in this work are constructed so that simpler models are nested within more complex models by fixing some parameter(s) to zero. This is shown in \figref{fig:testingmodels} where we obtain the additive-only models in the top row by setting the \tmap variance parameter $\tsd=0$. Similarly, we can derive the independent additive error models shown in the middle column by setting the additive length scale parameters $\alv = \vecb{0}$ and we can derive the STEM model from the STEM-IA or STEM-SA models by fixing the additive variance parameter $\asd=0$. This means that selecting the appropriate model reduces to a hypothesis testing problem. To determine whether adding the spatial transport errors is statistically significant, we can test the hypothesis 
\begin{equation}\label{swhypothesis}
    H_0: \quad \tsd=0; \quad\quad H_1:\quad \tsd>0.
\end{equation}
Similarly, to determine whether the additive model discrepancy error is significant, we can test the hypothesis
\begin{equation}\label{iahypothesis}
    H_0: \quad \asd=0; \quad\quad H_1:\quad \asd>0.
\end{equation}
Finally, to determine whether the spatially correlated additive model discrepancy is significant compared to the independent additive error, we can test the hypothesis
\begin{equation}\label{sahypothesis}
    H_0: \quad \alx=0\text{ and }\aly=0; \quad\quad H_1:\quad \alx>0\text{ or }\aly>0.
\end{equation}
It is common to use Wilks' theorem to perform tests of this form using the asymptotic distribution of the likelihood ratio test  \citep{wilks1938large}; however, all of these tests violate the usual regularity conditions for Wilks' theorem to hold. This is because, in all three cases, the null hypothesis is on the boundary of the parameter space since the variance parameters $\tsd$ and $\asd$ and the length scales $\alv$ are non-negative. Additionally, in \eqref{swhypothesis}, when $\tsd=0$, the \tmap length scales $\tlv$ have no effect, and in \eqref{iahypothesis}, when $\asd=0$, the additive length scales $\alv$ have no effect. All of these cases result in a singular model \citep{watanabe2009algebraic}. Finally, since we are only using three time steps and our spatial region is relatively small, it is unclear if we are in a regime where asymptotics are valid.

To address these issues, we use a parametric bootstrap procedure with a log neural likelihood ratio statistic
\begin{equation}\label{neurallr}
    \lambda(\bz) = \sup_{\btheta\in\Theta}\log \hat\mcL(\btheta;\bz) - \sup_{\btheta\in\Theta_0}\log \hat\mcL(\btheta;\bz),
\end{equation}
where $\hat\mcL$ denotes the neural surrogate likelihood, $\btheta = [\bu^T, \apars^T, \tpars^T]^T$ is the vector of model parameters, $\Theta$ is the parameter space used to train the neural likelihood, and $\Theta_0$ is the parameter space of the null hypothesis given in \eqref{swhypothesis}--\eqref{sahypothesis}. To perform the parametric bootstrap test, we do the following with $B=1000$ bootstrap samples:
\begin{enumerate}
    \item Estimate $\hat\btheta_0$ under the null hypothesis.
    \item Simulate $\bz_1^*,\hdots,\bz_B^*\sim \text{Null}(\hat\btheta_0)$.
    \item Compute observed statistic $\lambda(\bz)$ and bootstrap statistics $\lambda(\bz_i^*)$.
    \item Estimate the p-value $p=\frac{1}{B}\sum_{i=1}^B \mathbb{I}[\lambda(\bz_i^*) \geq \lambda(\bz)]$.
\end{enumerate}

It is important to note some details of this test for our specific scenario. For our problem, we know the analytic likelihood for models IA and SA so when testing \eqref{swhypothesis} we use the analytic MLE for $\hat\btheta_0$. This is important because, while neural likelihood estimates are accurate near their maximizer, they perform poorly far away from from their maximizer. In our setting, we find the log likelihood difference between the MLE for $\sigma_s$ and the null model which sets $\sigma_s=0$ to be very large ($\lambda\approx 10$ to $15$) for all STEM models. Thus, if we restrict the neural likelihood surface by fixing $\sigma_s=0$ and use it to estimate the MLE under the null, we are evaluating the neural surface far from its maximizer where it is known to be inaccurate. This can lead to an inconsistent estimate of the MLE under the null which would render the bootstrap procedure invalid. Using the known analytic likelihood for the null model fixes this issue.
Despite this behavior, we do use the neural likelihood evaluated in its tails for the test statistic \eqref{neurallr}. This is because the neural likelihood is only proportional to the true likelihood up to some unknown, data dependent constant. Using the neural estimate for both parts of the test statistic cancels out the unknown since the likelihood estimates are on the ``same scale''
\begin{equation}\label{neuraltest}
    \begin{split}
        \Lambda(\bz) &= \frac{\sup_{\btheta\in\Theta}\hat\mcL(\btheta;\bz)}{\sup_{\btheta\in\Theta_0} \hat\mcL(\btheta;\bz)} \approx \frac{\sup_{\btheta\in\Theta}p(\bz)\inv\mcL(\btheta;\bz)}{\sup_{\btheta\in\Theta_0} p(\bz)\inv\mcL(\btheta;\bz)} = \frac{\sup_{\btheta\in\Theta} \mcL(\btheta;\bz)}{\sup_{\btheta\in\Theta_0} \mcL(\btheta;\bz)},
    \end{split}
\end{equation}
where $\Lambda(\bz) = \exp(\lambda(\bz))$ and $\mcL(\btheta;\bz)$ denotes the true likelihood function.
Additionally, the quality of the test statistic does not affect the validity of the test, only the power, and for our purposes, we find the test to be powerful enough. Deriving most powerful tests in this setting generally remains an open question, but that is beyond the scope of this paper.

\section{Results for Biomass Burning in Central Africa}\label{sec:results}
In this section, we apply our Spatial Transport Error Model to the MERRA2 observations of fires over Central Africa over a spatial grid of 208 locations in August 2017. In this section we only show results for the real observations, in-model simulation results are given in the supplementary material \citep{supp}.

\subsection{Model Selection}

\begin{figure}[h]
    \centering
    \includegraphics[height=2.25in]{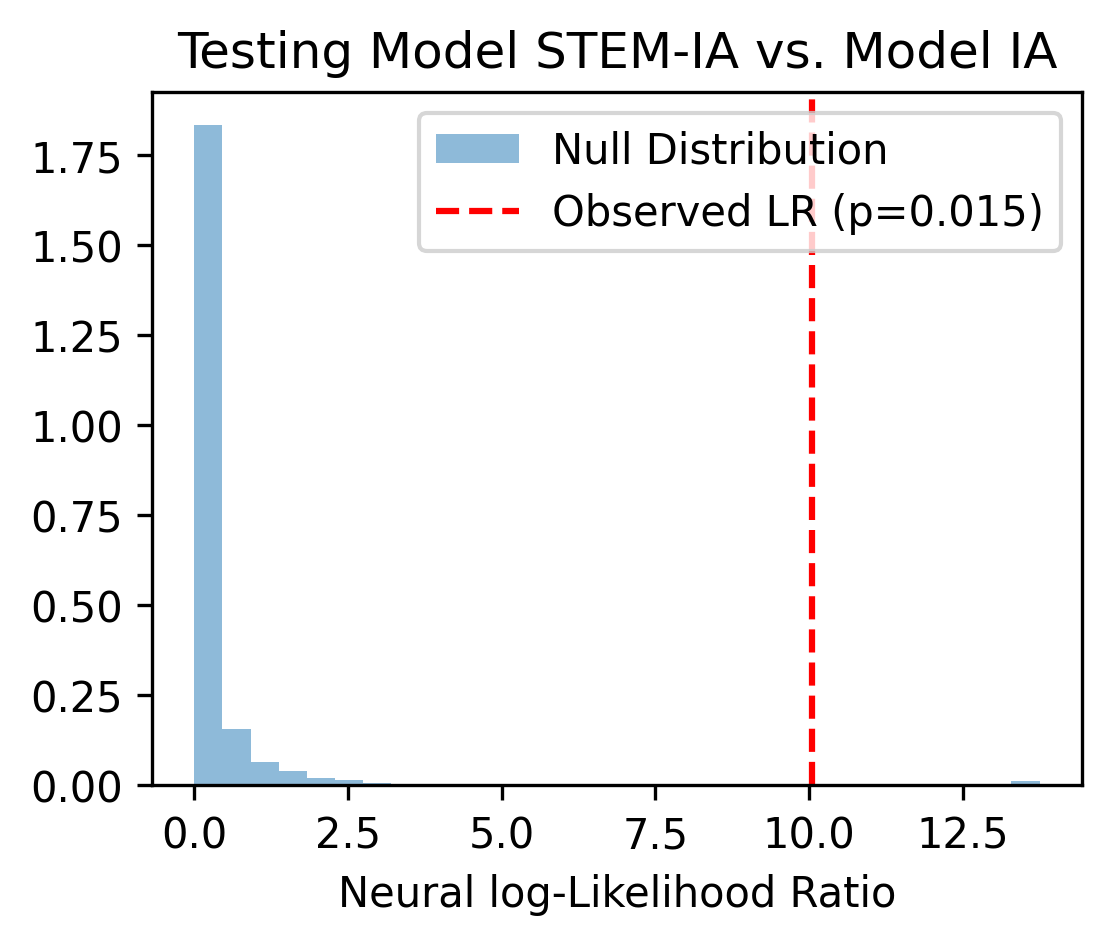}
    \includegraphics[height=2.25in]{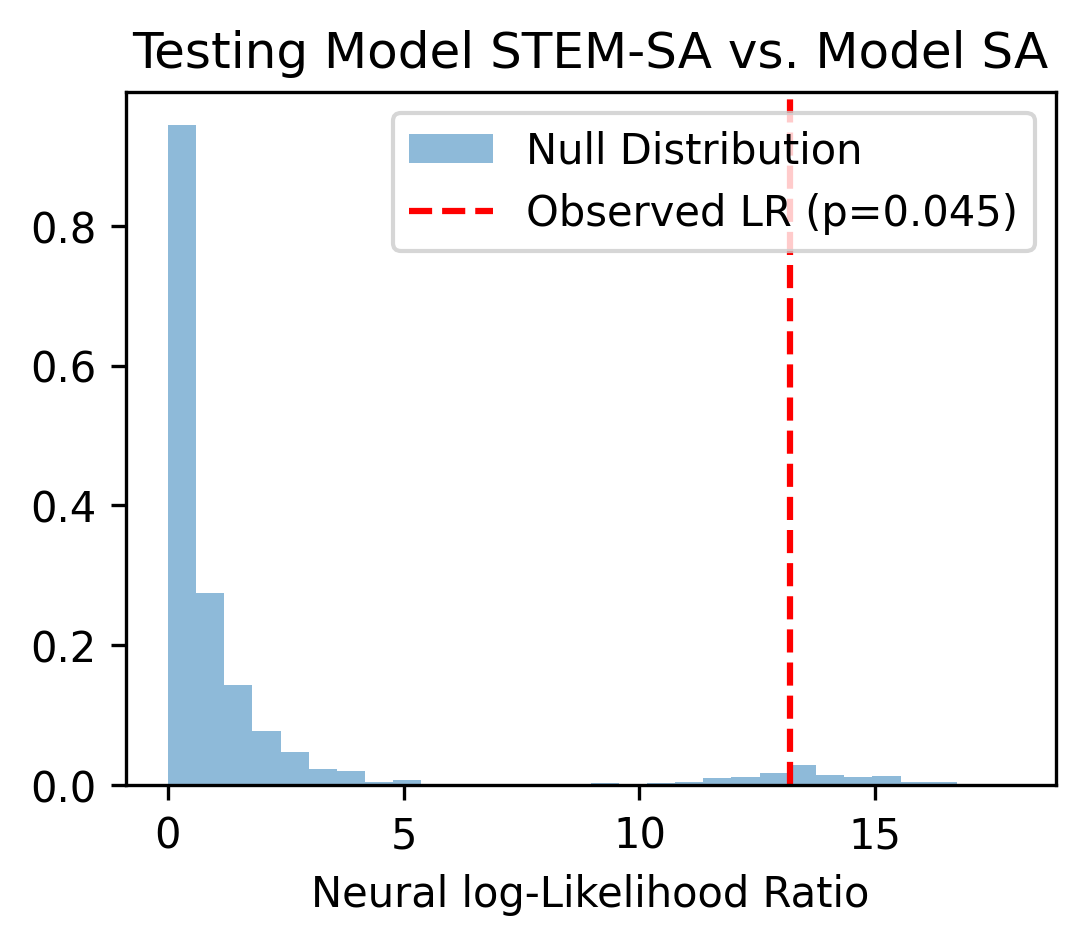}
    \caption{Histograms of the bootstrapped neural likelihood ratio statistic for testing $H_0:\sigma=0$ vs. $H_1:\sigma>0$. (left) model IA vs. STEM-IA (right) model SA vs. STEM-SA.}
    \label{fig:hists}
\end{figure}

\figref{fig:hists} shows the histogram of the bootstrapped neural likelihood ratio statistic for testing the significance of spatial transport errors. The left panel shows the test of model IA ($\sigma=0$, $\bell=\mathbf{0}$) as the null versus STEM-IA ($\sigma>0$, $\bell=\mathbf{0}$) as the alternative and the right panel shows the test of model SA ($\sigma=0$, $\bell\neq\mathbf{0}$) as the null versus STEM-SA ($\sigma>0$, $\bell\neq\mathbf{0}$) as the alternative. In both cases, we see that the spatial transport errors are significant, indicating that the spatial transport error models are a better fit for the model discrepancy in our setting. We speculate that the small cluster of points in the bootstrap distribution testing model STEM-SA vs. Model SA represent rare occurrences where a spatially correlated additive error happens to mimic the behavior of a transport error and therefore produce similar values as model STEM-SA.

\begin{figure}[h]
    \centering
    \includegraphics[width=0.85\linewidth]{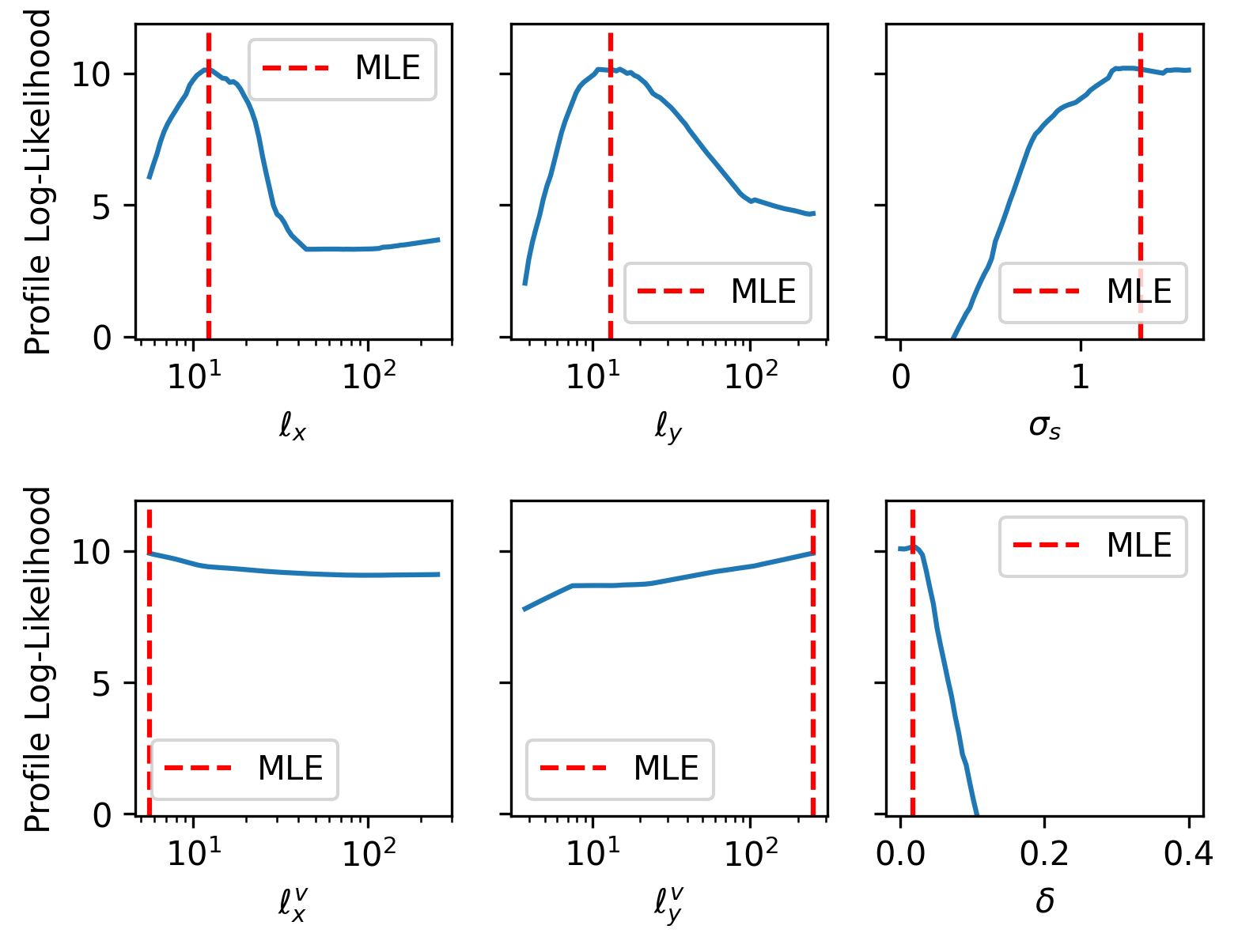}
    \vspace{-0.5cm}
    \caption{Profile log-likelihood curves for the nuisance parameters in model STEM-SA.}
    \label{fig:swsaprof}
\end{figure}

Next, we look at the significance of the additive model discrepancy. \figref{fig:swsaprof} shows the profile likelihood curves for each nuisance parameter in model STEM-SA. In the bottom right panel, we see that the additive discrepancy variance parameter $\delta$ has an MLE that is effectively zero, and the likelihood falls off quickly for nonzero $\delta$. We see a very similar qualitative behavior for model STEM-IA (profile likelihoods given in the supplementary material \citep{supp}). This means that there is no evidence to suggest that the additive model discrepancy error is statistically significant when tested against model STEM as the null. For completeness, the bootstrap hypothesis test results for both models are included in the supplementary material \citep{supp}. In both cases, the $p$-value is very large, indicating a lack of significance.

Because there is no evidence that $\delta>0$ we do not perform any tests on the length scale parameters to determine if spatial correlations in the additive discrepancy error are significant. This is because at $\delta=0$ the length scales have no effect on the distribution of the additive error. We see this reflected in the flat likelihoods for the additive length scale parameters in the bottom row of \figref{fig:swsaprof}. The exact likelihood would be nearly flat in these parameters, and the small deviations are due to the neural approximation and the small nonzero MLE of the variance parameter. Combining these tests, we can conclude that the model STEM which has the spatial transport errors but no additive discrepancy error is the best fit to our observations. We interpret this to mean that the spatial transport errors capture something fundamentally different from what we are able to capture using the additive-only discrepancy model. Additionally, it seems like the transport-based errors dominate the model discrepancy in our setting, so much so that the best-fitting model selects not to use any additive model discrepancy.

\subsection{Best-fitting Predictions} 
\begin{figure}[h]
    \centering
    \includegraphics[width=0.85\linewidth]{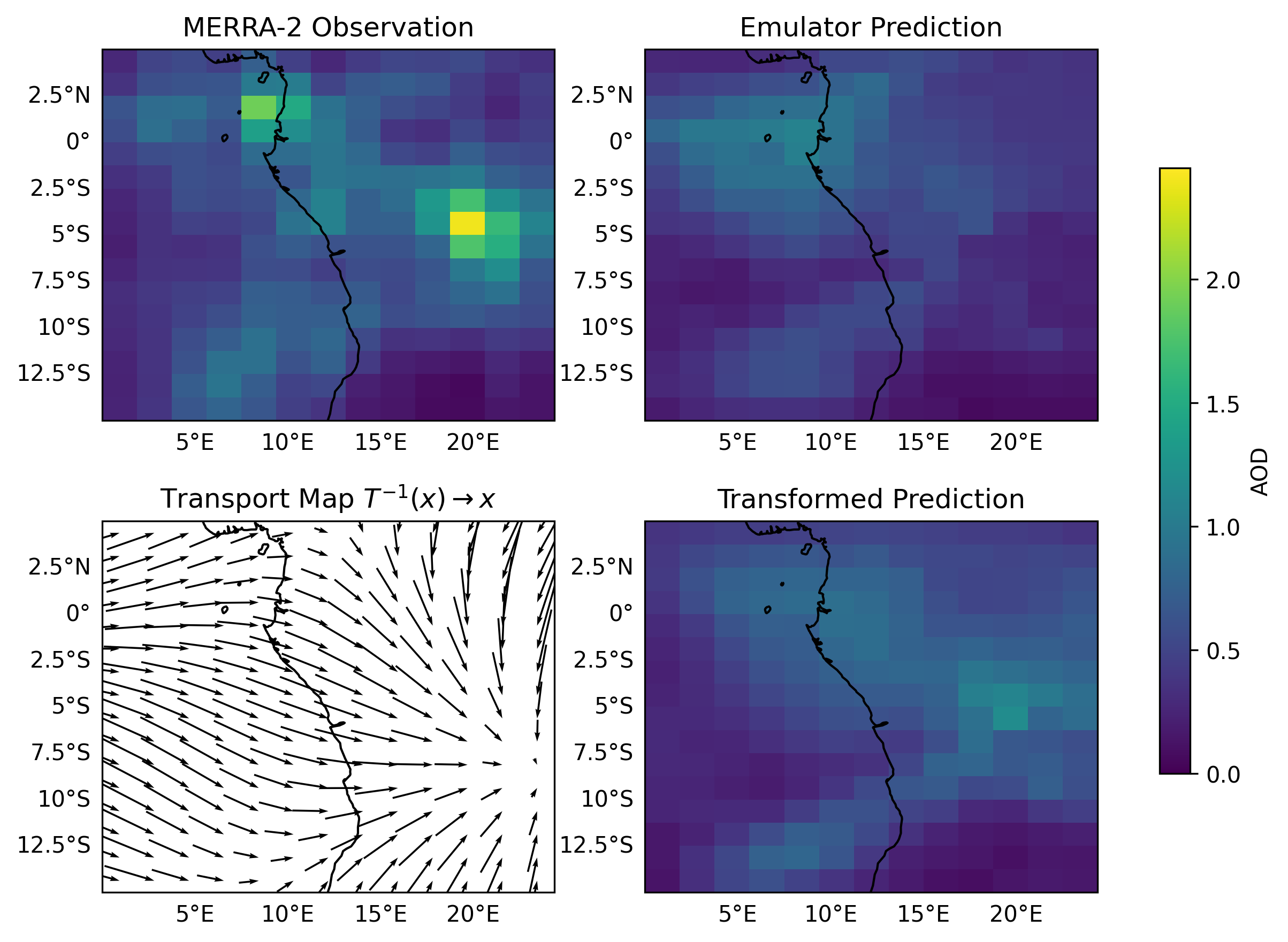}
    \caption{Best-fitting \tmap for August 14, 2017 for model STEM. (top~left)~MERRA2 observation, (top~right)~best-fitting emulator prediction, (bottom~left)~best-fitting \tmap, (bottom~right)~transformed best-fitting emulator prediction.}
    \label{fig:best_null_3}
\end{figure}

\figref{fig:best_null_3} shows the best-fitting \tmap from model STEM for August 14, 2017. Figures for the other days are in the supplementary material \citep{supp}. In the top left, we have the MERRA2 observation, the top right shows the best-fitting emulator prediction from the neural likelihood MLE, the bottom left panel shows the best-fitting \tmap and the bottom right shows the transformed emulator prediction after applying the best-fitting \tmap. Since the transport map is a random effect, we define the best-fitting \tmap as the map $T$ that maximizes the predictive density $p(T|\bz)$. The supplementary material \citep{supp} gives more details and a description of how this is computed.

\begin{figure}[h]
    \centering
    \includegraphics[width=\linewidth]{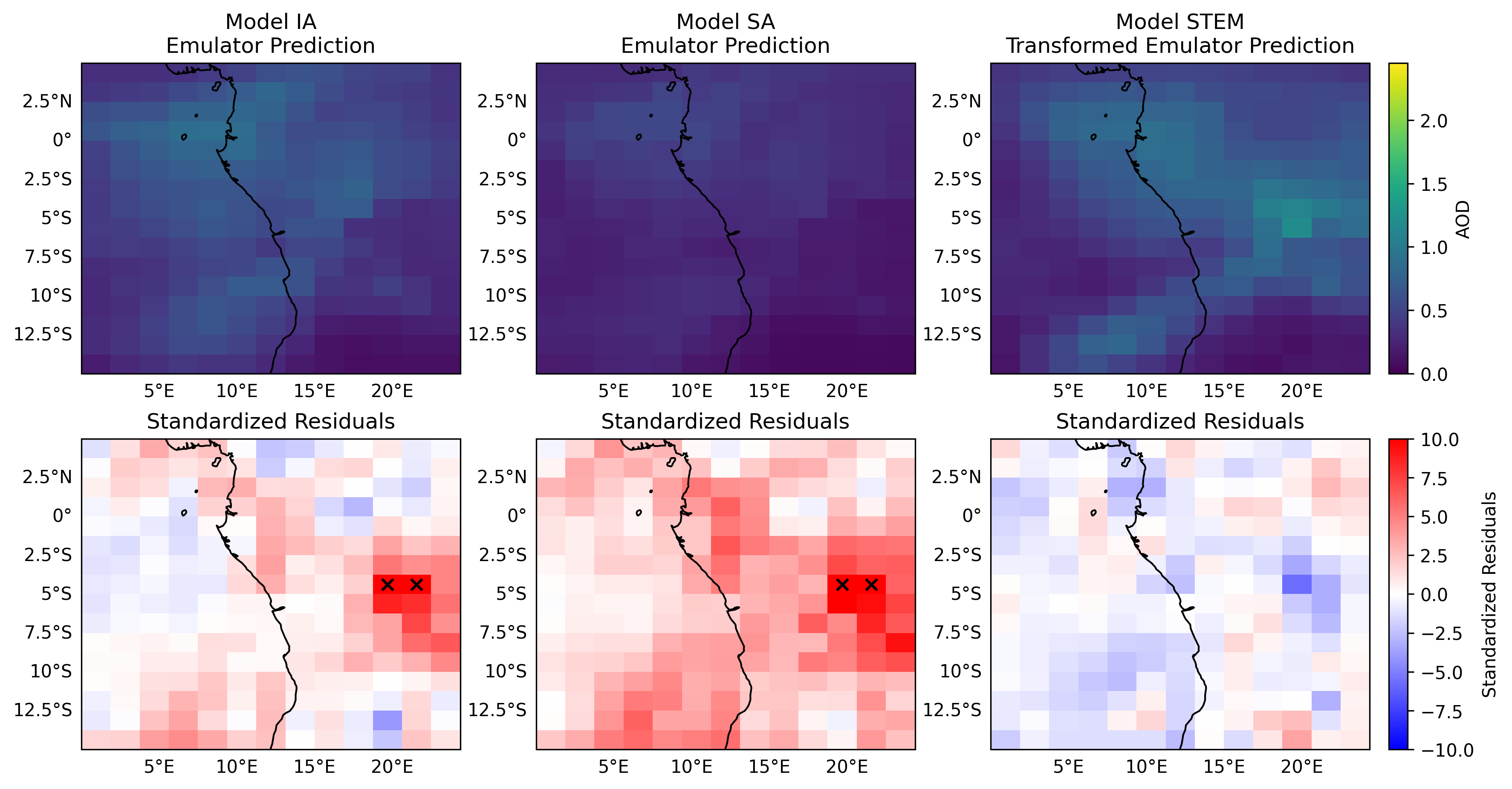}
    \vspace{-0.5cm}
    
    \caption{Comparison of the best-fitting emulator predictions for models IA (left column), SA (middle column) and STEM (right column). The top row shows the (transformed) emulator prediction for August 14, 2017. The bottom row shows the standardized residuals. To better enable comparison across the models, the color scale was truncated to [-10,10]; outliers that exceed this scale are denoted with an X.}
    \label{fig:residuals}
\end{figure}

We see that the best-fitting emulator predicts a distinctive AOD plume that is shifted in space and slightly distorted from the true observation. Then, the best-fitting \tmap moves the plume so that it is centered further east and slightly south, which better aligns with the location observed plume. In addition, the transport map corrects the shape of the emulator prediction to better align with the observed plume. We note that even though model STEM has no additive discrepancy error, it still has nonzero additive residuals after transforming the prediction by the best-fitting transport map. This remaining difference is allowed for by the additive emulation and observation errors in the model. This matches the behavior we were hoping to capture with our spatial transport errors, since we expect misspecification in atmospheric dynamics and smoke sources to lead to smoke plumes that are misplaced in space and distorted in shape.

\figref{fig:residuals} shows a comparison of the best-fitting predictions for August 14, 2017 for models IA (left), SA (middle) and STEM (right) along with a visualization of the standardized residuals in the bottom row. We define the standardized residuals at each location as the raw residual divided by the standard deviation of the additive error at that location $\sigma_{\bx,add}$ where
\begin{equation}
    \sigma_{\bx,add} = \piecewise{
        {\rm{sd}}(|\det \jac [T^{-1}(\bx)]|\varepsilon_{T^{-1}(\bx),t,emu} + \varepsilon_{\bx,t,obs}) & \text{Model STEM} \\
        {\rm{sd}}(\varepsilon_{\bx,t,emu} + \varepsilon_{\bx,t,obs} + \varepsilon_{\bx,t,other}) & \text{Models IA \& SA}
        }.
\end{equation} 
Looking at the best fits for the additive-only models (IA and SA), we see that neither predicts a plume in the right location. Instead, both predict relatively diffuse fields that do not look much like the observation. This is indicative that there are no solutions that have the plume in the right location, which would be required for the additive-only models to have a qualitatively good fit, since spatial misalignment is penalized so much. Additionally, looking at the standardized residuals, we see further evidence that models IA and SA do not fit well. Both have extremely large standardized residuals with magnitudes as high as 25 when for a good fit we would expect the standardized residuals to be approximately standard Gaussian. Additionally, in model IA, we see strong spatial correlations in the residuals which is not allowed under this model, and for model SA, we see a strong tendency towards under-predicting the MERRA2 observation. When we look at the model STEM residuals after transforming the emulator output, we see that most of these issues are resolved. Now there is a plume that has been transported to the right location, and the residuals have a much more reasonable range of values with reduced spatial correlations.

\subsection{Aerosol Parameter Constraints} 
\begin{figure}[h]
    \centering
    \includegraphics[width=\linewidth]{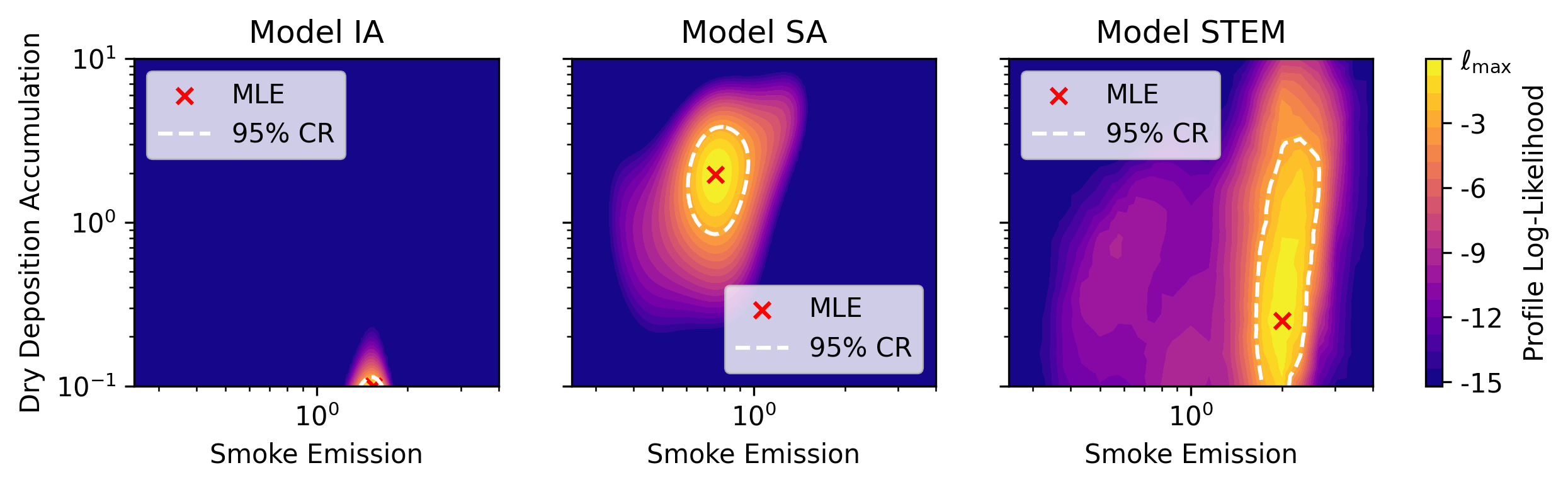}
    \caption{Profile log-likelihoods as a function of $\bu$ for models IA (left), SA (middle), and STEM (right). Each surface has been normalized so that yellow is the maximum log-likelihood and the tails have been truncated at the maximum minus 15. The dotted white line represents an approximate 95\% confidence region.}
    \label{fig:emprofile}
\end{figure}

The most important aspect for downstream estimation of the radiative effect of smoke or the effective radiative forcing is the constraints on the simulator parameters $\bu$. \figref{fig:emprofile} shows the profile likelihoods for $\bu$. Models IA and SA are computed analytically, and model STEM is computed from the neural surrogate. The supplementary material \citep{supp} provides details on the analytic likelihoods and the profile likelihood plots for models STEM-IA and STEM-SA. We also overlay the MLE and approximate 95\% confidence regions for each model. For these confidence regions, we invert the likelihood ratio test based on Wilks' theorem. We use this for simplicity to show the major differences between the models since we are no longer in a situation where the regularity conditions for Wilks' theorem fail, as we were for the model selection hypothesis tests. However, again, it is unclear whether we are in a scenario where the asymptotic approximation is valid. But this should not be an issue for future work that scales up our method to larger regions with more time steps.

In the left panel, model IA represents the simplest treatment of the model discrepancy. We see that the likelihood surface is the most concentrated of the three surfaces with the high likelihood region predominantly around where the smoke emission parameter is near 1.4 and the dry deposition is at the boundary at 0.1. In the center panel, model SA represents a common treatment of model discrepancy that accounts for the spatial correlations in the observations. Here, the high likelihood region is much broader but centered at much lower smoke emissions values around 0.75 and much higher for the dry deposition at around 2.25. Finally, the right panel shows the likelihood surface for model STEM which we selected in our significance testing as the best model for our data. Here we see a ridge of high likelihood that is elongated in the dry deposition parameter, with the highest likelihood around values of smoke emission near 2.0 with dry deposition near 0.63. These differences in the smoke emissions MLE are consistent with the best-fitting emulator predictions in Figure~\ref{fig:residuals} where model STEM has the greatest amount of smoke (high AOD) and model SA has the least.

We also see that none of the confidence regions overlap. This illustrates that depending on how one handles the model discrepancy, one can get fundamentally different constraints on the climate model parameters. It is very easy for inference to be confidently wrong if the treatment of model discrepancy is overly simplistic, as we find with model IA. Moreover, relying solely on additive discrepancy, even when accounting for spatial correlations, can also lead to inaccurate inference, as in model SA. We find that tailoring the model discrepancy using a more principled way of modeling is critical, as we did with the spatial transport errors in this setting. We also showed that neural inference is a powerful tool that allows us to fit more complicated discrepancy models that are better-tailored to the anticipated misspecifications, helping us improve the reliability of our inferences.

\section{Discussion}
\label{sec:discussion}
In this work, we investigated how to construct constraints for smoke related parameters in climate models in the presence of model discrepancy. In particular, we wanted to see whether existing treatments of the model discrepancy between observed and simulated atmospheric conditions adequately captures how we expect these models to be systematically misspecified. In particular, we know that spatial misplacement of smoke sources or differences in atmospheric dynamics could lead to smoke plumes that are displaced and distorted from where they are actually observed. However, existing treatments that model the systematic discrepancy as an additive error will overly penalize these deviations due to the double penalty-effect.

To address this issue, we defined an alternative notion of error, a spatial transport error, that captures these distortions. Then we proposed a novel spatiotemporal method that models these spatial transport errors as random \tmaps that preserve the total aerosol content of the climate simulator output and maintain the spatial structure of the predicted field. We do this by defining the \tmaps as  the gradient of a convex Gaussian process, which ensures that all the transformations are cyclically monotone. We showed that we can sample these \tmaps using exact HMC and presented a neural inference procedure to fit these STEMs.

To test these ideas, we evaluated 5 models using a dataset of AOD observations due to biomass burning in Central Africa. These models consist of additive-only discrepancy models with either independent (model IA) or spatially correlated (model SA) errors as well as a spatial transport error only model (model STEM) and two hybrid models that use both additive errors and spatial transport errors (models STEM-IA and STEM-SA). Our model selection testing results showed that the addition of spatial transport errors to the additive discrepancy models resulted in a highly statistically significant improvement in the fit to the data. We additionally saw no evidence that the additive model discrepancy error was significant after including spatial transport errors. When we compared the likelihood surfaces for each model, we saw that we obtain dramatically different constraint regions depending on how we model the systematic discrepancy.

Statistically, the high significance of the STEMs shows evidence that spatial transport errors capture something fundamentally different than additive errors. This tells us that we should not limit ourselves to traditional discrepancy models; rather, we should focus on creating models that better align with our knowledge of the underlying physical processes and focus on finding ways to perform inference with those models. From a scientific standpoint, we see evidence that there are no emulator predictions that have the smoke plume in the correct location, which would be necessary for a good fit with an additive-only error model. However, the horizontal STEMs seem to fix this issue and result in much better fitting predictions. Additionally, we see that it is important to use more principled models of how we expect simulators are misspecified since the resulting climate model constraints are highly dependent on the structure of the discrepancy model. To draw both these statistical and scientific conclusions, neural likelihood served as a powerful tool for fitting more accurate, otherwise intractable models.

Our application investigating the radiative effect of smoke provides an interesting testing ground for this methodology since it was not entirely obvious a priori whether discrepancies are predominantly horizontal or vertical. However, there are other settings such as those involving the spatial locations and properties of clouds (and therefore also rain) where it would be more obvious a priori to expect the discrepancies to be predominantly horizontal. These settings often arise in dynamical systems modeling, such as data assimilation for numerical weather prediction, where one does not necessarily have access to a perturbed parameter ensemble, but would have access to other predictive ensembles. Future work could aim to adapt our spatial transport error model to predictive modeling in these other settings where we know horizontal discrepancies are likely to arise.

There are several additional important directions to investigate to improve this methodology. The first is scalability; these results were obtained in a relatively small spatial window that was centered on the biomass burning area. We made this choice due to the computational bottleneck of sampling the convex Gaussian processes defining our \tmaps. In exact HMC, the most expensive computation is the hit times to each constraint, and we have two constraints per spatial grid point, making larger grids much more computationally intensive. In some preliminary work, we were able to sample \tmaps for 2600 spatial locations (much more than the 208 locations used in this work) using GPU acceleration, indicating that with sufficient refinements, scaling to larger grids should be possible. Additionally, using a larger spatial region may require extending our model to a nonstationary transport error model. We also used a small data set of only three time steps in August 2017 that are spaced a week apart. We made this choice so that we could approximate the time steps as independent since atmospheric dynamics change on a much faster scale than a week. However, future work should investigate how to handle temporal dependencies between \tmaps so that we can use data at a finer temporal scale. Finally, using the MERRA2 assimilated dataset instead of the MODIS observations means that the results are capturing the systematic misspecifications between the atmosphere-only configuration of the UKESM1 climate simulator and a hybrid between observations and the GEOS-5 atmospheric model with GOCART aerosol model. While this is a pertinent study that captures the importance of accurately modeling the systematic discrepancies, to capture the discrepancy between a particular simulator and plain atmospheric observations, future work should attempt to handle the missingness and outliers in the original MODIS observations.

\begin{acks}[Acknowledgments]
We are grateful to Dan Leonte from the King Abdullah University of Science and Technology (KAUST) for many helpful discussions on improving the training of neural ratio estimators using TREs.
\end{acks}
\begin{funding}
Erik A. Bensen and Mikael Kuusela acknowledge partial support from NSF Grant No. DMS-2310632. Hamish Gordon and Victor Alejandro Sanchez acknowledge support from NASA under grant 80NSSC21K1344. This research was supported through the computational resources and staff contributions to the Wright HPC GPU cluster at Carnegie Mellon's Dietrich College of Humanities and Social Sciences provisioned and supported by the Department of Statistics \& Data Science, the Department of Philosophy, The Carnegie Mellon Institute for Strategy and Technology, and the Dietrich College Dean's Office.
This work used Bridges-2 at the Pittsburgh Supercomputing Center through allocation atm200005p from the Advanced Cyberinfrastructure Coordination Ecosystem: Services \& Support (ACCESS) program, which is supported by National Science Foundation Grants 2138259, 2138286, 2138307, 2137603, and 2138296.

\end{funding}

\begin{supplement}
\makeatletter
\stitle{Supplement A: Supplement to ``\@title''}
\makeatother
\sdescription{(doi: \url{COMPLETED} \url{BY} \url{THE} \url{TYPESETTER}; .pdf) We provide in the supplement additional details on training TREs, training data generation, model architecture, and model calibration. We also include technical details for computing the best-fitting \tmaps and analytic likelihoods. Finally, we present additional results including likelihood surfaces for simulated observations as well as the model selection tests, profile likelihood surfaces and best-fitting predictions for the models and days not presented in the main text.}
\end{supplement}


\bibliographystyle{imsart-nameyear} 
\bibliography{references}       

@string{jan = "January"}

@string{feb = "February"}

@string{mar = "March"}

@string{apr = "April"}

@string{may = "May"}

@string{jun = "June"}

@string{jul = "July"}

@string{aug = "August"}

@string{sep = "September"}

@string{oct = "October"}

@string{dec = "December"}

@article{francomElastic,
author = {Francom, Devin and Tucker, J. Derek and Huerta, Gabriel and Shuler, Kurtis and Ries, Daniel},
title = {Elastic Bayesian Model Calibration},
journal = {SIAM/ASA Journal on Uncertainty Quantification},
volume = {13},
number = {1},
pages = {195-227},
year = {2025},
doi = {10.1137/24M1644092},

URL = {https://doi.org/10.1137/24M1644092},
}

@book{srivastava2016functional,
  title={Functional and shape data analysis},
  author={Srivastava, Anuj and Klassen, Eric P},
  year={2016},
  publisher={Springer},
  doi = {10.1007/978-1-4939-4020-2},
}

@incollection{horvath2023functional,
  author="Horv{\'a}th, Lajos
and Rice, Gregory",
title="Functional Data",
bookTitle="Change Point Analysis for Time Series",
year="2024",
publisher="Springer Nature Switzerland",
address="Cham",
pages="421--499",
isbn="978-3-031-51609-2",
doi="10.1007/978-3-031-51609-2_8",
url="https://doi.org/10.1007/978-3-031-51609-2_8"
}

@book{ramsay1997functional,
  title={Functional data analysis},
  author={Ramsay, James O and Silverman, Bernard W},
  year={1997},
  publisher={Springer},
  doi = {10.1007/978-1-4757-7107-7},
}

@book{panaretos2020invitation,
  title={An invitation to statistics in Wasserstein space},
  author={Panaretos, Victor M and Zemel, Yoav},
  year={2020},
  publisher={Springer Nature},
  doi = {10.1007/978-3-030-38438-8},
}

@article{chakraborty2021functional,
  title={Functional registration and local variations: Identifiability, rank, and tuning},
  author={Chakraborty, Anirvan and Panaretos, Victor M},
  journal={Bernoulli},
  volume={27},
  number={2},
  pages={1103--1130},
  year={2021},
  doi = {10.3150/20-BEJ1267},
}

@misc{sanchez2026,
  author       = {Sanchez, Victor Alejandro and
                  Bensen, Erik A. and
                  Gordon, Hamish and
                  Kuusela, Mikael},
  title        = {Gaussian process emulator predictions of AOD from
                   the UKESM1 atmospheric model during August,
                   2017
                  },
  month        = 3,
  year         = 2026,
  publisher    = {Zenodo},
  doi          = {10.5281/zenodo.18969657},
  url          = {https://doi.org/10.5281/zenodo.18969657},
}

@misc{supp,
  author       = {Bensen, Erik A. and 
                  Sanchez, Victor Alejandro and
                  Gordon, Hamish and
                  Kuusela, Mikael},
  title        = {Supplement to ``Spatial Transport Error Models for Addressing Structural Biases in Aerosol Climate Simulations''},
  year         = {2026},
  publisher    = {Institute of Mathematical Statistics},
  note         = {DOI: [assigned by typesetter]},
}

@misc{earthdataMERRA2AOD,
  organization = {{Global Modeling and Assimilation Office (GMAO)}},
  title        = {{MERRA-2 inst3\_2d\_gas\_Nx: 2d, 3-Hourly, Instantaneous, 
                   Single-Level, Assimilation, Aerosol Optical Depth 
                   Analysis V5.12.4}},
  year         = {2015},
  publisher    = {Goddard Earth Sciences Data and Information Services 
                  Center (GES DISC)},
  note         = {Accessed: August 2024},
  doi          = {10.5067/HNGA0EWW0R09},
  url          = {https://doi.org/10.5067/HNGA0EWW0R09},
  key          = {GMAO}
}

@incollection{forster_2021_ipcc,
  author    = {Forster, P. and Storelvmo, T. and Armour, K. and Collins, W. and Dufresne, J.-L. and Frame, D. and Lunt, D. J. and Mauritsen, T. and Palmer, M. D. and Watanabe, M. and Wild, M. and Zhang, H.},
  title     = {The {Earth}'s Energy Budget, Climate Feedbacks, and Climate Sensitivity},
  booktitle = {Climate Change 2021: The Physical Science Basis. Contribution of Working Group {I} to the Sixth Assessment Report of the Intergovernmental Panel on Climate Change},
  editor    = {Masson-Delmotte, V. and Zhai, P. and Pirani, A. and Connors, S. L. and P{\'e}an, C. and Berger, S. and Caud, N. and Chen, Y. and Goldfarb, L. and Gomis, M. I. and Huang, M. and Leitzell, K. and Lonnoy, E. and Matthews, J. B. R. and Maycock, T. K. and Waterfield, T. and Yelek{\c{c}}i, O. and Yu, R. and Zhou, B.},
  publisher = {Cambridge University Press},
  address   = {Cambridge, United Kingdom and New York, NY, USA},
  pages     = {923--1054},
  year      = {2021},
  doi       = {10.1017/9781009157896.009}
}

@article{bellouin_2020_bounding,
  author = {Bellouin, N. and Quaas, J. and Gryspeerdt, E. and Kinne, S. and Stier, P. and Watson-Parris, D. and Boucher, O. and Carslaw, K. S. and Christensen, M. and Daniau, A.-L. and others},
title = {Bounding Global Aerosol Radiative Forcing of Climate Change},
journal = {Reviews of Geophysics},
volume = {58},
number = {1},
pages = {e2019RG000660},
doi = {10.1029/2019RG000660},
url = {https://agupubs.onlinelibrary.wiley.com/doi/abs/10.1029/2019RG000660},
eprint = {https://agupubs.onlinelibrary.wiley.com/doi/pdf/10.1029/2019RG000660},
year = {2020}
}

@article{redemann_2021_oracles,
  AUTHOR = {Redemann, J. and Wood, R. and Zuidema, P. and Doherty, S. J. and Luna, B. and LeBlanc, S. E. and Diamond, M. S. and Shinozuka, Y. and Chang, I. Y. and Ueyama, R. and others},
TITLE = {An overview of the ORACLES (ObseRvations of Aerosols above CLouds and their
intEractionS) project: aerosol--cloud--radiation interactions in the southeast
Atlantic basin},
JOURNAL = {Atmospheric Chemistry and Physics},
VOLUME = {21},
YEAR = {2021},
NUMBER = {3},
PAGES = {1507--1563},
URL = {https://acp.copernicus.org/articles/21/1507/2021/},
DOI = {10.5194/acp-21-1507-2021}
}

@article{zuidema_2016_smoke,
  author = "Paquita Zuidema and Jens Redemann and James Haywood and Robert Wood and Stuart Piketh and Martin Hipondoka and Paola Formenti",
      title = "Smoke and Clouds above the Southeast Atlantic: Upcoming Field Campaigns Probe Absorbing Aerosol’s Impact on Climate",
      journal = "Bulletin of the American Meteorological Society",
      year = "2016",
      publisher = "American Meteorological Society",
      address = "Boston MA, USA",
      volume = "97",
      number = "7",
      doi = "10.1175/BAMS-D-15-00082.1",
      pages=      "1131--1135",
      url = "https://journals.ametsoc.org/view/journals/bams/97/7/bams-d-15-00082.1.xml"
}

@article{remer_2005_modis,
  author = "L. A. Remer and Y. J. Kaufman and D. Tanré and S. Mattoo and D. A. Chu and J. V. Martins and R.-R. Li and C. Ichoku and R. C. Levy and R. G. Kleidman and others",
      title = "The MODIS Aerosol Algorithm, Products, and Validation",
      journal = "Journal of the Atmospheric Sciences",
      year = "2005",
      publisher = "American Meteorological Society",
      address = "Boston MA, USA",
      volume = "62",
      number = "4",
      doi = "10.1175/JAS3385.1",
      pages=      "947--973",
      url = "https://journals.ametsoc.org/view/journals/atsc/62/4/jas3385.1.xml"
}

@article{gilleland2009intercomparison,
  author = "Eric  Gilleland and David  Ahijevych and Barbara G.  Brown and Barbara  Casati and Elizabeth E.  Ebert",
      title = "Intercomparison of Spatial Forecast Verification Methods",
      journal = "Weather and Forecasting",
      year = "2009",
      publisher = "American Meteorological Society",
      address = "Boston MA, USA",
      volume = "24",
      number = "5",
      doi = "10.1175/2009WAF2222269.1",
      pages=      "1416--1430",
      url = "https://journals.ametsoc.org/view/journals/wefo/24/5/2009waf2222269_1.xml"
}

@article{ramo_2021_african,
  author = {Ruben Ramo  and Ekhi Roteta  and Ioannis Bistinas  and Dave van Wees  and Aitor Bastarrika  and Emilio Chuvieco  and Guido R. van der Werf },
title = {African burned area and fire carbon emissions are strongly impacted by small fires undetected by coarse resolution satellite data},
journal = {Proceedings of the National Academy of Sciences},
volume = {118},
number = {9},
pages = {e2011160118},
year = {2021},
doi = {10.1073/pnas.2011160118},
URL = {https://www.pnas.org/doi/abs/10.1073/pnas.2011160118},
eprint = {https://www.pnas.org/doi/pdf/10.1073/pnas.2011160118},
}

@article{van_der_werf_2017_global,
  AUTHOR = {van der Werf, G. R. and Randerson, J. T. and Giglio, L. and van Leeuwen, T. T. and Chen, Y. and Rogers, B. M. and Mu, M. and van Marle, M. J. E. and Morton, D. C. and Collatz, G. J. and others},
TITLE = {Global fire emissions estimates during 1997--2016},
JOURNAL = {Earth System Science Data},
VOLUME = {9},
YEAR = {2017},
NUMBER = {2},
PAGES = {697--720},
URL = {https://essd.copernicus.org/articles/9/697/2017/},
DOI = {10.5194/essd-9-697-2017}
}

@article{ichoku_2016_biomass,
  author = {Ichoku, Charles and Ellison, Luke T. and Willmot, K. Elena and Matsui, Toshihisa and Dezfuli, Amin K. and Gatebe, Charles K. and Wang, Jun and Wilcox, Eric M. and Lee, Jejung and Adegoke, Jimmy and others},
title = {Biomass burning, land-cover change, and the hydrological cycle in Northern sub-Saharan Africa},
journal = {Environmental Research Letters},
year = {2016},
volume = {11},
number = {9},
pages = {095005},
publisher = {IOP Publishing},
DOI = {10.1088/1748-9326/11/9/095005},
ISSN = {1748-9326}
}

@misc{bensen_tmghmc,
  title={tmg\_hmc: A Python package for Exact HMC Sampling for Truncated Multivariate Gaussians with Linear and Quadratic Constraints},
  author={Bensen, Erik A. and Kuusela, Mikael},
  year={2026},
  howpublished={\url{https://github.com/erik-a-bensen/tmg_hmc}}
}

@article{wilks1938large,
  ISSN = {00034851, 21688990},
 URL = {http://www.jstor.org/stable/2957648},
 author = {S. S. Wilks},
 journal = {The Annals of Mathematical Statistics},
 number = {1},
 pages = {60--62},
 publisher = {Institute of Mathematical Statistics},
 title = {The Large-Sample Distribution of the Likelihood Ratio for Testing Composite Hypotheses},
 urldate = {2026-05-06},
 volume = {9},
 year = {1938},
  doi = {10.1214/aoms/1177732360},
}

@article{batlle2023optimization,
  title={Optimization-based frequentist confidence intervals for functionals in constrained inverse problems: Resolving the Burrus conjecture},
  author={Batlle, Pau and Patil, Pratik and Stanley, Michael and Owhadi, Houman and Kuusela, Mikael},
  journal={arXiv preprint arXiv:2310.02461},
  year={2023},
  doi = {10.48550/arXiv.2310.02461},
}

@article{powell,
  title={An Efficient Method for Finding the Minimum of a Function of Several Variables without Calculating Derivatives},
  author={Powell, Michael J. D.},
  journal={The Computer Journal},
  volume={7},
  number={2},
  pages={155--162},
  year={1964},
  publisher={Oxford University Press},
  doi={10.1093/comjnl/7.2.155}
}

@book{watanabe2009algebraic,
  title={Algebraic Geometry and Statistical Learning Theory},
  author={Watanabe, Sumio},
  year={2009},
  publisher={Cambridge University Press},
  address={Cambridge},
  doi = {10.1017/CBO9780511800474},
}

@book{robert2004monte,
  title={Monte Carlo Statistical Methods},
  author={Robert, Christian P. and Casella, George},
  year={2004},
  edition={2nd},
  publisher={Springer},
  address={New York},
  doi = {10.1007/978-1-4757-4145-2},
}

@inproceedings{rhodes_telescoping_2020,
	 author = {Rhodes, Benjamin and Xu, Kai and Gutmann, Michael},
 booktitle = {Advances in Neural Information Processing Systems},
 editor = {H. Larochelle and M. Ranzato and R. Hadsell and M.F. Balcan and H. Lin},
 pages = {4905--4916},
 publisher = {Curran Associates, Inc.},
 title = {Telescoping Density-Ratio Estimation},
 url = {https://proceedings.neurips.cc/paper_files/paper/2020/file/33d3b157ddc0896addfb22fa2a519097-Paper.pdf},
 volume = {33},
 year = {2020}
}

@inproceedings{dosovitskiyimage,
  title={An Image is Worth 16x16 Words: Transformers for Image Recognition at Scale},
  author={Dosovitskiy, Alexey and Beyer, Lucas and Kolesnikov, Alexander and Weissenborn, Dirk and Zhai, Xiaohua and Unterthiner, Thomas and Dehghani, Mostafa and Minderer, Matthias and Heigold, Georg and Gelly, Sylvain and others},
  booktitle={International Conference on Learning Representations},
  year={2021}
}

@inproceedings{wang2018non,
  title={Non-local neural networks},
  author={Wang, Xiaolong and Girshick, Ross and Gupta, Abhinav and He, Kaiming},
  booktitle={Proceedings of the IEEE conference on computer vision and pattern recognition},
  pages={7794--7803},
  year={2018},
  doi = {10.1109/CVPR.2018.00813},
}

@article{walchessen_neural,
	title = {Neural likelihood surfaces for spatial processes with computationally intensive or intractable likelihoods},
	volume = {62},
	issn = {2211-6753},
	url = {https://www.sciencedirect.com/science/article/pii/S2211675324000393},
	doi = {10.1016/j.spasta.2024.100848},
	urldate = {2026-02-09},
	journal = {Spatial Statistics},
	author = {Walchessen, Julia and Lenzi, Amanda and Kuusela, Mikael},
	month = aug,
	year = {2024},
	pages = {100848},
}

@article{brynjarsdottir2014learning,
  doi = {10.1088/0266-5611/30/11/114007},
url = {https://doi.org/10.1088/0266-5611/30/11/114007},
year = {2014},
month = {oct},
publisher = {IOP Publishing},
volume = {30},
number = {11},
pages = {114007},
author = {Brynjarsd\'ottir, Jenn\'y and O'Hagan, Anthony},
title = {Learning about physical parameters: the importance of model discrepancy},
journal = {Inverse Problems},
}

@article{sampson_nonparametric_1992,
	title = {Nonparametric {Estimation} of {Nonstationary} {Spatial} {Covariance} {Structure}},
	volume = {87},
	issn = {0162-1459},
	url = {https://www.tandfonline.com/doi/abs/10.1080/01621459.1992.10475181},
	doi = {10.1080/01621459.1992.10475181},
	number = {417},
	urldate = {2025-08-03},
	journal = {Journal of the American Statistical Association},
	author = {Sampson, Paul D. and Guttorp, Peter},
	month = mar,
	year = {1992},
	pages = {108--119},
}

@article{kennedy_bayesian_2001,
	title = {Bayesian calibration of computer models},
	volume = {63},
	copyright = {2001 Royal Statistical Society},
	issn = {1467-9868},
	url = {https://onlinelibrary.wiley.com/doi/abs/10.1111/1467-9868.00294},
	doi = {10.1111/1467-9868.00294},
	language = {en},
	number = {3},
	urldate = {2024-02-14},
	journal = {Journal of the Royal Statistical Society: Series B (Statistical Methodology)},
	author = {Kennedy, Marc C. and O'Hagan, Anthony},
	year = {2001},
	pages = {425--464},
}

@article{haker_optimal_2004,
	title = {Optimal {Mass} {Transport} for {Registration} and {Warping}},
	volume = {60},
	issn = {1573-1405},
	url = {https://doi.org/10.1023/B:VISI.0000036836.66311.97},
	doi = {10.1023/B:VISI.0000036836.66311.97},
	language = {en},
	number = {3},
	urldate = {2024-02-14},
	journal = {International Journal of Computer Vision},
	author = {Haker, Steven and Zhu, Lei and Tannenbaum, Allen and Angenent, Sigurd},
	month = dec,
	year = {2004},
	pages = {225--240},
}

@article{johnson_robust_2020,
	title = {Robust observational constraint of uncertain aerosol processes and emissions in a climate model and the effect on aerosol radiative forcing},
	volume = {20},
	issn = {1680-7316},
	url = {https://acp.copernicus.org/articles/20/9491/2020/},
	doi = {10.5194/acp-20-9491-2020},
	language = {English},
	number = {15},
	urldate = {2024-02-14},
	journal = {Atmospheric Chemistry and Physics},
	author = {Johnson, Jill S. and Regayre, Leighton A. and Yoshioka, Masaru and Pringle, Kirsty J. and Turnock, Steven T. and Browse, Jo and Sexton, David M. H. and Rostron, John W. and Schutgens, Nick A. J. and Partridge, Daniel G. and others},
	month = aug,
	year = {2020},
	pages = {9491--9524},
}

@article{carzon_statistical_2023,
	title={Statistical constraints on climate model parameters using a scalable cloud-based inference framework}, volume={2}, DOI={10.1017/eds.2023.12}, journal={Environmental Data Science}, author={Carzon, James and Abreu, Bruno and Regayre, Leighton and Carslaw, Kenneth and Deaconu, Lucia and Stier, Philip and Gordon, Hamish and Kuusela, Mikael}, year={2023}, pages={e24}
}

@inproceedings{adam,
  author    = {Kingma, Diederik P. and Ba, Jimmy},
  title     = {Adam: A Method for Stochastic Optimization},
  booktitle = {3rd International Conference on Learning Representations (ICLR)},
  address   = {San Diego, CA},
  year      = {2015}
}

@article{carzon_statistical_2025,
	title={Statistical constraints on climate model parameters using a scalable cloud-based inference framework – CORRIGENDUM}, volume={4}, DOI={10.1017/eds.2025.6}, journal={Environmental Data Science}, author={Carzon, James and Abreu, Bruno and Regayre, Leighton and Carslaw, Kenneth and Deaconu, Lucia and Stier, Philip and Gordon, Hamish and Kuusela, Mikael}, year={2025}, pages={e14}
}

@article{telford_technical_2008,
	title = {Technical {Note}: {Description} and assessment of a nudged version of the new dynamics {Unified} {Model}},
	volume = {8},
	issn = {1680-7316},
	shorttitle = {Technical {Note}},
	url = {https://acp.copernicus.org/articles/8/1701/2008/},
	doi = {10.5194/acp-8-1701-2008},
	language = {English},
	number = {6},
	urldate = {2024-02-16},
	journal = {Atmospheric Chemistry and Physics},
	author = {Telford, P. J. and Braesicke, P. and Morgenstern, O. and Pyle, J. A.},
	month = mar,
	year = {2008},
	pages = {1701--1712},
}

@article{regayre_identifying_2023,
	title = {Identifying climate model structural inconsistencies allows for tight constraint of aerosol radiative forcing},
	volume = {23},
	issn = {1680-7316},
	url = {https://acp.copernicus.org/articles/23/8749/2023/},
	doi = {10.5194/acp-23-8749-2023},
	language = {English},
	number = {15},
	urldate = {2024-02-16},
	journal = {Atmospheric Chemistry and Physics},
	author = {Regayre, Leighton A. and Deaconu, Lucia and Grosvenor, Daniel P. and Sexton, David M. H. and Symonds, Christopher and Langton, Tom and Watson-Paris, Duncan and Mulcahy, Jane P. and Pringle, Kirsty J. and Richardson, Mark and others},
	month = aug,
	year = {2023},
	pages = {8749--8768},
}

@article{johnson_importance_2018,
	title = {The importance of comprehensive parameter sampling and multiple observations for robust constraint of aerosol radiative forcing},
	volume = {18},
	issn = {1680-7316},
	url = {https://acp.copernicus.org/articles/18/13031/2018/},
	doi = {10.5194/acp-18-13031-2018},
	language = {English},
	number = {17},
	urldate = {2024-02-16},
	journal = {Atmospheric Chemistry and Physics},
	author = {Johnson, Jill S. and Regayre, Leighton A. and Yoshioka, Masaru and Pringle, Kirsty J. and Lee, Lindsay A. and Sexton, David M. H. and Rostron, John W. and Booth, Ben B. B. and Carslaw, Kenneth S.},
	month = sep,
	year = {2018},
	pages = {13031--13053},
}

@article{regayre_aerosol_2018,
	title = {Aerosol and physical atmosphere model parameters are both important sources of uncertainty in aerosol {ERF}},
	volume = {18},
	issn = {1680-7316},
	url = {https://acp.copernicus.org/articles/18/9975/2018/},
	doi = {10.5194/acp-18-9975-2018},
	language = {English},
	number = {13},
	urldate = {2024-02-16},
	journal = {Atmospheric Chemistry and Physics},
	author = {Regayre, Leighton A. and Johnson, Jill S. and Yoshioka, Masaru and Pringle, Kirsty J. and Sexton, David M. H. and Booth, Ben B. B. and Lee, Lindsay A. and Bellouin, Nicolas and Carslaw, Kenneth S.},
	month = jul,
	year = {2018},
	pages = {9975--10006},
}

@article{latin,
author = {M. D. McKay and R. J. Beckman and W. J. Conover},
title = {Comparison of Three Methods for Selecting Values of Input Variables in the Analysis of Output from a Computer Code},
journal = {Technometrics},
volume = {21},
number = {2},
pages = {239--245},
year = {1979},
publisher = {Taylor \& Francis},
doi = {10.1080/00401706.1979.10489755},
}

@article{regayre_value_2020,
	title = {The value of remote marine aerosol measurements for constraining radiative forcing uncertainty},
	volume = {20},
	issn = {1680-7316},
	url = {https://acp.copernicus.org/articles/20/10063/2020/},
	doi = {10.5194/acp-20-10063-2020},
	language = {English},
	number = {16},
	urldate = {2024-02-16},
	journal = {Atmospheric Chemistry and Physics},
	author = {Regayre, Leighton A. and Schmale, Julia and Johnson, Jill S. and Tatzelt, Christian and Baccarini, Andrea and Henning, Silvia and Yoshioka, Masaru and Stratmann, Frank and Gysel-Beer, Martin and Grosvenor, Daniel P. and others},
	month = aug,
	year = {2020},
	pages = {10063--10072},
}

@inproceedings{kull_beta_2017,
	title = {Beta calibration: a well-founded and easily implemented improvement on logistic calibration for binary classifiers},
	issn = {2640-3498},
	shorttitle = {Beta calibration},
	url = {https://proceedings.mlr.press/v54/kull17a.html},
	language = {en},
	urldate = {2026-01-05},
	booktitle = {Proceedings of the 20th {International} {Conference} on {Artificial} {Intelligence} and {Statistics}},
	publisher = {PMLR},
	author = {Kull, Meelis and Silva Filho, Telmo and Flach, Peter},
	month = apr,
	year = {2017},
	pages = {623--631},
}

@article{schafer_constructing_2009,
	title = {Constructing {Confidence} {Regions} of {Optimal} {Expected} {Size}},
	volume = {104},
	issn = {0162-1459},
	url = {https://doi.org/10.1198/jasa.2009.tm07420},
	doi = {10.1198/jasa.2009.tm07420},
	number = {487},
	urldate = {2024-02-16},
	journal = {Journal of the American Statistical Association},
	author = {Schafer, Chad M. and Stark, Philip B.},
	month = sep,
	year = {2009},
	pages = {1080--1089},
}

@misc{leonte_tre,
	title = {Simulation-based inference via telescoping ratio estimation for trawl processes},
	url = {http://arxiv.org/abs/2510.04042},
	doi = {10.48550/arXiv.2510.04042},
	urldate = {2025-11-20},
	publisher = {arXiv},
	author = {Leonte, Dan and Huser, Raphaël and Veraart, Almut E. D.},
	month = oct,
	year = {2025},
	note = {arXiv:2510.04042 [stat]},
}

@article{cranmer_frontier_2020,
	title = {The frontier of simulation-based inference},
	volume = {117},
	url = {https://www.pnas.org/doi/abs/10.1073/pnas.1912789117},
	doi = {10.1073/pnas.1912789117},
	number = {48},
	urldate = {2024-02-16},
	journal = {Proceedings of the National Academy of Sciences},
	author = {Cranmer, Kyle and Brehmer, Johann and Louppe, Gilles},
	month = dec,
	year = {2020},
	pages = {30055--30062},
}

@misc{Cranmer2016,
      title={Approximating Likelihood Ratios with Calibrated Discriminative Classifiers}, 
      author={Kyle Cranmer and Juan Pavez and Gilles Louppe},
      year={2016},
      eprint={1506.02169},
      archivePrefix={arXiv},
      primaryClass={stat.AP},
      url={https://arxiv.org/abs/1506.02169},
  doi = {10.48550/arXiv.1506.02169},
}

@article{patil_objective_2022,
	title = {Objective {Frequentist} {Uncertainty} {Quantification} for {Atmospheric} $\mathrm{CO}_2$ {Retrievals}},
	volume = {10},
	url = {https://epubs.siam.org/doi/abs/10.1137/20M1356403},
	doi = {10.1137/20M1356403},
	number = {3},
	urldate = {2024-02-16},
	journal = {SIAM/ASA Journal on Uncertainty Quantification},
	author = {Patil, Pratik and Kuusela, Mikael and Hobbs, Jonathan},
	month = sep,
	year = {2022},
	pages = {827--859},
}

@article{stanley_uncertainty_2022,
	title = {Uncertainty quantification for wide-bin unfolding: one-at-a-time strict bounds and prior-optimized confidence intervals},
	volume = {17},
	issn = {1748-0221},
	shorttitle = {Uncertainty quantification for wide-bin unfolding},
	url = {https://dx.doi.org/10.1088/1748-0221/17/10/P10013},
	doi = {10.1088/1748-0221/17/10/P10013},
	language = {en},
	number = {10},
	urldate = {2024-02-16},
	journal = {Journal of Instrumentation},
	author = {Stanley, Michael and Patil, Pratik and Kuusela, Mikael},
	month = oct,
	year = {2022},
	pages = {P10013},
}

@article{stark_inference_1992,
	title = {Inference in infinite-dimensional inverse problems: {Discretization} and duality},
	volume = {97},
	copyright = {Copyright 1992 by the American Geophysical Union.},
	issn = {2156-2202},
	shorttitle = {Inference in infinite-dimensional inverse problems},
	url = {https://onlinelibrary.wiley.com/doi/abs/10.1029/92JB00739},
	doi = {10.1029/92JB00739},
	language = {en},
	number = {B10},
	urldate = {2024-02-16},
	journal = {Journal of Geophysical Research: Solid Earth},
	author = {Stark, Philip B.},
	year = {1992},
	pages = {14055--14082},
}

@article{pakman_exact_2014,
	title = {Exact {Hamiltonian} {Monte} {Carlo} for {Truncated} {Multivariate} {Gaussians}},
	volume = {23},
	issn = {1061-8600},
	url = {https://doi.org/10.1080/10618600.2013.788448},
	doi = {10.1080/10618600.2013.788448},
	number = {2},
	urldate = {2024-03-19},
	journal = {Journal of Computational and Graphical Statistics},
	author = {Pakman, Ari and Paninski, Liam},
	month = apr,
	year = {2014},
	pages = {518--542},
}

@article{rockafellar_characterization_1966,
	title = {Characterization of the subdifferentials of convex functions},
	volume = {17},
	issn = {0030-8730},
	url = {https://msp.org/pjm/1966/17-3/p08.xhtml},
	number = {3},
    doi = {10.2140/pjm.1966.17.497},
	urldate = {2024-11-01},
	journal = {Pacific Journal of Mathematics},
	author = {Rockafellar, Ralph},
	month = jun,
	year = {1966},
	pages = {497--510},
}

@article{sellar_ukesm1_2019,
	title = {{UKESM1}: {Description} and {Evaluation} of the {U}.{K}. {Earth} {System} {Model}},
	volume = {11},
	copyright = {©2019. The Authors.},
	issn = {1942-2466},
	shorttitle = {{UKESM1}},
	url = {https://onlinelibrary.wiley.com/doi/abs/10.1029/2019MS001739},
	doi = {10.1029/2019MS001739},
	language = {en},
	number = {12},
	urldate = {2024-11-01},
	journal = {Journal of Advances in Modeling Earth Systems},
	author = {Sellar, Alistair A. and Jones, Colin G. and Mulcahy, Jane P. and Tang, Yongming and Yool, Andrew and Wiltshire, Andy and O'Connor, Fiona M. and Stringer, Marc and Hill, Richard and Palmieri, Julien and others},
	year = {2019},
	pages = {4513--4558},
}

@article{randles_merra-2_2017,
	title = {The {MERRA}-2 {Aerosol} {Reanalysis}, 1980 {Onward}. {Part} {I}: {System} {Description} and {Data} {Assimilation} {Evaluation}},
	shorttitle = {The {MERRA}-2 {Aerosol} {Reanalysis}, 1980 {Onward}. {Part} {I}},
	url = {https://journals.ametsoc.org/view/journals/clim/30/17/jcli-d-16-0609.1.xml},
	doi = {10.1175/JCLI-D-16-0609.1},
	journal = {Journal of Climate},
	volume = {30},
	number = {17},
	pages = {6823--6850},
	language = {en},
	urldate = {2024-11-08},
	author = {Randles, C. A. and Silva, A. M. da and Buchard, V. and Colarco, P. R. and Darmenov, A. and Govindaraju, R. and Smirnov, A. and Holben, B. and Ferrare, R. and Hair, J. and others},
	month = sep,
	year = {2017},
}

@article{gelaro_modern-era_2017,
	title = {The {Modern}-{Era} {Retrospective} {Analysis} for {Research} and {Applications}, {Version} 2 ({MERRA}-2)},
	url = {https://journals.ametsoc.org/view/journals/clim/30/14/jcli-d-16-0758.1.xml},
	doi = {10.1175/JCLI-D-16-0758.1},
	journal = {Journal of Climate},
	volume = {30},
	number = {14},
	pages = {5419--5454},
	language = {en},
	urldate = {2024-11-08},
	author = {Gelaro, Ronald and McCarty, Will and Suárez, Max J. and Todling, Ricardo and Molod, Andrea and Takacs, Lawrence and Randles, Cynthia A. and Darmenov, Anton and Bosilovich, Michael G. and Reichle, Rolf and others},
	month = jul,
	year = {2017},
}

@article{rienecker_merra_2011,
	title = {{MERRA}: {NASA}’s {Modern}-{Era} {Retrospective} {Analysis} for {Research} and {Applications}},
	shorttitle = {{MERRA}},
	url = {https://journals.ametsoc.org/view/journals/clim/24/14/jcli-d-11-00015.1.xml},
	doi = {10.1175/JCLI-D-11-00015.1},
	journal = {Journal of Climate},
	volume = {24},
	number = {14},
	pages = {3624--3648},
	language = {en},
	urldate = {2024-11-08},
	author = {Rienecker, Michele M. and Suarez, Max J. and Gelaro, Ronald and Todling, Ricardo and Bacmeister, Julio and Liu, Emily and Bosilovich, Michael G. and Schubert, Siegfried D. and Takacs, Lawrence and Kim, Gi-Kong and others},
	month = jul,
	year = {2011},
}

@article{chin_tropospheric_2002,
	author = "Mian Chin and Paul Ginoux and Stefan Kinne and Omar Torres and Brent N. Holben and Bryan N. Duncan and Randall V. Martin and Jennifer A. Logan and Akiko Higurashi and Teruyuki Nakajima",
      title = "Tropospheric Aerosol Optical Thickness from the GOCART Model and Comparisons with Satellite and Sun Photometer Measurements",
      journal = "Journal of the Atmospheric Sciences",
      year = "2002",
      publisher = "American Meteorological Society",
      address = "Boston MA, USA",
      volume = "59",
      number = "3",
      doi = "10.1175/1520-0469(2002)059<0461:TAOTFT>2.0.CO;2",
      pages=      "461--483",
}

@article{colarco_online_2010,
	author = {Colarco, Peter and da Silva, Arlindo and Chin, Mian and Diehl, Thomas},
title = {Online simulations of global aerosol distributions in the NASA GEOS-4 model and comparisons to satellite and ground-based aerosol optical depth},
journal = {Journal of Geophysical Research: Atmospheres},
volume = {115},
number = {D14},
doi = {10.1029/2009JD012820},
url = {https://agupubs.onlinelibrary.wiley.com/doi/abs/10.1029/2009JD012820},
eprint = {https://agupubs.onlinelibrary.wiley.com/doi/pdf/10.1029/2009JD012820},
year = {2010}
}

@ARTICLE{2020SciPy-NMeth,
  author  = {Virtanen, Pauli and Gommers, Ralf and Oliphant, Travis E. and Haberland, Matt and Reddy, Tyler and Cournapeau, David and Burovski, Evgeni and Peterson, Pearu and Weckesser, Warren and Bright, Jonathan and others},
  title   = {{{SciPy} 1.0: Fundamental Algorithms for Scientific
            Computing in Python}},
  journal = {Nature Methods},
  year    = {2020},
  volume  = {17},
  number  = {3},
  pages   = {261--272},
  adsurl  = {https://rdcu.be/b08Wh},
  doi     = {10.1038/s41592-019-0686-2},
}

@article{english_evaluating_2021,
	title = {Evaluating {Operational} and {Experimental} {HRRR} {Model} {Forecasts} of {Atmospheric} {River} {Events} in {California}},
	url = {https://journals.ametsoc.org/view/journals/wefo/36/6/WAF-D-21-0081.1.xml},
	doi = {10.1175/WAF-D-21-0081.1},
	journal = {Weather and Forecasting},
	volume = {36},
	number = {6},
	pages = {1925--1944},
	language = {en},
	urldate = {2024-11-13},
	author = {English, Jason M. and Turner, David D. and Alcott, Trevor I. and Moninger, William R. and Bytheway, Janice L. and Cifelli, Robert and Marquis, Melinda},
	month = dec,
	year = {2021},
}

@misc{barbosa_aguiar_met_2021,
	title = {The {Met} {Office} operational global ocean forecast system {FOAM}-{ORCA12}},
	url = {https://ui.adsabs.harvard.edu/abs/2021EGUGA..23.8491B},
	doi = {10.5194/egusphere-egu21-8491},
	urldate = {2024-11-13},
	author = {Barbosa Aguiar, Ana and Waters, Jennifer and Price, Martin and Inverarity, Gordon and Pequignet, Christine and Maksymczuk, Jan and Smout-Day, Kerry and Martin, Matthew and Bell, Mike and While, James and others},
	month = apr,
	year = {2021},
	howpublished = {EGU General Assembly 2021, EGU21-8491},
}

@article{campos-caba_assessing_2024,
	title = {Assessing the storm surge model performance: {What} error indicators can measure the skill?},
	shorttitle = {Assessing the storm surge model performance},
	url = {https://egusphere.copernicus.org/preprints/2024/egusphere-2024-1415/},
	doi = {10.5194/egusphere-2024-1415},
	language = {English},
	urldate = {2024-11-13},
	journal = {EGUsphere},
	author = {Campos-Caba, Rodrigo and Mentaschi, Lorenzo and Alessandri, Jacopo and Camus, Paula and Mazzino, Andrea and Ferrari, Franceso and Federico, Ivan and Vousdoukas, Michalis and Tondello, Massimo},
	month = may,
	year = {2024},
	pages = {1--27},
}

@article{crocker_approach_2020,
	title = {An approach to the verification of high-resolution ocean models using spatial methods},
	volume = {16},
	issn = {1812-0784},
	url = {https://os.copernicus.org/articles/16/831/2020/},
	doi = {10.5194/os-16-831-2020},
	language = {English},
	number = {4},
	urldate = {2024-11-13},
	journal = {Ocean Science},
	author = {Crocker, Ric and Maksymczuk, Jan and Mittermaier, Marion and Tonani, Marina and Pequignet, Christine},
	month = jul,
	year = {2020},
	pages = {831--845},
}

@article{farchi_using_2016,
	title = {Using the {Wasserstein} distance to compare fields of pollutants: application to the radionuclide atmospheric dispersion of the {Fukushima}-{Daiichi} accident},
	volume = {68},
	shorttitle = {Using the {Wasserstein} distance to compare fields of pollutants},
	url = {https://doi.org/10.3402/tellusb.v68.31682},
	doi = {10.3402/tellusb.v68.31682},
	number = {1},
	urldate = {2024-11-13},
	journal = {Tellus B: Chemical and Physical Meteorology},
	author = {Farchi, Alban and Bocquet, Marc and Roustan, Yelva and Mathieu, Anne and Quérel, Arnaud},
	month = dec,
	year = {2016},
	pages = {31682},
}

@inproceedings{garrett_validating_2024,
	 author = {Garrett, Robert C. and Harris, Trevor and Wang, Zhuo and Li, Bo},
 booktitle = {Advances in Neural Information Processing Systems},
 doi = {10.52202/079017-1886},
 editor = {A. Globerson and L. Mackey and D. Belgrave and A. Fan and U. Paquet and J. Tomczak and C. Zhang},
 pages = {59119--59149},
 publisher = {Curran Associates, Inc.},
 title = {Validating Climate Models with Spherical Convolutional Wasserstein Distance},
 url = {https://proceedings.neurips.cc/paper_files/paper/2024/file/6cac74e7bb50d1f21626800f5b49a869-Paper-Conference.pdf},
 volume = {37},
 year = {2024}
}

@article{vissio_evaluating_2020,
	title = {Evaluating the {Performance} of {Climate} {Models} {Based} on {Wasserstein} {Distance}},
	volume = {47},
	copyright = {©2020. The Authors.},
	issn = {1944-8007},
	url = {https://onlinelibrary.wiley.com/doi/abs/10.1029/2020GL089385},
	doi = {10.1029/2020GL089385},
	language = {en},
	number = {21},
	urldate = {2024-02-07},
	journal = {Geophysical Research Letters},
	author = {Vissio, Gabriele and Lembo, Valerio and Lucarini, Valerio and Ghil, Michael},
	year = {2020},
	pages = {e2020GL089385},
}

@misc{xie_rediscover_2023,
	title = {Rediscover {Climate} {Change} during {Global} {Warming} {Slowdown} via {Wasserstein} {Stability} {Analysis}},
	url = {http://arxiv.org/abs/2303.18067},
	doi = {10.48550/arXiv.2303.18067},
	urldate = {2024-02-07},
	publisher = {arXiv},
	author = {Xie, Zhiang and Chen, Dongwei and Li, Puxi},
	month = may,
	year = {2023},
	note = {arXiv:2303.18067 [physics, stat]},
}

@article{robin_detecting_2017,
	title = {Detecting changes in forced climate attractors with {Wasserstein} distance},
	volume = {24},
	issn = {1023-5809},
	url = {https://npg.copernicus.org/articles/24/393/2017/},
	doi = {10.5194/npg-24-393-2017},
	language = {English},
	number = {3},
	urldate = {2024-02-07},
	journal = {Nonlinear Processes in Geophysics},
	author = {Robin, Yoann and Yiou, Pascal and Naveau, Philippe},
	month = jul,
	year = {2017},
	pages = {393--405},
}

@article{robin_multivariate_2019,
	title = {Multivariate stochastic bias corrections with optimal transport},
	volume = {23},
	issn = {1027-5606},
	url = {https://hess.copernicus.org/articles/23/773/2019/},
	doi = {10.5194/hess-23-773-2019},
	language = {English},
	number = {2},
	urldate = {2024-02-15},
	journal = {Hydrology and Earth System Sciences},
	author = {Robin, Yoann and Vrac, Mathieu and Naveau, Philippe and Yiou, Pascal},
	month = feb,
	year = {2019},
	pages = {773--786},
}

@article{guan_computer_2019,
	title = {Computer {Model} {Calibration} {Based} on {Image} {Warping} {Metrics}: {An} {Application} for {Sea} {Ice} {Deformation}},
	volume = {24},
	issn = {1537-2693},
	shorttitle = {Computer {Model} {Calibration} {Based} on {Image} {Warping} {Metrics}},
	url = {https://doi.org/10.1007/s13253-019-00353-7},
	doi = {10.1007/s13253-019-00353-7},
	language = {en},
	number = {3},
	urldate = {2024-11-13},
	journal = {Journal of Agricultural, Biological and Environmental Statistics},
	author = {Guan, Yawen and Sampson, Christian and Tucker, J. Derek and Chang, Won and Mondal, Anirban and Haran, Murali and Sulsky, Deborah},
	month = sep,
	year = {2019},
	pages = {444--463},
}

@article{stevens2015rethinking,
  author  = {Stevens, Bjorn},
  title   = {Rethinking the Lower Bound on Aerosol Radiative Forcing},
  journal = {Journal of Climate},
  volume  = {28},
  number  = {12},
  pages   = {4794--4819},
  year    = {2015},
  doi     = {10.1175/JCLI-D-14-00656.1}
}

@article{zhong2023threefold,
  author  = {Zhong, Qirui and Schutgens, Nick and van der Werf, Guido R. and Takemura, Toshihiko and van Noije, Twan and Mielonen, Tero and Checa-Garcia, Ramiro and Lohmann, Ulrike and Kirkev{\aa}g, Alf and Olivi{\'e}, Dirk J. L. and others},
  title   = {Threefold reduction of modeled uncertainty in direct radiative effects over biomass burning regions by constraining absorbing aerosols},
  journal = {Science Advances},
  volume  = {9},
  number  = {48},
  pages   = {eadi3568},
  year    = {2023},
  doi     = {10.1126/sciadv.adi3568}
}

@article{nugent2026overview,
  title={Overview of the Nephele perturbed parameter ensemble for aerosol-cloud Interactions in E3SMv3},
  author={Nugent, Jacqueline M and Brown, Hunter and Kirby, A and McCoy, Daniel T and Allen, G and Aerenson, Travis and Burrows, Susannah M and Caulton, Dana and Fan, Jiwen and Feng, Yan and others},
  journal={Journal of Advances in Modeling Earth Systems},
  volume={18},
  number={2},
  pages={e2025MS004989},
  year={2026},
  publisher={Wiley Online Library},
  doi = {10.1029/2025MS004989},
}

@article{shen2026keeping,
  title={Keeping Score: Adaptive, Tuning-Free Loss Weighting for Score-Augmented Neural Ratio Estimation},
  author={Shen, Alexander and Kuusela, Mikael},
  journal={arXiv preprint arXiv:2605.12118},
  year={2026},
  doi = {10.48550/arXiv.2605.12118},
}

@book{gramacy2020surrogates,
  title={Surrogates: Gaussian process modeling, design, and optimization for the applied sciences},
  author={Gramacy, Robert B},
  year={2020},
  publisher={CRC press}
}

@article{sanchez_inprep,
    title={Confidence intervals on uncertain parameters in atmospheric
simulations focused on African fires},
    author={Sanchez, Victor Alejandro and Carzon, James and Kuusela, Mikael and Adams, Darren and Regayre, Leighton and Gordon, Hamish},
    year={in preparation}
}

\end{document}


\begin{frontmatter}
\title{Supplementary Material}

\end{frontmatter}

\setcounter{section}{0}
\renewcommand{\thesection}{S\arabic{section}}
\renewcommand{\thesubsection}{S\arabic{section}.\arabic{subsection}}
\setcounter{table}{0}
\renewcommand{\thetable}{S\arabic{table}}
\setcounter{page}{1}
\renewcommand{\thepage}{S\arabic{page}}

\section{Notation}\FloatBarrier\ \\ 
\vspace{-0.5cm}
\begin{table}[H]
  \centering
  \caption{Reference table for notation}\label{notation}
  \begin{tabular}{l|l}
    \toprule
    Notation & Meaning \\ \midrule 
    $\vecb{x} = [x, y]^T$ & Spatial coordinates (longitude and latitude) \\
    $t$ & time \\
    $\vecb{z}$ & AOD observations \\ 
    $T$ & \Tmap representing spatial transport error \\ 
    $\phi$ & Convex potential governing the \tmap $T$ such that $T=\grad\phi$\\
    $\vecb{u}$ & Vector of climate model parameters \\
    $f$ & Climate model \\
    $\hat{f}$ & Emulator for climate model  \\
    $f_T$ & Transported emulator output \\
    $\varepsilon_{\vecb{x},t,emu}$ & Emulation error at location $\bx$ and time $t$ \\
    $\varepsilon_{\vecb{x},t,obs}$ & Satellite measurement error at location $\bx$ and time $t$ \\
    $\varepsilon_{\vecb{x},t,other}$ & Other sources of vertical error at location $\bx$ and time $t$ \\
    $D_{train}$ & Set of quadruplets $(\vecb{u},\vecb{x},t,f(\vecb{x},t;\bu))$ used to train the emulators\\
    $\tlx$, $\tly$, $\tsd$ & \Tmap covariance kernel length scales and variance parameters\\
    $\tpars$ & Vector of \tmap covariance kernel parameters $[\tlx,\tly,\tsd]^T$\\
    $\tsd_s$ & Reparameterized \tmap variance parameter\\
    $\alx$, $\aly$, $\asd$ & Additive covariance kernel length scales and variance parameter\\
    $\apars$ & Vector of additive covariance kernel parameters $[\asd,\alx,\aly]^T$\\
    $\mathbf{J}$, $\mathbf{H}$ & Jacobian and Hessian operators \\
    \bottomrule
  \end{tabular}
\end{table}

\section{Neural Models}
\subsection{Telescoping Ratio Estimator (TRE) Details}
We use the following TRE decompositions for each neural likelihood model:
\begin{enumerate}
    \item Model STEM-SA: $\btheta = \bracs{\bu, \sigma, \bell, \delta, \bell^v}\T$
    \begin{equation}\label{eq:tre_stemsa}
        \mathcal{L}(\btheta; \bz) \propto
        \underbrace{\frac{p(\sigma, \bell^v, \delta, \bu, \bz| \bell)}{p(\sigma, \bell^v, \delta, \bu, \bz)}}_{\bell \text{ Classifier}}
        \underbrace{\frac{p(\bell^v, \delta, \bu, \bz| \sigma)}{p(\bell^v, \delta, \bu, \bz)}}_{\sigma \text{ Classifier}}
        \underbrace{\frac{p(\delta, \bu, \bz| \bell^v)}{p(\delta, \bu, \bz)}}_{\bell^v \text{ Classifier}}
        \underbrace{\frac{p(\bu, \bz| \delta)}{p(\bu, \bz)}}_{\delta \text{ Classifier}}
        \underbrace{\frac{p(\bz|\bu)}{p(\bz)}}_{\bu \text{ Classifier}}.
    \end{equation}
    \item Model STEM-IA: $\btheta = \bracs{\bu, \sigma, \bell, \delta}\T$
    \begin{equation}\label{eq:tre_stemia}
        \mathcal{L}(\btheta; \bz) \propto 
        \underbrace{\frac{p(\sigma, \delta, \bu, \bz| \bell)}{p(\sigma, \delta, \bu, \bz)}}_{\bell \text{ Classifier}}
        \underbrace{\frac{p(\delta, \bu,\bz| \sigma)}{p(\delta, \bu, \bz)}}_{\sigma \text{ Classifier}}
        \underbrace{\frac{p(\bu,\bz | \delta)}{p(\bu, \bz)}}_{\delta \text{ Classifier}} 
        \underbrace{\frac{p(\bz|\bu)}{p(\bz)}}_{\bu \text{ Classifier}}.
    \end{equation}
    \item Model STEM: $\btheta = \bracs{\bu, \sigma, \bell}\T$
    \begin{equation}\label{eq:tre_stem}
        \mathcal{L}(\btheta; \bz) \propto 
        \underbrace{\frac{p(\sigma, \bu, \bz| \bell)}{p(\sigma, \bu, \bz)}}_{\bell \text{ Classifier}}
        \underbrace{\frac{p(\bu, \bz| \sigma)}{p(\bu, \bz)}}_{\sigma \text{ Classifier}}
        \underbrace{\frac{p(\bz | \bu)}{p(\bz)}}_{\bu \text{ Classifier}}.
    \end{equation}
\end{enumerate}
Each classifier can be written according to \eqref{generictre}
\begin{equation}
    \label{generictre}
    h(\btheta,\bz) = \frac{p(\bz,\btheta^g|\btheta^c)}{p(\bz,\btheta^g)} \overset{(i)}{=} \frac{p(\bz,\btheta^g,\btheta^c)}{p(\bz,\btheta^g)p(\btheta^c)},
\end{equation}
where $\btheta^g$ and $\btheta^c$ denote subsets of the parameter vector $\btheta$ and $(i)$ uses Bayes rule to rewrite the classifier as the ratio of its class densities. This means that the classifier is learning to separate the following two classes:
\begin{equation}
    \begin{split}
        &\mcC_1:\quad (\bz_1,\btheta^g_1,\btheta^c_1)^1,\hdots,(\bz_n,\btheta^g_n,\btheta^c_n)^1\simiid p(\bz,\btheta^g,\btheta^c) \\
        &\mcC_2:\quad (\bz_1,\btheta^g_1,\btheta^c_1)^2,\hdots,(\bz_m,\btheta^g_m,\btheta^c_m)^2\simiid p(\bz,\btheta^g)p(\btheta^c).
    \end{split}
\end{equation}
In both classes, $\btheta^g$ appears in the joint distribution with $\bz$ therefore $\btheta^g$ always consists of parameters that generated the observation $\bz$. Then $\btheta^c$ is the class determining parameter that the model needs to learn if it generates or is independent of the observation. This is done in practice by storing both the generating parameters and the label corresponding parameters with each observation, then for each TRE model we take $\btheta^g$ from the generating parameters and $\btheta^c$ from the label corresponding parameters. 

\subsection{Neural Likelihood Data}\label{sec:nldata}
We have access to 10,000 emulator predictions sampled uniformly from the 12 dimensional parameter space shown in Table \ref{sim_params}. The parameter ranges were selected via expert elicitation, and parameters denoted with a $^*$ were varied on a logarithmic scale. Since previous work found that only Smoke Emissions and Dry Deposition of Accumulation Mode Aerosol (bolded) had a significant effect, we limit our analysis to those variables and allow the neural model to implicitly marginalize over the other 10.
\begin{table}[H]
    \centering
    \caption{Simulation parameters with their respective ranges. Parameters in bold were investigated explicitly and the others were randomized over. Parameters with a $^*$ were varied on a logarithmic scale. }\label{sim_params}
    \begin{tabular}{l|l|l}
        \toprule 
        Climate Model Parameter & Lower Bound & Upper Bound \\ \midrule 
        \textbf{Smoke Emissions}$^*$ & 0.25 & 4 \\
        \textbf{Dry Deposition of Accumulation Mode Aerosol}$^*$ & 0.1 & 10 \\
        {Sea Spray Emissions}$^*$ & 0.25 & 4 \\
        Smoke Diameter (nm) & 90 & 299 \\
        Standard Deviation of Updraft Velocity & 0.4 & 1.2 \\
        Cloud top Entrainment Rate & 0.02 & 0.5 \\
        Beta Parameter & -0.15 & -0.13 \\
        Kappa-Kohler Coefficient for Organic Carbon & 0.2 & 0.65 \\
        Dimethyl Sulfide Ocean Surface Concentration$^*$ & 0.33 & 3 \\
        Anthropogenic SO$_2$$^*$ & 0.6 & 1.5 \\
        Autoconversion Exponent & -3 & -1 \\ 
        Black Carbon Refractive Index & 0.4 & 1 \\
        \bottomrule
    \end{tabular}
\end{table}

We take the 10,000 samples and split them into four datasets: a training, validation, calibration and evaluation dataset with respectively 6000, 1500, 1000 and 1500 samples. For each dataset, we sample the same number of nuisance parameter combinations using Latin Hypercube sampling \citep{latin}. The bounds for each nuisance parameter are shown in Table \ref{nuis_params}. 
\begin{table}[ht]
    \centering
    \caption{Nuisance parameters with their respective ranges.  Parameters with a $^*$ were varied on a logarithmic scale. }\label{nuis_params}
    \begin{tabular}{l|l|l}
        \toprule 
        Nuisance Parameter & Lower Bound & Upper Bound \\ \midrule 
        $\sigma_s$ & 0 & 1.6 \\
        $\ell_x^*$ & 3.75 & 250 \\
        $\ell_y^*$ & 2.5 & 250 \\ 
        $\delta$ & 0 & 0.4 \\
        $\ell_x^{v*}$ & 3.75 & 250 \\
        $\ell_y^{v*}$ & 2.5 & 250 \\ 
        \bottomrule
    \end{tabular}
\end{table}

Following \citet{walchessen_neural} who found that training a neural likelihood with multiple observations per parameter improved performance, we sample 200 AOD realizations per set of parameters for the training and validation datasets. We also use the method of \citet{walchessen_neural} to construct the non-associated class from the class of samples with their generated parameters. This leads to a total of 2.4 million training examples and 600 thousand validation examples.

\subsection{Emulator Training}
In this work we used a subset of the AOD emulator predictions from \citet{sanchez2026}. The full dataset provides emulation predictions on a $1.25^\circ\times 1.875^\circ$ spatial grid over the spatial region from Latitude $45^\circ$S to $15^\circ$N and Longitude $60^\circ$W to $45^\circ$E. These spatial predictions are available for $10,000$ parameter samples with twice daily coverage over August 1-14, 2017. These emulators were trained using Gaussian process regression. We used Gaussian process emulators since they naturally provide interpretable estimates of the prediction uncertainty \citep{gramacy2020surrogates}, which are an important part of the uncertainty in our statistical model. We trained pixel-wise emulators where a separate emulator was fit for every grid point in the simulation domain. This serves to ensure that the emulator uncertainty is solely dependent on the model parameters of interest. As training data we used simulated AOD from 121 global simulations of the atmosphere-only configuration of the UK Earth System Model \citep{sellar_ukesm1_2019} where the parameter combinations for each simulation were sampled from the previously described bounds using Latin Hypercube sampling \citep{latin}. The trained emulators then enabled us to perform dense and comprehensive sampling of the parameter space, which would be computationally infeasible for the true simulator.

In practice, this involved approximately $73,000$ independently trained emulators–-one for each grid point-time step combination. Efficient training and inference is therefore critical and, to this end, we used the highly parallelized infrastructure from \citet{carzon_statistical_2023,carzon_statistical_2025} in collaboration with C3.AI, where we leveraged Microsoft Azure for scalable data storage. This system drastically reduced the wall-time necessary for training by over an order of magnitude compared to serial approaches and enables rapid inference across the full emulator population. Infrastructure at C3.AI relied heavily on SQL-like tables for efficient querying of data points and organization of the training data for each grid point. 

The subset of the emulator predictions used in this work includes spatial predictions on the same spatial grid in the spatial region over Central Africa from Latitude $20^\circ$S to $10^\circ$N and Longitude $5^\circ$W to $30^\circ$E. This is larger than the observation region in the main manuscript from Latitude $15^\circ$S to $5^\circ$N and Longitude $0^\circ$ to $25^\circ$E for technical reasons involving the estimation of the transported field which is described in Section~\ref{regridding}. We use once-daily predictions from 12:20pm UTC on August 1, 7 and 14, 2017 for all $10,000$ parameter samples. Emulator validation will be documented by \citet{sanchez_inprep}; the precise best-fitting transport maps in this work may depend on the quality of the emulators but the methods developed here do not.

\subsection{On-The-Fly Generation}\label{otf}
Because of the large dataset size, it is impossible to hold the dataset in memory. So instead we generate samples on-the-fly. To do this, we store the 6000 emulator mean predictions, emulator standard deviations, climate model parameters, nuisance parameters and sampled transport maps for each set of nuisance parameters in the training dataset. Then we store a list of indices for each of the 2.4 million observations that denote the generating parameters, the label-matched parameters and the labels. Then when the dataset returns an observation, it returns separate arrays of the corresponding emulator mean prediction, emulator standard deviation, generating parameters, label-matched parameters and a transport map sampled from the stored transport maps for the particular generating parameters. 

Next, the emulator mean, emulator standard deviation, transport map and generating parameters are passed into an error model that computes the resulting observation. All error models transform the emulator mean and standard deviation according to the transport map and then sample an additive error at each location corresponding to the transformed standard deviation. The STEM error model returns this field as is, the STEM-IA error model adds an additional independent additive error with standard deviation $\delta$ from the generating parameters, and the STEM-SA error model adds an additional correlated additive error based on the generating parameters $\delta$, $\ell_x^v$, and $\ell_y^v$. Finally, this generated observation, the label-matched parameters and the corresponding label are used to train the neural model.

While this on-the-fly generation was implemented initially for storage reasons, it also helps increase the variety of samples that the model is trained on since each epoch it will see new observations generated from the same sets of parameters. We use this generation process for each of the four datasets.

\begin{note}
    We store sampled transport maps instead of generating them on-the-fly using the Exact HMC sampler because sampling requires inverting a $1000\times1000$ matrix every time the sampler is initialized. We found this was too slow to implement on-the-fly so instead we presample the transport maps in bulk so that the inversion only needs to happen once per parameter instead of once per sample. See Section 4.2 for details on sampling.
\end{note}

\subsection{Model Architecture}
For simplicity, we use the same model architecture for every classifier in the TRE surrogate model. The only difference is the size of the parameter vector $\btheta$ concatenated with the flattened output of the feature extractor before being input into the classification head. Table \ref{arch} shows the general architecture of each model. Blocks FE 1-3 represent the feature extractor and blocks Dense 1-3 and the output represent the classification head.
\begin{table}[ht]
    \centering
    \caption{Neural model architecture for Models STEM-SA, STEM-IA, and STEM. $\btheta_{in}$ denotes the vector of parameters input into the model depending on which ratio is being learned. In this architecture, all convolutional layers have a padding of 1 to maintain the spatial dimension throughout the network.}
    \label{arch}
    \begin{tabular}{c|c|c|c}
        \toprule 
        Block & Layer Type & Width  & Activation \\
        \midrule
        FE 1 & 3x3 Convolution & 128  &  \\
        & BatchNorm & 128 & ReLU \\ \midrule
        FE 2 & 2D NonLocal & 128  & ReLU \\
        & 3x3 Convolution & 128  & \\
        & BatchNorm & 128 & ReLU \\ \midrule
        FE 3 & 2D NonLocal & 16  & ReLU \\
        & 3x3 Convolution & 16  &  \\
        & BatchNorm & 16 & ReLU \\ \midrule 
        Insert Parameters & Flatten & 3328 & \\
        & Concatenate & 3328 + len($\btheta_{in}$) & \\ \midrule 
        Dense 1 & Linear & 64  & \\
        & BatchNorm & 64  & ReLU \\ \midrule 
        Dense 2 & Linear &16 & \\
        & BatchNorm & 16 & ReLU \\ \midrule 
        Dense 3 & Linear & 8 & \\
        & BatchNorm & 8 & ReLU \\ \midrule 
        Output & Linear & 1 & Sigmoid \\ \bottomrule
    \end{tabular}
\end{table}

We use the 2D nonlocal block presented by \citet{wang2018non} as our nonlocal layer. The nonlocal block consists of two parts, the nonlocal transformation
\begin{equation}
    \by_i = \frac{1}{\mcC(\bx)}\sum_{\forall j}f(\bx_i, \bx_j) g(\bx_j),
\end{equation}
which encodes nonlocal behavior because it interacts all pairs $\bx_i$ and $\bx_j$. Then the residual connection block 
\begin{equation}
    \bz_i = W_z \by_i + \bx_i.
\end{equation}
This block maintains the input spatial dimension. For this work we use the embedded Gaussian nonlocal layer with $f(\bx_i,\bx_j)=e^{\theta(\bx_i)^T\phi(\bx_j)}$, which is similar to the usual attention head used in vision transformers \citep{dosovitskiyimage}. This results in the following operation: 
\begin{equation}
    \by = \text{softmax}(\bx\T W_\theta^T W_\phi \bx)g(\bx).
\end{equation}
We use the PyTorch implementation of the 2D embedded Gaussian nonlocal block from \citet{wang2018non} wherever the nonlocal layer appears in Table \ref{arch}.

\subsection{Training Details}
Each ratio of the TRE estimators is trained to minimize the Binary Cross Entropy loss
\begin{equation}
    BCE = -\frac{1}{N}\sum_{i=1}^N \bracs{y_i \log(p_i) + (1-y_i)\log(1-p_i)},
\end{equation}
where $y_i$ and $p_i$ denote the $i^{th}$ label and predicted probability from the neural classifier and $N$ is the number of training samples. This loss is minimized with the Adam optimizer \citep{adam} with an l2 weight decay of 0.0001. We found it important to fine tune the batch size and learning rate for each TRE model. These parameters are shown in Table \ref{trainpars}. All hyperparameters were selected to minimize the validation loss.

\begin{table}[H]
    \centering
    \caption{Training hyperparameters that were unique to each TRE model.}
    \begin{tabular}{c|c|c}
    \toprule 
        Model & Batch Size & Learning Rate \\
        \midrule 
        STEM & 2048 & 0.001 \\
        STEM-IA & 256 & 0.0001 \\ 
        STEM-SA & 1024 & 0.002 \\
        \bottomrule
    \end{tabular}
    \label{trainpars}
\end{table}

Each model is trained for a maximum of 150 epochs with an early stopping patience of 15 epochs. Since the validation dataset is generated on-the-fly as described in Section \ref{otf}, we use an exponential moving average (EMA) of the validation loss for the early stopping criterion. The EMA is calculated according to \eqref{ema}
\begin{equation}
    \label{ema}
    \bar{l}_t = \alpha l_t + (1-\alpha)\bar{l}_{t-1},
\end{equation}
where $\bar{l}_t$ is the EMA at epoch $t$, $l_t$ is the loss at epoch $t$ and $\alpha$ is the smoothing level. This procedure smooths out the noise induced by generating new validation samples every epoch. We find that $\alpha=0.4$ works well for our neural likelihood models. After the early stopping criterion has triggered, we use the model that achieved the lowest smoothed validation loss at any point during the training process.

\subsection{Calibration}
Since neural classifiers are notorious for being poorly calibrated \citep{walchessen_neural,leonte_tre} we follow \citet{leonte_tre} and perform post hoc calibration on each submodel for the TRE classifier using Beta calibration \citep{kull_beta_2017}. Let $s$ denote the output of the learned classifier, then according to Section 4.1.1 if we are separating $p_1$ from $p_2$ we have 
\begin{equation}
    R(s) = \frac{p_1(\bz)}{p_2(\bz)} = \frac{s}{1-s}.
\end{equation}
For Beta calibration, we assume that the calibrated ratio has the form 
\begin{equation}
    R(s,a,b,c) = e^c \frac{s^a}{(1-s)^b},
\end{equation}
where $(a,b,c)$ are learned using bivariate logistic regression on a calibration dataset
\begin{equation}\label{beta_logistic}
    \text{logit}(P(y=1|s)) = a s' + b s'' + c;\quad s'=\log(s); \quad s'' = -\log(1-s).
\end{equation}
See \citet{kull_beta_2017} for more details. For numerical stability we work with the outputs of the neural model before the sigmoid activation is applied. Let $x$ represent this output; then we can show
\begin{equation}
    s' = -\log\parens{1+\exp(-x)};\quad s'' = \log\parens{1+\exp(x)}.
\end{equation}
We use the log-sum-exp identity to evaluate these expressions
\begin{equation}
\begin{split}
    \log\parens{1+\exp(x)} &= m + \log\parens{\exp(-m) + \exp(x-m)};\quad m = \max\cbracs{0,x}\\
    &= \piecewise{
    \log\parens{1+\exp(x)}, & x \leq 0, \\
    x + \log\parens{1+\exp(-x)}, & x > 0.
    }
\end{split}
\end{equation}

\begin{note}
    Beta calibration is a generalization of the Platt Scaling calibration used in \citet{walchessen_neural}. If $a=b$ then \eqref{beta_logistic} recovers the Platt Scaling logistic regression
\end{note}

\vspace{-0.8cm}
\begin{equation}
        \text{logit}(P(y=1|s)) = a x + c;\quad x = \log\frac{s}{1-s}.
\end{equation}

\begin{figure}[H]
    \centering
    \includegraphics[width=0.67\linewidth]{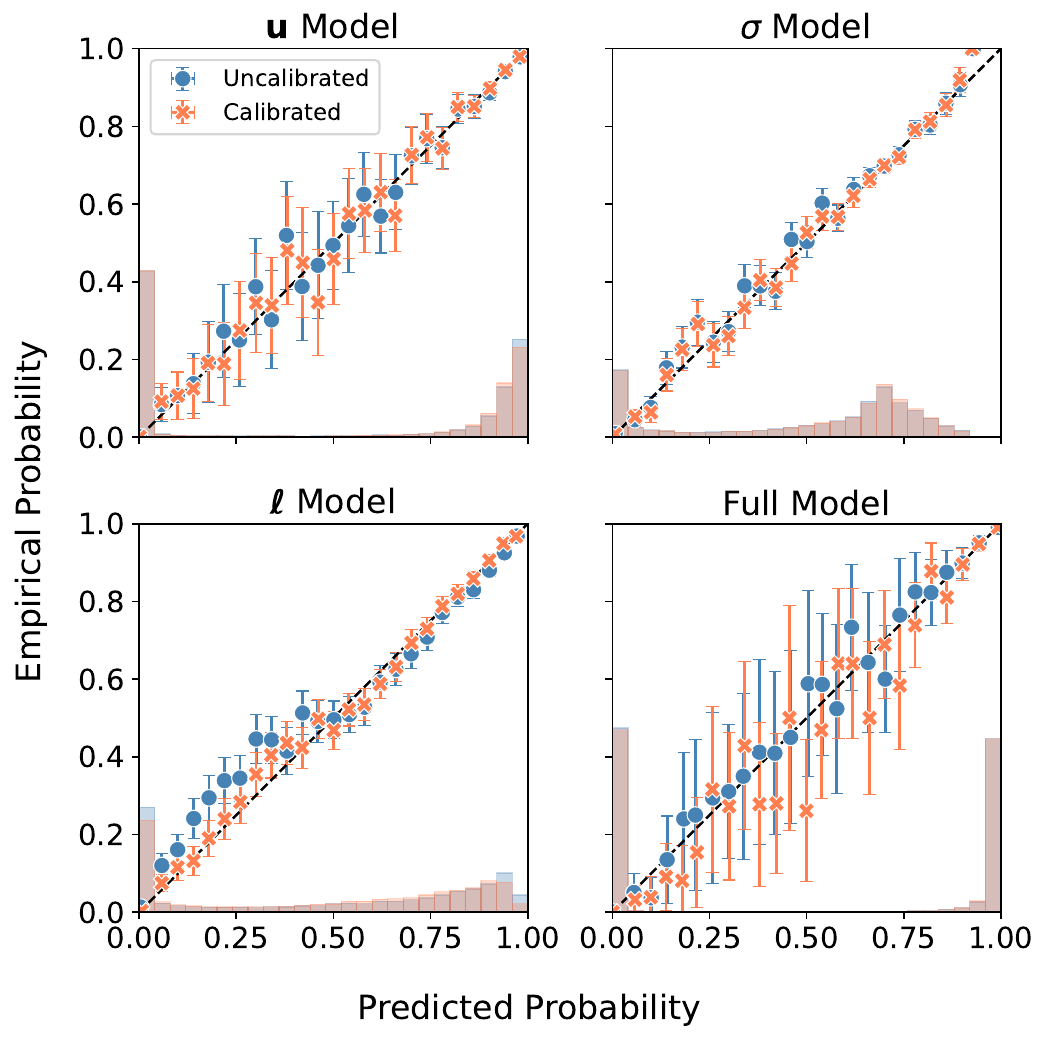}
    \vspace{-0.3cm}
    \caption{Calibration plots for model STEM}
    \label{fig:cal_stem}
\end{figure}

\begin{figure}[H]
    \centering
    \includegraphics[width=\linewidth]{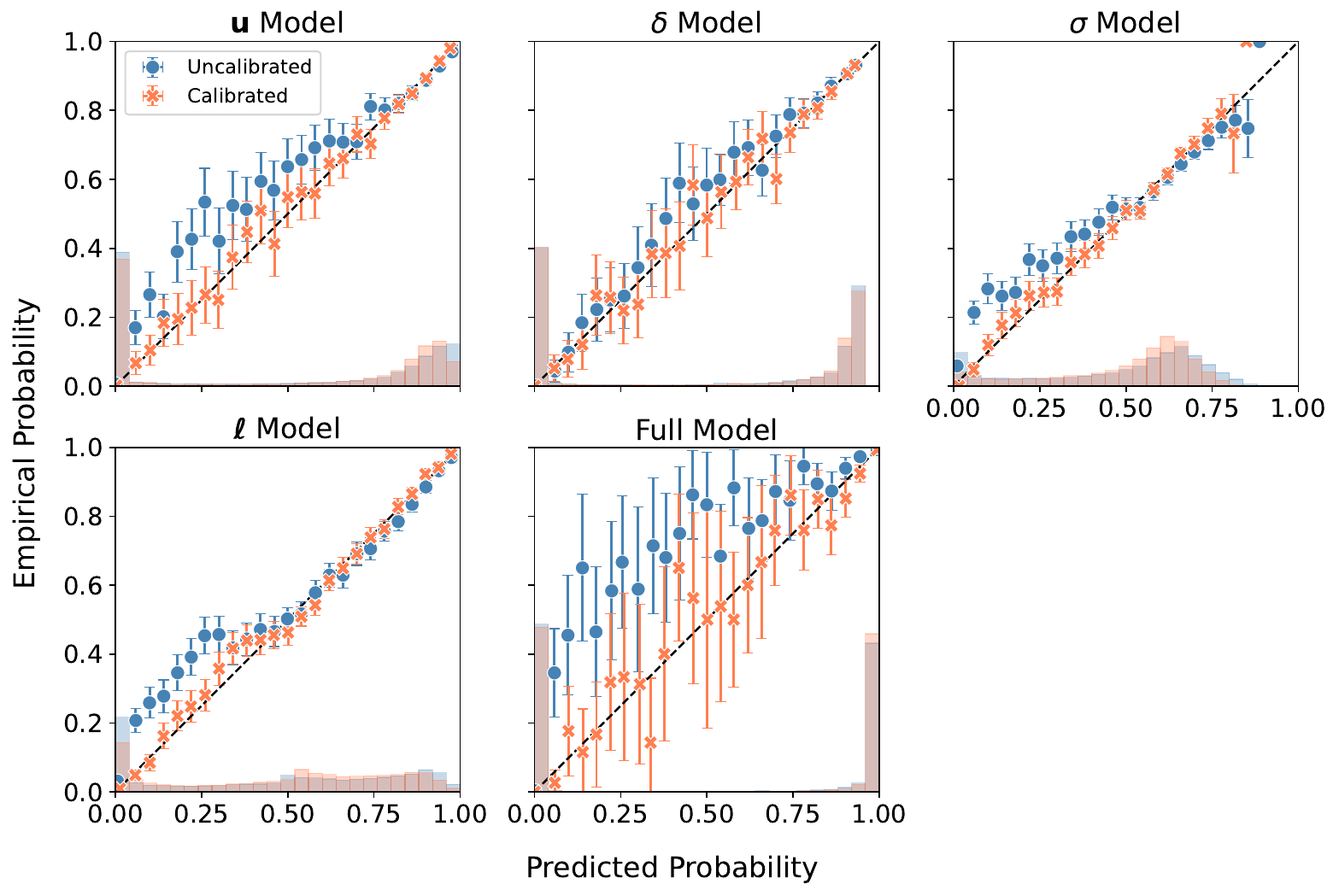}
    \vspace{-0.7cm}
    \caption{Calibration plots for model STEM-IA}
    \label{fig:cal_stemia}
\end{figure}

\begin{figure}[H]
    \centering
    \includegraphics[width=\linewidth]{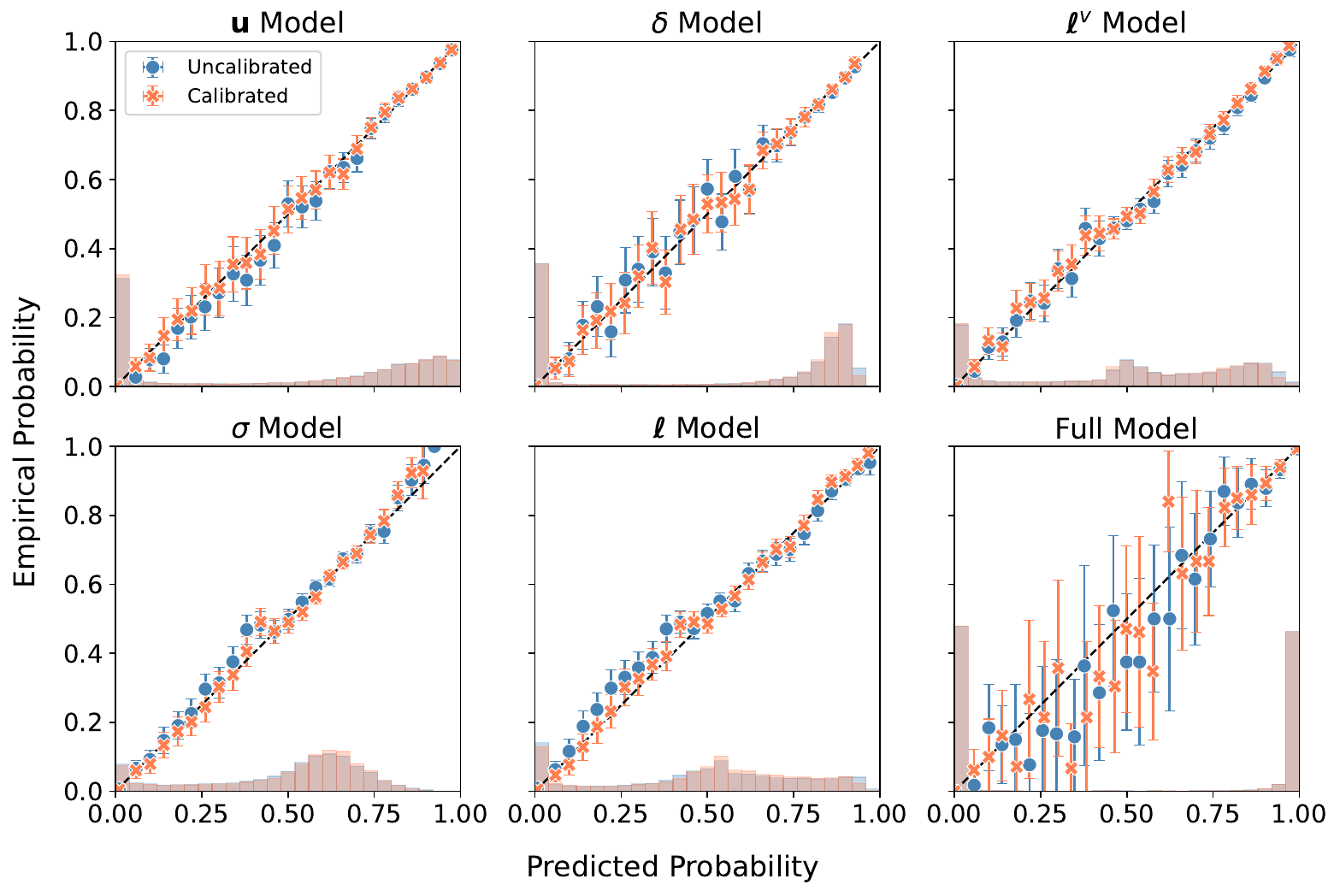}
    \vspace{-0.6cm}
    \caption{Calibration plots for model STEM-SA}
    \label{fig:cal_stemsa}
\end{figure}

Figures \ref{fig:cal_stem}-\ref{fig:cal_stemsa} show calibration plots for each ratio in each TRE estimator, as well as the combined TRE estimator, both before and after applying the Beta calibration procedure. We find that all models are fairly well calibrated to start with, but that the Beta calibration helps the calibration of the length scale and transport map variance parameters that are slightly underconfident for low probabilities. 

These also highlight the benefit of calibrating each ratio in the TRE estimator separately. In each model, the full model predictions are highly concentrated at the extremes as indicated by the histogram in the bottom row, final column showing nearly half of the points having a predicted probability near 0 and the other half near 1. This extreme separation makes it very difficult to correct for miscalibration in the interior, where there are so few data points \citep{leonte_tre}. However, when we consider individual ratios, many more points are distributed along the interior, which improves the performance of the Beta calibration procedure.

\section{Estimating the Transported Field}\label{regridding}
\begin{figure}[th]
    \centering 
    \includegraphics[width=\textwidth]{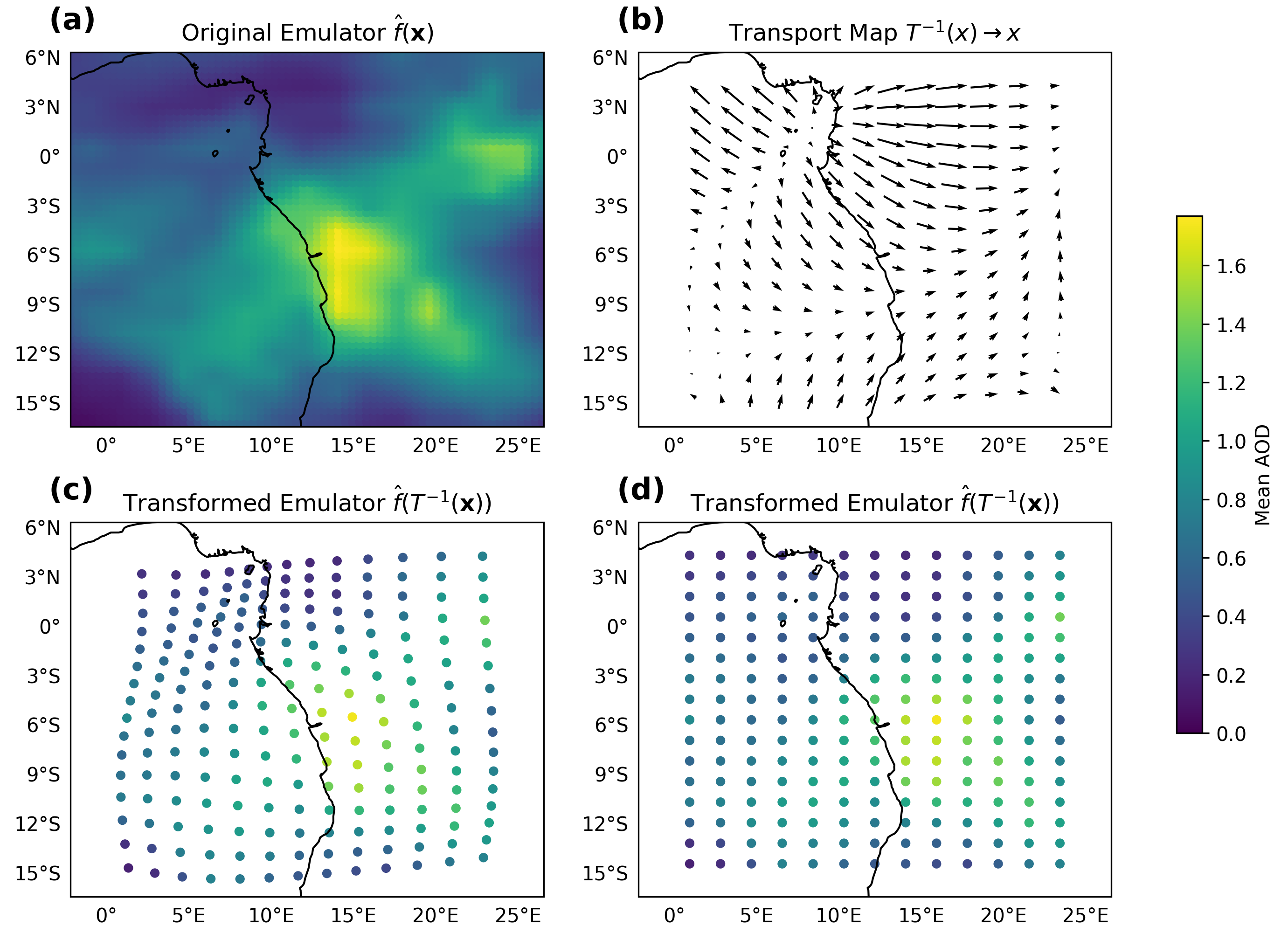}
    \caption{Illustration of transforming an emulator prediction according to an inverse \tmap $T\inv$. (a)~Interpolated original emulator prediction. (b)~Random \tmap. (c)~Interpolated emulator evaluated at $\tinvx$ represented by the tails of the \tmap arrows. (d)~The evaluated emulator points moved to the corresponding satellite grid locations $\bx$ represented by the head of the \tmap arrows. (not shown)~After the final panel we rescale the transported prediction by $|\det \mathbf{J} \tinvx|$.}\label{regrid_fig}
\end{figure}

Since the emulator only outputs predictions at the original locations $\bx\in\mcX$, we need to estimate the emulator predictions at $T\inv(\bx)$: the locations that transform to $\bx$. The simplest way to find these locations is to change the interpretation of the sampled \tmaps such that $\grad \phi(\bx)$ represents the location that transforms to $\bx$ instead of the location that $\bx$ transforms into. This is equivalent to directly sampling $T\inv(\bx)$. With this interpretation, we can estimate the transformed emulator prediction as follows. Let $\hat{f}(\vecb{x'})$ represent the emulator predictions for all $\vecb{x'}\in \mcX' \supset \mcX$, where $\mcX'$ represents the locations of the emulator prediction grid for a larger spatial region than the observation grid $\mcX$. Then to transform the emulator predictions according to $T\inv(\bx)$ defined by the extended convex Gaussian process $\tilde{\phi}$ we do the following:
\begin{enumerate}
    \item Use bilinear interpolation $\hat{f}(\bx)$ to evaluate $\hat{f}(T\inv(\bx))=\hat{f}([\phi_x(\bx),\phi_y(\bx)])$ for all $\bx\in\mcX$
    \item Transport the evaluated points to match the observation grid by replacing the interpolated spatial locations $T\inv(\bx)$ with their corresponding original gridpoint $\bx$
    \item Scale the predictions by $\abs{\det \jac T\inv(\bx)} = \abs{\phi_{xx}(\bx)\phi_{yy}(\bx) - \phi_{xy}(\bx)^2}$ for all $\bx\in\mcX$
\end{enumerate}
This process is shown visually in Figure~\ref{regrid_fig}. The top left panel shows the interpolated original emulator predictions. The top right panel shows the sampled \tmap where the tail of each arrow represents the location $\tinvx$ and the head of each arrow represents the location $\bx$. The bottom left panel shows the interpolated emulator evaluated at $\tinvx$, and the bottom right panel shows these evaluations after moving them back to the observation grid at $\bx$. The final rescaling by $\abs{\det \jac T\inv(\bx)}$ is not shown but provides the final step in the transformation.

There are a few important points to note about this transformation procedure. First, the reason we need emulator predictions in a larger region than the observation is because it is highly likely that the sampled \tmap will include locations outside of the convex hull of the observation locations. This is particularly true for observations that are on the edge of the spatial region. Using a larger spatial region for the emulator predictions prevents the interpolated emulator from extrapolating outside of its observed domain. In practice, we use a buffer of $5^\circ$ around each edge of the observation region for a spatial region from Latitude $20^\circ$S to $10^\circ$N and Longitude $5^\circ$W to $30^\circ$E. Second, we choose bilinear interpolation because it is fast to train and evaluate and we find that empirically it is approximately conservative. Conservative interpolation methods are commonly used in climate science because they are designed to maintain the total amount of mass (or any other extensive variable) that is contained within any area before and after transformation. Finally, we use the same procedure to transform the standard deviations of the emulator predictions and estimate them at the locations that we need for the model. Interpolating the standard deviation this way is a modeling choice, and the best way to do this is beyond the scope of this paper. However, we did find that interpolating the variance versus the standard deviation makes a negligible difference in the downstream results.

\section{Best-Fitting Transport Maps}
To visualize the transport map behavior we predict the spatial transport error as the transport map that maximizes the predictive distribution $p(T|\bz)$
\begin{equation}
    \begin{split}
    \hat{T} &= \argmax_{T} p(T|\bz_1,\bz_2,\bz_3) \\ &= \argmax_{T} \prod_{i=1}^3 p(\bz_i|T_i,\hat{\bu},\hat\apars)p(T_i|\hat\tpars)\quad T = \bracs{T_1, T_2, T_3},
    \end{split}
\end{equation}
where $\hat\bu$, $\hat\apars$, and $\hat\tpars$ represent the estimated climate model, additive model, and transport map parameters from the neural inference procedure. This is a feasible optimization problem since conditional on $T_i$, $\bz_i$ follows a normal distribution and for a fixed $\tpars=\hat\tpars$ we know $p(T_i|\hat\tpars)$ is proportional to the untruncated Gaussian process density, thus we can evaluate the arg max. 

Since the transport maps at each timestep are independent, we optimize separately for each timestep
\begin{equation}
\begin{split}
    \hat{T}_i &= \argmax_{T} p(T|\bz_i)\\
    &= \argmax_{T} p(\bz_i|T,\hat{\bu},\hat\apars)p(T|\hat\tpars)\\
    &= \argmin_{T} - \log\ p(\bz_i|T,\hat{\bu},\hat\apars) - \log\ p(T|\hat\tpars).
\end{split}
\end{equation}
We refer to this as the negative log joint likelihood since it is a function of both $\bz$ and $T$ instead of the likelihood which marginalizes over $T$. Conditional on $T$ we have
\begin{equation}
    \begin{split}
    p(\bz_i|T,\hat{\bu},\hat\apars) &\propto \parens{\det{\Sigma}}^{-1/2}\exp\parens{-\frac{1}{2}\norm[\Sigma\inv]{\bz_i - f_T(\bx,\hat\bu)}^2}\\
    \Sigma &= D_{obs} + D_{emu}(T) + \Sigma_{\hat\apars},
    \end{split}
\end{equation}
where $f_T$ represents the transformed emulator prediction according to transport map $T$, $D_{obs}$ is the diagonal matrix of observation error variances, $D_{emu}(T)$ is the diagonal matrix of transformed emulator error variances and $\Sigma_{\hat\apars} = \var({\varepsilon_{\bx,i,other}})$. Similarly, we have 
\begin{equation}
\begin{split}
    p(T|\hat\tpars) &= C(\hat\tpars)\mathbb{I}(T\in\mcC)\exp\parens{-\frac{1}{2}\norm[\Sigma_{\hat\tpars}\inv]{T - T_{\mcI}}^2}\\
    &\overset{(i)}{\propto} \mathbb{I}(T\in\mcC)\exp\parens{-\frac{1}{2}\norm[\Sigma_{\hat\tpars}\inv]{T - T_{\mcI}}^2},
\end{split}
\end{equation}
where $T_\mcI$ is the vector representing the identity transport map, $\Sigma_{\hat\tpars}$ is the transport map covariance matrix derived from (12) and (23), $\mathbb{I}$ is an indicator function and $C(\hat\tpars)$ is the unknown normalization constant due to the convexity constraints. However, for fixed $\tpars=\hat\tpars$ we know $p(T|\hat\tpars)$ proportionally as in $(i)$ and we can optimize the proportional density.

Since $T$ is high dimensional $d\approx 1000$ but highly correlated given its structure, we approximate $T$ with its principal components according to 
\begin{equation}
    \begin{split}
        T \approx \sum_{j=1}^k \alpha_j \sqrt{\lambda_j} v_j,
    \end{split}
\end{equation}
where $\lambda_1,\hdots,\lambda_d$ are the ordered eigenvalues of $\Sigma_{\hat\tpars}$, $v_1,\hdots,v_d$ are the corresponding eigenvectors and $\alpha_1,\hdots,\alpha_k$ are the principal component coefficients that we will optimize over. We pick the number of components $k$ such that 
\begin{equation}
    k = \max \cbracs{j: \frac{\lambda_j}{\lambda_1} > 10^{-9}, j \in [d]},
\end{equation}
which we found empirically leads to $k\approx 50$ components for our best fitting observations. We found weighting by $\sqrt{\lambda_j}$ to be important to keep the curvature of the objective in each dimension on roughly the same scale. If we neglected these weights, the optimizer would get stuck at its initialization point.

To initialize the optimization procedure, we start by sampling 100 transport maps with covariance parameters $\hat\tpars$ and project the highest joint likelihood transport map onto its top $k$ principal components to use as a starting point for the optimization routine. We then modify the objective according to \eqref{logobj} so that we can optimize the log likelihood without running into numerical issues from the indicator function
\begin{equation}
    \label{logobj}
    \hat{T}_i = \argmin_{T} \piecewise{
        \frac{1}{2}\log\det\Sigma + \frac{1}{2}\norm[\Sigma\inv]{\bz_i - f_T(\bx,\hat\bu)}^2 + \frac{1}{2}\norm[\Sigma_{\hat\tpars}\inv]{T - T_{\mcI}}^2, & T \in \mcC, \\
        10^6, & T \not\in \mcC.
    }
\end{equation}
We optimize this objective using Powell's method \citep{powell} implemented in SciPy \citep{2020SciPy-NMeth}. We elected to use Powell's method over faster alternatives because it is highly robust and gradient free. This is important due to the discontinuity of the objective function at the convexity constraint boundary. Additionally, we found that the regridding procedure to estimate $f_T(\bx,\bu)$ created small scale roughness of the objective function, which caused issues for gradient and approximate gradient based optimizers.

\section{Computing Analytic Likelihoods} In Sections 4.4 and 5.3 we refer to the analytic likelihood for models IA and SA. For both of these models, due to the Gaussianity of the additive errors, the likelihood is known analytically as a function of the emulator prediction
\begin{equation}\label{alik}
    \begin{split}
    \mcL({\bu},\apars;\bz_i) &= \frac{1}{(2\pi)^{d/2}\parens{\det{\Sigma}}^{1/2}}\exp\parens{-\frac{1}{2}\norm[\Sigma\inv]{\bz_i - \hat{f}(\bx,\bu)}^2}\\
    \Sigma &= D_{obs} + D_{emu} + \Sigma_{\apars}.
    \end{split}
\end{equation}
However, this can only be evaluated for the emulator predictions that we have access to. As mentioned in Section \ref{sec:nldata} the available data was sampled uniformly from a 12 dimensional parameter space; however, previous work showed that only 2 of those parameters had a significant effect so we are letting the neural model marginalize over the remaining 10 parameters. To mimic this behavior and make the analytic likelihood comparable to the neural likelihood we evaluate the analytic likelihood for the emulator predictions that we have from the evaluation dataset. Then we fit a Gaussian process regressor to the analytic log likelihood as a function of our 2 parameters of interest. This serves to marginalize over the other 10 parameters in the same way that the neural likelihood does. 

\section{Simulation Results}
To check the efficacy of the learned likelihoods we evaluated the neural likelihood surfaces on in-model simulated observations to ensure that the predicted surfaces start to concentrate around their generating values.

\begin{figure}[H]
    \centering
    \includegraphics[width=0.99\linewidth]{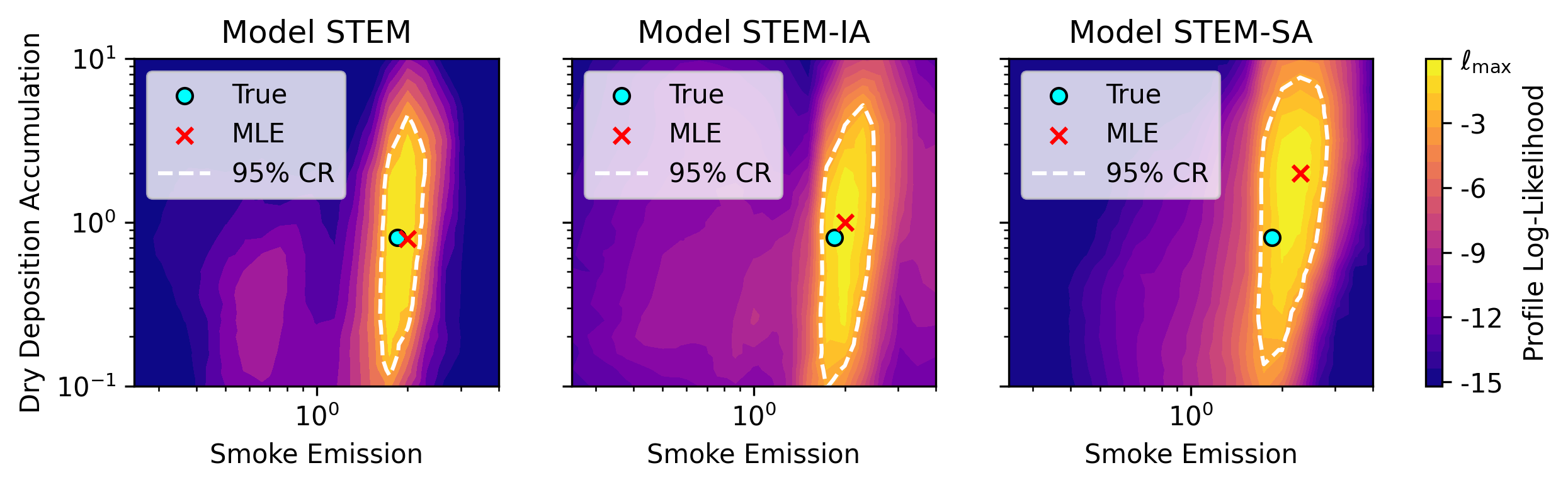}
    \vspace{-0.5cm}
    \caption{2D profile log-likelihood surfaces and approximate 95\% confidence regions of the atmospheric parameters for an in-model simulated observation. (left) model STEM (middle) model STEM-IA (right) model STEM-SA.}
    \label{fig:sim2dprof}
\end{figure}

\begin{figure}[H]
    \centering
    \includegraphics[width=0.8\linewidth]{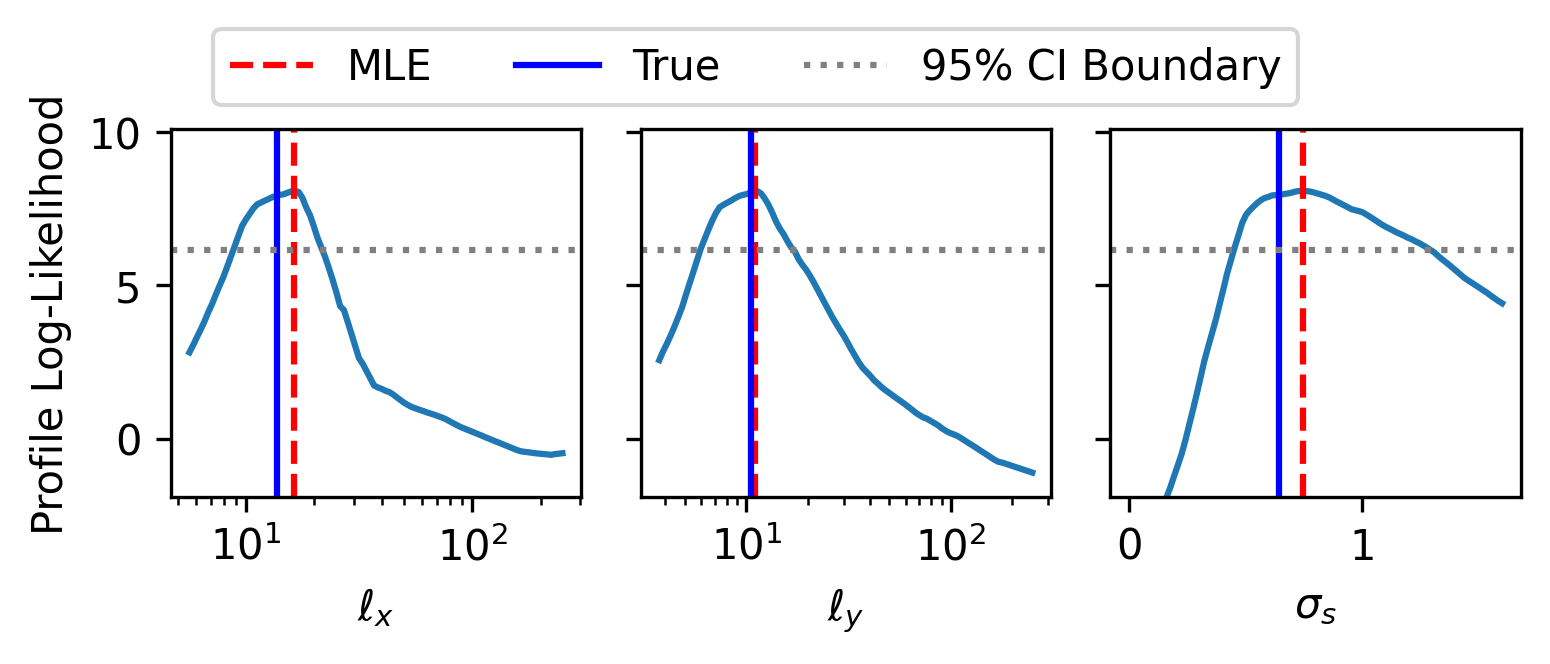}
    \vspace{-0.5cm}
    \caption{Profile log-likelihood curves for the nuisance parameters in model STEM using an in-model simulated observation.}
    \label{fig:simswprof}
\end{figure}

\begin{figure}[H]
    \centering
    \includegraphics[width=\linewidth]{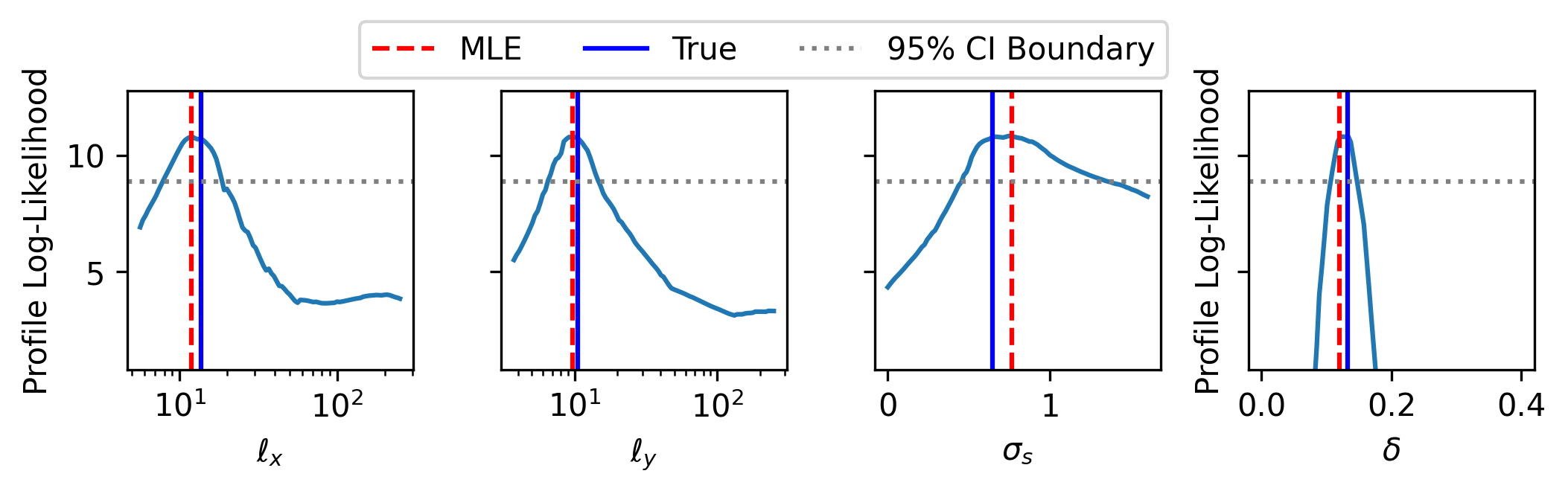}
    \vspace{-0.8cm}
    \caption{Profile log-likelihood curves for the nuisance parameters in model STEM-IA using an in-model simulated observation.}
    \label{fig:simswiaprof}
\end{figure}

\begin{figure}[H]
    \centering
    \includegraphics[width=0.7\linewidth]{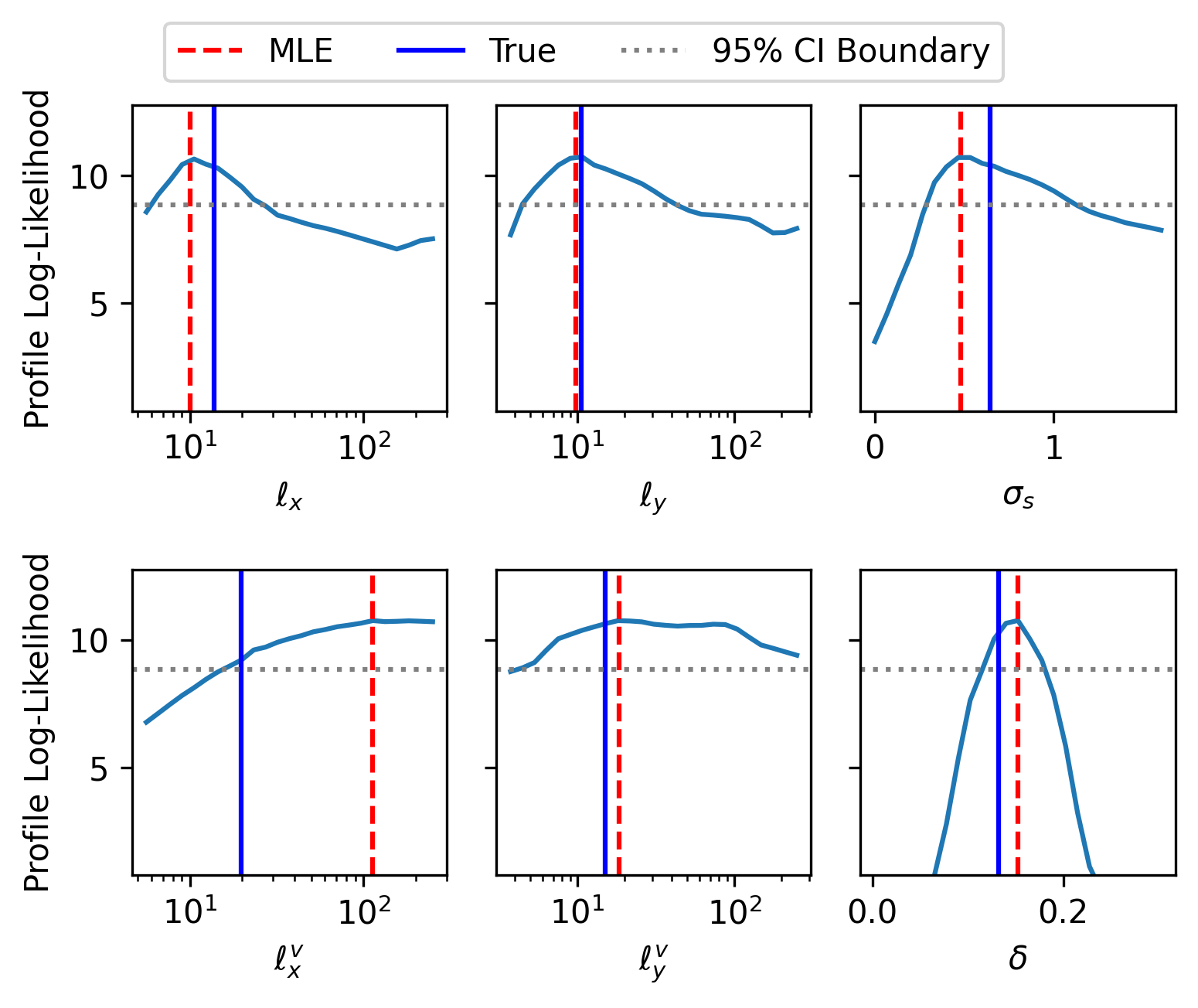}
    \vspace{-0.5cm}
    \caption{Profile log-likelihood curves for the nuisance parameters in model STEM-SA using an in-model simulated observation.}
    \label{fig:simswsaprof}
\end{figure}

\section{Additional Agricultural Burning Results}
\subsection{Model Selection} 
\begin{figure}[H]
    \centering
    \includegraphics[width=0.49\linewidth]{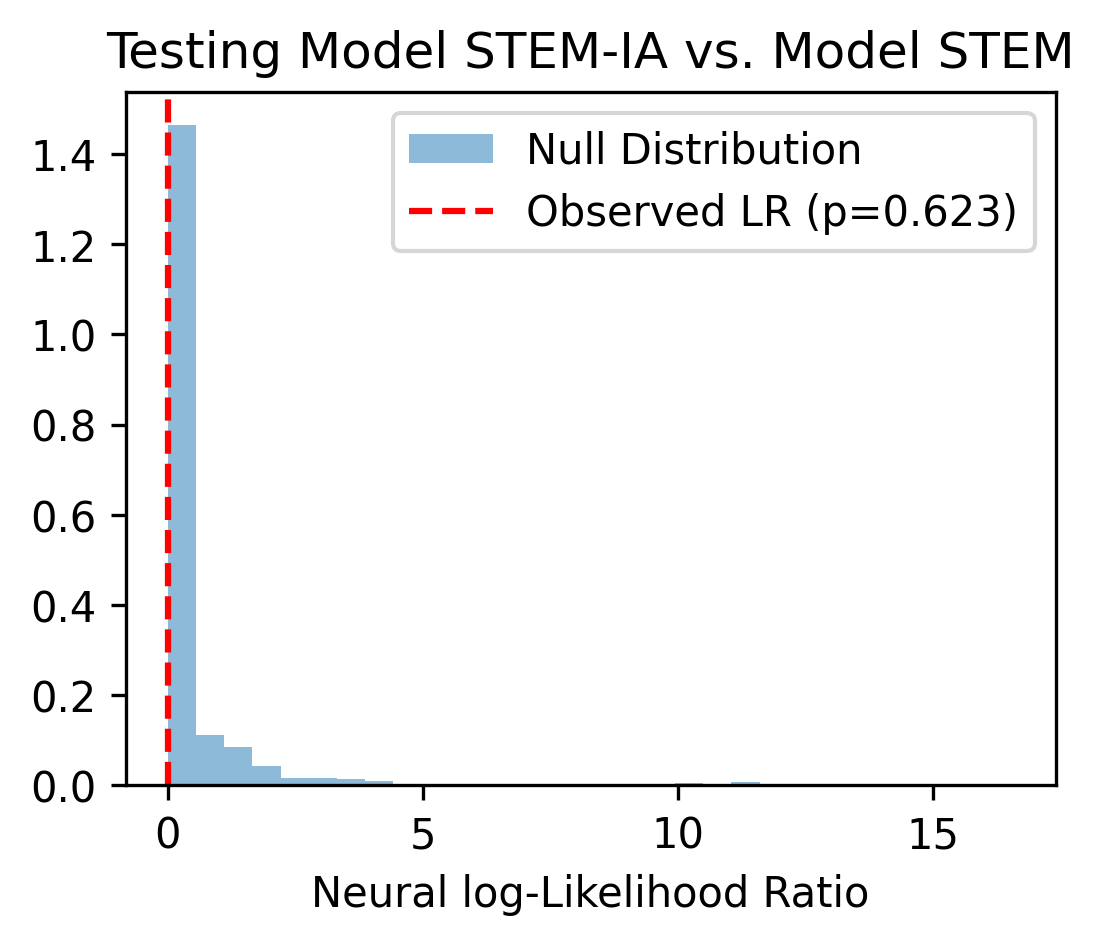}
    \includegraphics[width=0.49\linewidth]{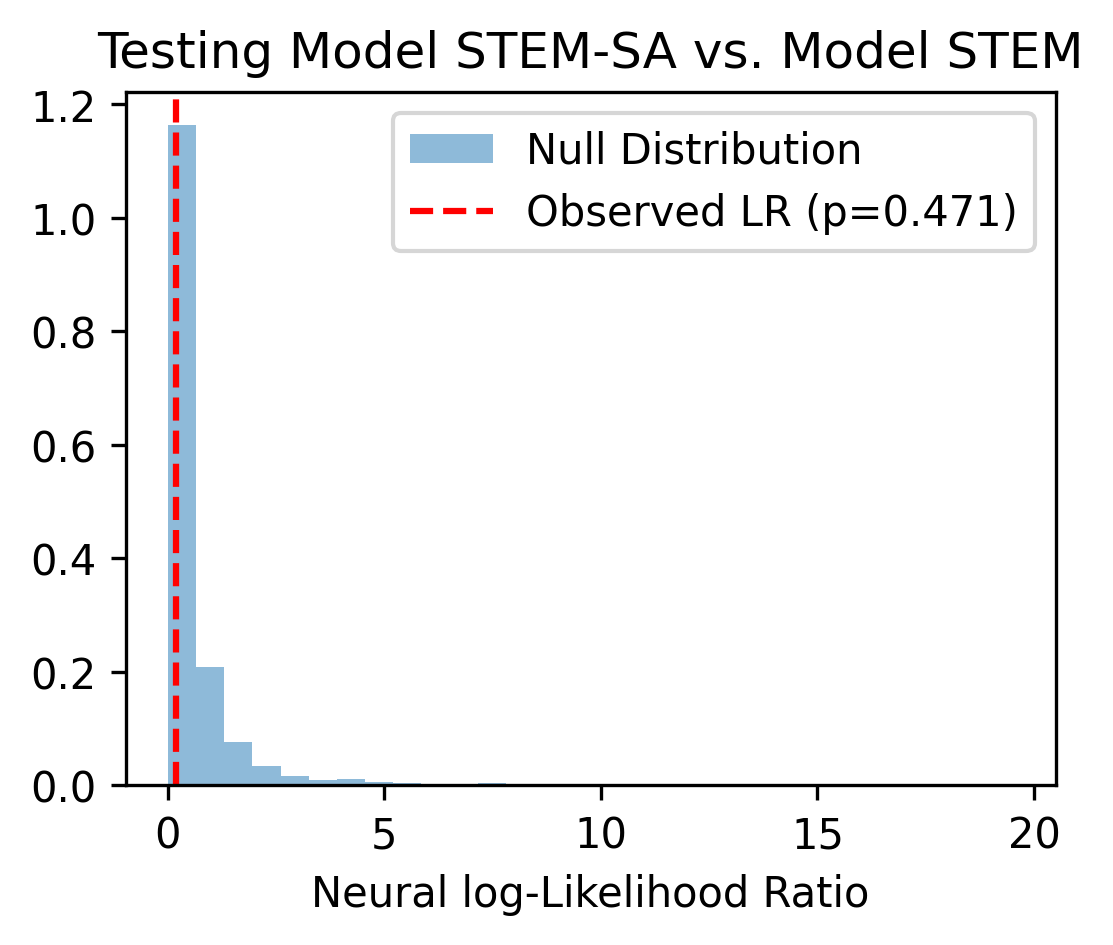}
    \caption{Histograms of the bootstrapped neural likelihood ratio statistic for testing $H_0:\delta=0$ vs. $H_1:\delta>0$. (left) model STEM vs. STEM-IA (right) model STEM vs. STEM-SA.}
    \label{fig:delta-boot}
\end{figure}

Figure \ref{fig:delta-boot} shows the empirical distributions of the bootstrapped neural likelihood ratio statistic for testing if the additive model discrepancy term is significant. In both cases, we see extremely large p-values near 1 indicating that there is no evidence to suggest the additive model discrepancy term is significant. This is consistent with the profile likelihood lines for models STEM-IA and STEM-SA that have an MLE of $\delta$ that is effectively zero.

\subsection{Profile Likelihoods} 
\begin{figure}[h]
    \centering
    \includegraphics[width=0.8\linewidth]{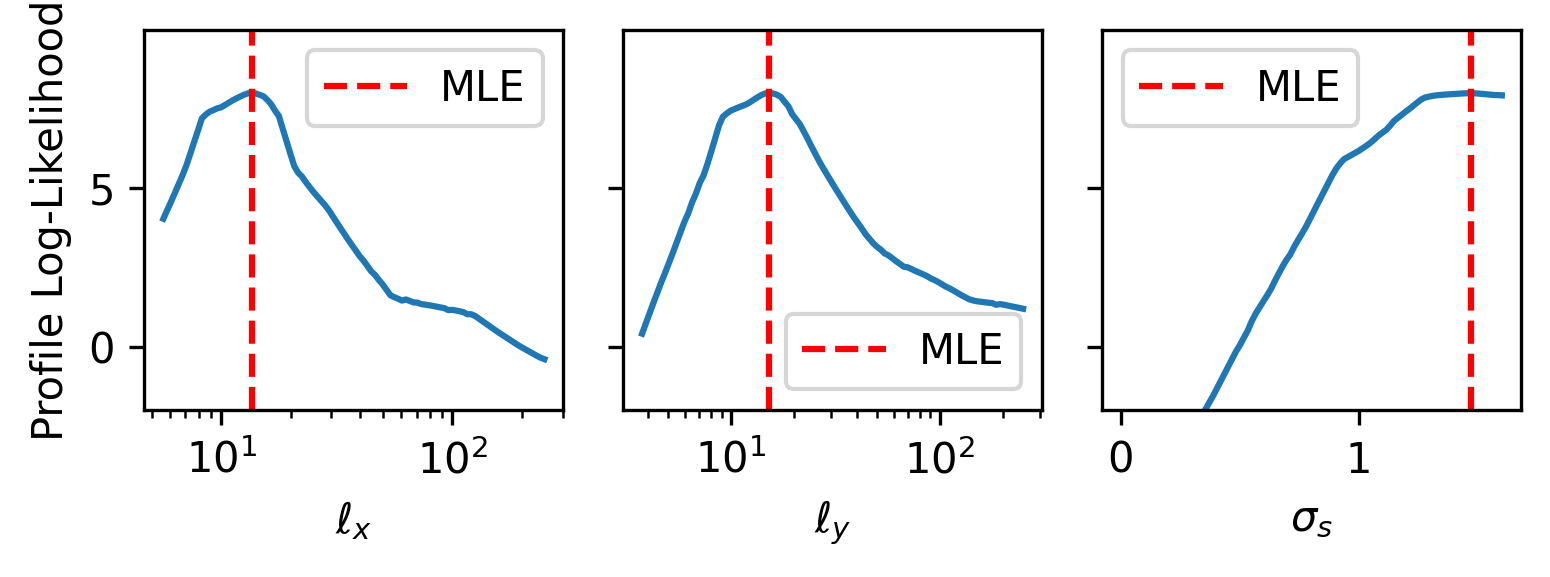}
    \vspace{-0.5cm}
    \caption{Profile log-likelihood curves for the nuisance parameters in model STEM.}
    \label{fig:stemprof}
\end{figure}

\begin{figure}[h]
    \centering
    \includegraphics[width=\linewidth]{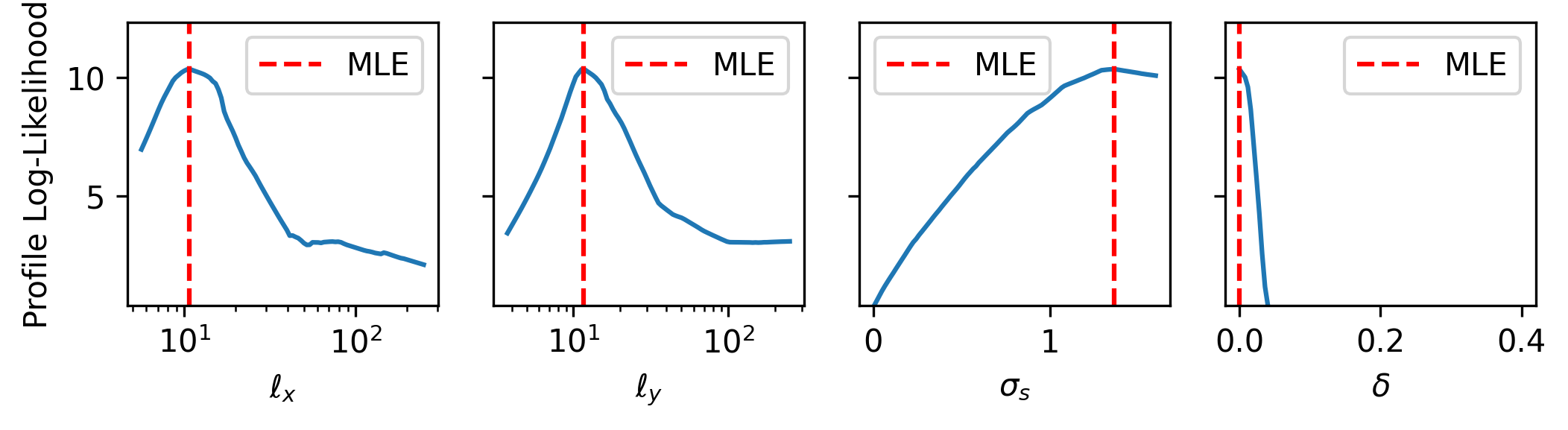}
    \vspace{-0.8cm}
    \caption{Profile log-likelihood curves for the nuisance parameters in model STEM-IA.}
    \label{fig:profnuisance}
\end{figure}

Figures \ref{fig:stemprof}-\ref{fig:profnuisance} show the 1D profile likelihoods for the nuisance parameters of models STEM and STEM-IA. Importantly, since models STEM-IA and STEM-SA both estimate $\delta$ to be effectively zero, the maximizers of the other parameters should be consistent since this reduces to model STEM. We see this clearly where all transport map length scales are estimated to be near 10, and the scaled variance parameter is estimated to be between 1.2-1.3 for each model.

\begin{figure}[h]
    \centering
    \includegraphics[width=0.9\linewidth]{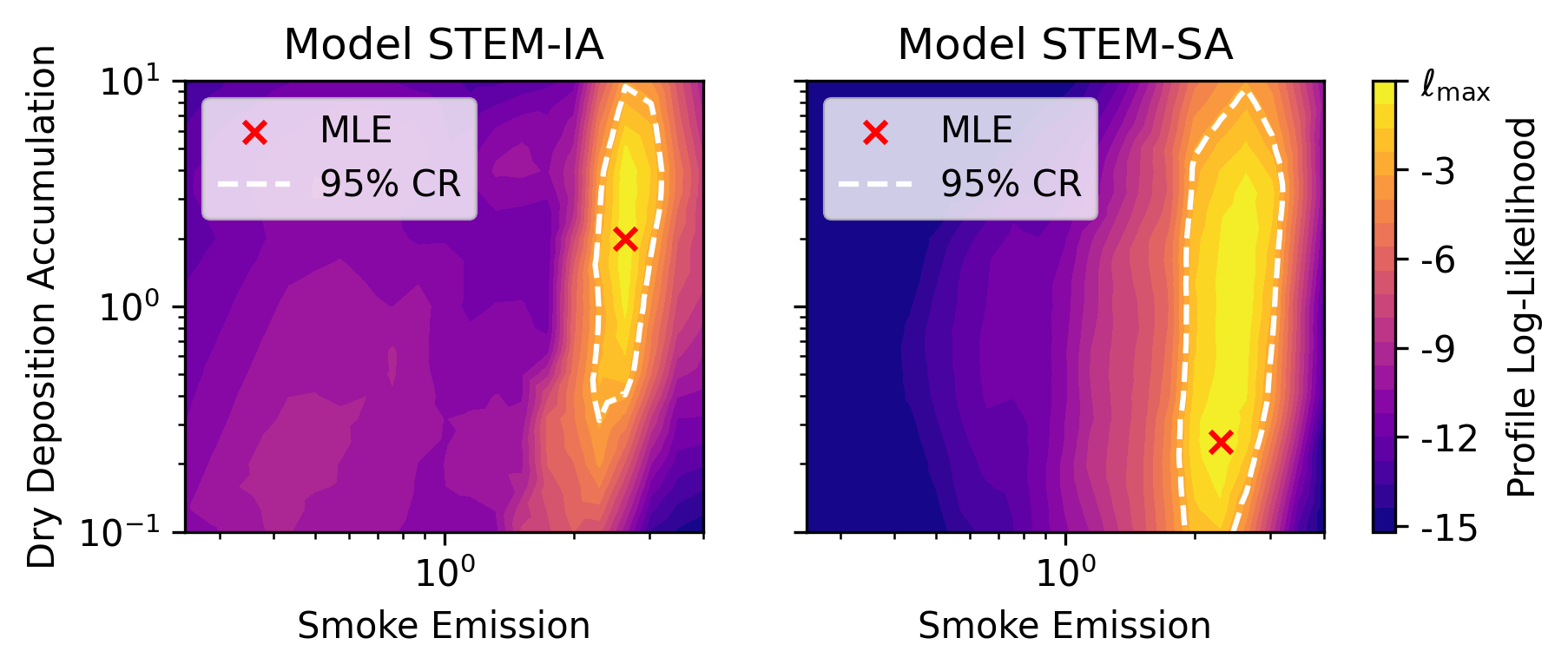}
    \vspace{-0.5cm}
    \caption{Profile log-likelihoods as a function of $\bu$ for models STEM-IA (left), and STEM-SA (right). Each surface has been normalized so that yellow is the maximum log-likelihood and the tails have been truncated at the maximum minus 15. The dotted white line represents an approximate 95\% confidence region.}
    \label{fig:supp2dprof}
\end{figure}

We also see that the climate model parameter MLE is very similar for models STEM, STEM-IA and STEM-SA. The major difference in these profile likelihood surfaces is the breadth of the likelihood surface. But since model STEM-IA has more parameters than model STEM, and STEM-SA has more parameters than STEM-IA, we expect this broadening behavior since there are more parameters to profile over.

In all of these cases, we attribute the minor differences in the MLEs to the fact that the neural models are an approximate likelihood surface, and each model was trained on a different training dataset leading to these minor differences.

\subsection{Best-fitting Predictions} 
\begin{figure}[H]
    \centering
    \includegraphics[width=0.9\linewidth]{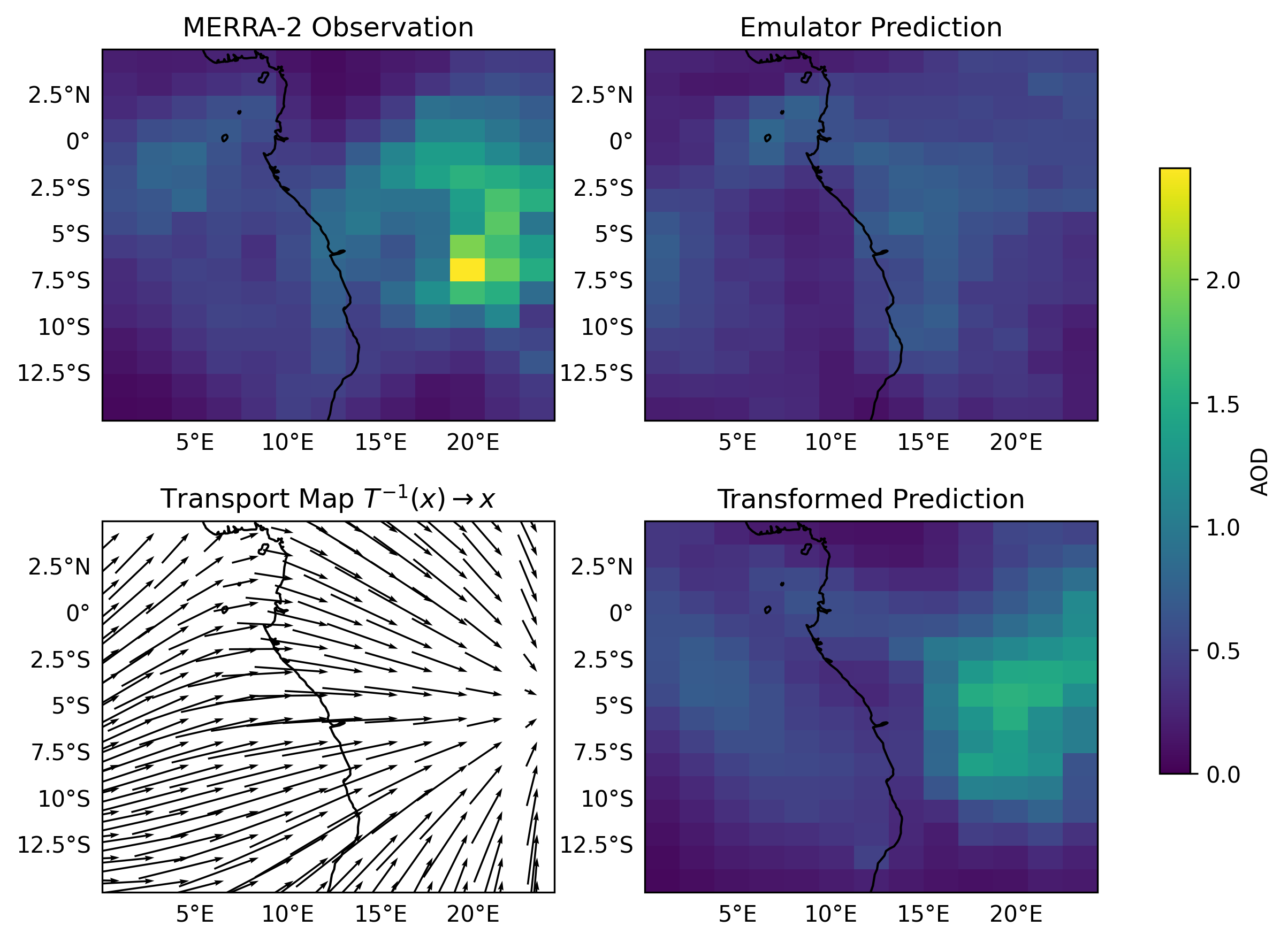}
    \caption{Best fitting transport map for August 1, 2017 for model STEM. (top~left)~MERRA2 observation, (top~right)~best-fitting emulator prediction, (bottom~left)~best-fitting \tmap, (bottom~right)~transformed best-fitting emulator prediction.}
    \label{fig:day1bestfit}
\end{figure}

\begin{figure}[H]
    \centering
    \includegraphics[width=\linewidth]{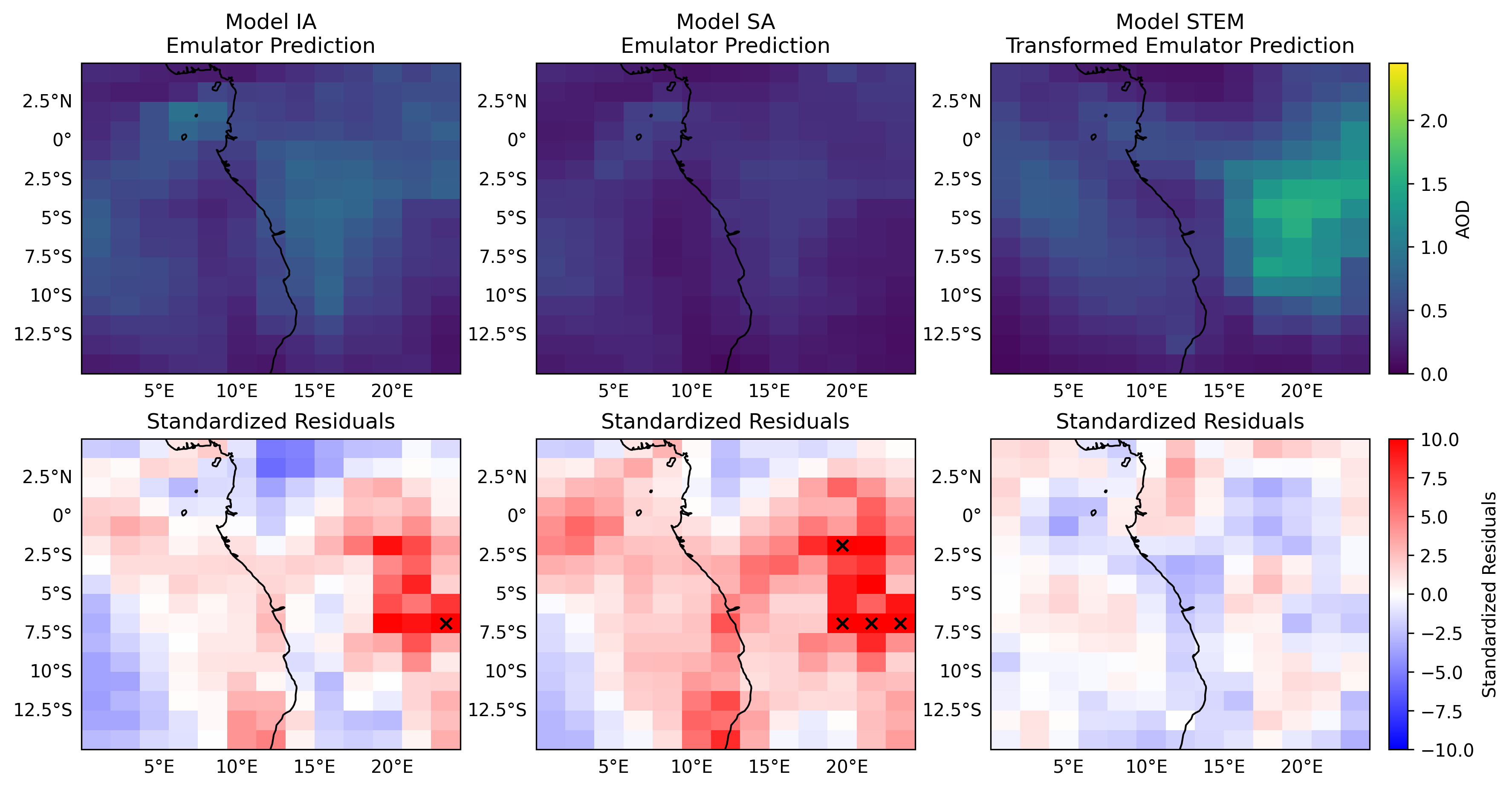}
    \caption{Comparison of the best fitting emulator predictions for models IA (left column), SA (middle column) and STEM (right column). The top row shows the (transformed) emulator prediction for August 1, 2017. The bottom row shows the standardized residuals. To better enable comparison across the models, the color scale was truncated to [-10,10]; outliers that exceed this scale are denoted with an X.}
    \label{fig:residuals1}
\end{figure}

\begin{figure}[H]
    \centering
    \includegraphics[width=0.9\linewidth]{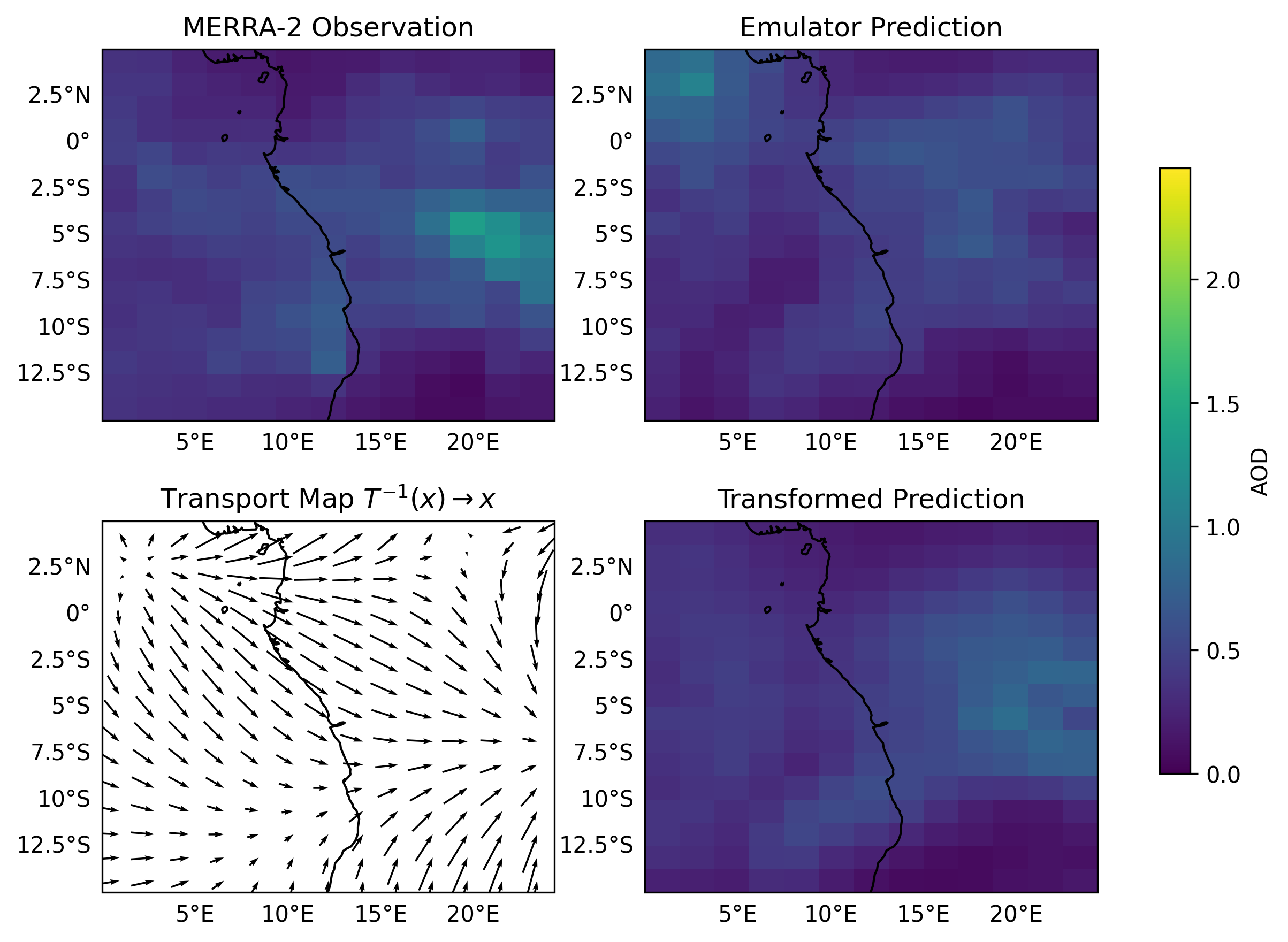}
    \caption{Best fitting transport map for August 7, 2017 for model STEM. (top~left)~MERRA2 observation, (top~right)~best-fitting emulator prediction, (bottom~left)~best-fitting \tmap, (bottom~right)~transformed best-fitting emulator prediction.}
    \label{fig:day2bestfit}
\end{figure}

\begin{figure}[H]
    \centering
    \includegraphics[width=\linewidth]{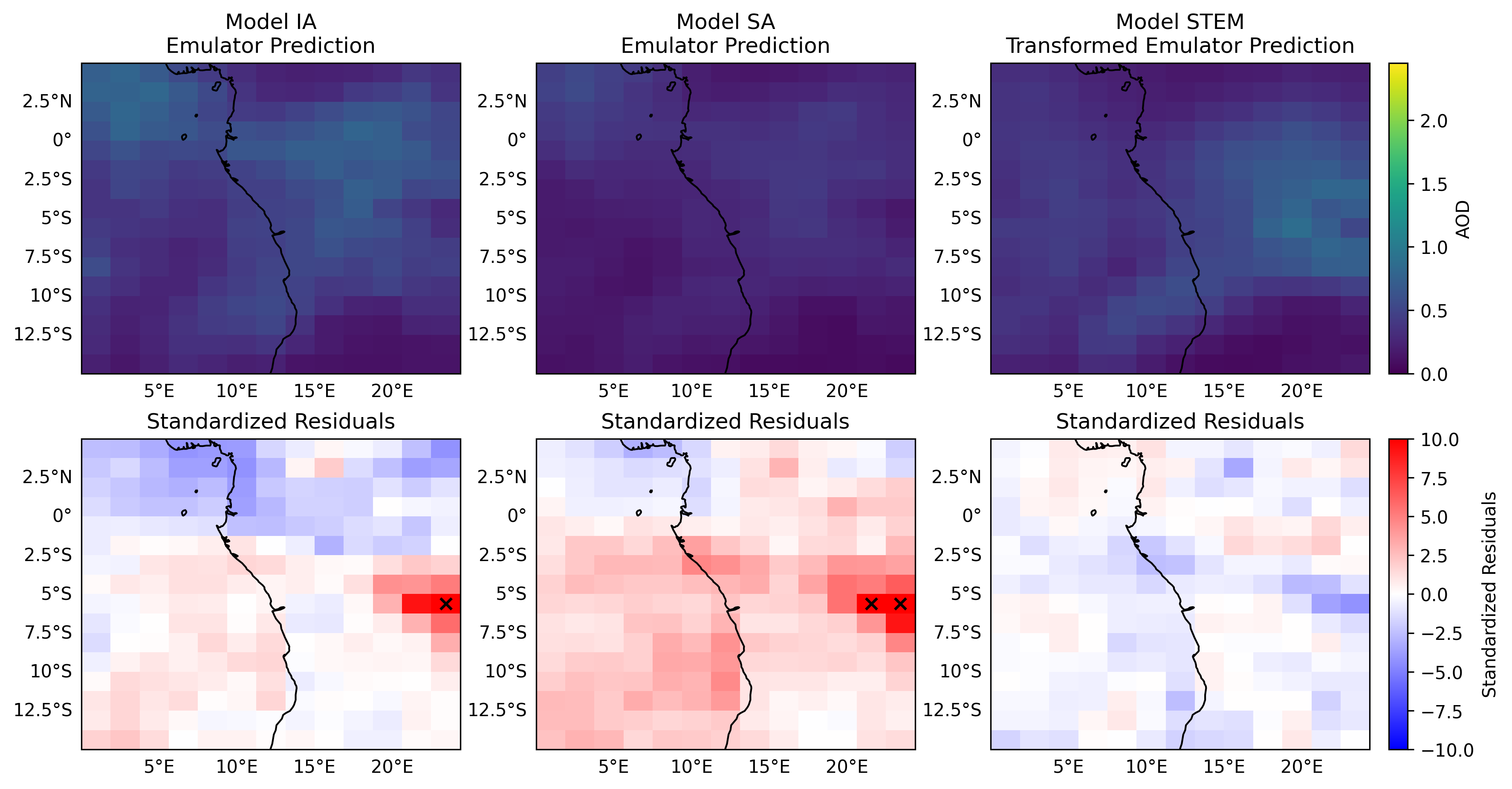}
    \caption{Comparison of the best fitting emulator predictions for models IA (left column), SA (middle column) and STEM (right column). The top row shows the (transformed) emulator prediction for August 7, 2017. The bottom row shows the standardized residuals. To better enable comparison across the models, the color scale was truncated to [-10,10]; outliers that exceed this scale are denoted with an X.}
    \label{fig:residuals2}
\end{figure}

Figure \ref{fig:day1bestfit} shows the best fitting transport map and emulator prediction for model STEM and Figure \ref{fig:residuals1} shows the comparison of best fits and their residuals for August 1, 2017. Similarly, Figures \ref{fig:day2bestfit}-\ref{fig:residuals2} show the same for August 7, 2017. In both cases we see the same qualitative results as for August 14, 2017 presented in the main paper where the best fitting emulator prediction predicts a plume in the wrong location that is also distorted. Then the best fitting transport map moves the prediction to align better with the observation. Then looking at the residuals, we see that both models IA and SA have extremely large standardized residuals, model IA has strongly spatially correlated residuals that are not modeled, and model SA severely underpredicts the AOD. However, adding the random transport maps alleviates all of these issues.

\bibliographystyle{imsart-nameyear} 
\bibliography{references}       